\documentclass[12pt,american,british]{article}
\usepackage[T1]{fontenc}
\usepackage[utf8]{inputenc}
\usepackage{colortbl}
\usepackage{mathrsfs}
\usepackage{amsmath}
\usepackage{amsthm}
\usepackage{amssymb}
\usepackage[a4paper]{geometry}
\usepackage{setspace}
\usepackage[authoryear,round]{natbib}
\makeatletter

\newcommand{\lyxmathsym}[1]{\ifmmode\begingroup\def\b@ld{bold}
  \text{\ifx\math@version\b@ld\bfseries\fi#1}\endgroup\else#1\fi}

\providecommand{\tabularnewline}{\\}

\makeatother

\theoremstyle{plain}
\newtheorem{assumption}{\protect\assumptionname}
\newtheorem{thm}{\protect\theoremname}
\usepackage{babel}
\addto\captionsamerican{\renewcommand{\assumptionname}{Assumption}}
\addto\captionsamerican{\renewcommand{\theoremname}{Theorem}}
\addto\captionsbritish{\renewcommand{\assumptionname}{Assumption}}
\addto\captionsbritish{\renewcommand{\theoremname}{Theorem}}
\providecommand{\assumptionname}{Assumption}
\providecommand{\theoremname}{Theorem}

\begin{document}
\title{Robust treatment estimation\\
with high-dimensional controls}
\author{Pavel Čížek\\
Department of Econometrics \& OR, Tilburg University\\
and\\
Veronika Čížková\\
Tilburg School of Economics and Management, Tilburg University}
\date{December 1, 2026}
\maketitle
\begin{abstract}
In the context of double machine learning, this paper introduces a
class of robust estimation methods for treatment estimation in the
partial linear models with high-dimensional control variables. The
proposed approach defines new moment conditions that offer precise
estimates resilient to outliers and other departures from the specified
model. Covering the cases with continuous and discrete treatments
and with exogenous and endogenous treatments, we study robust properties
of the existing and proposed treatment estimators for broad classes
of machine learning methods. Further, we establish the consistency
and asymptotic normality of the proposed methods. Finite-sample performance,
both in terms of precision and robustness, is evaluated in Monte Carlo
experiments and illustrated in an empirical application.
\end{abstract}

\paragraph*{\textmd{\emph{JEL Classification Numbers: }}\textmd{C13, C14, C21}}

\section{Introduction}

Treatment estimation conditional on flexible forms of many control
variables has been studied using flexible linear regression specifications
\citep{ANGRISTHAHN2004,DEHEJIAWAHBA2002}, partial linear models \citep{CARNEIRO2009,HeckmanVytlacil2011},
and later using high-dimensional solutions \citep[e.g.,][]{BELLONIETAL2014}.
Recently, the general framework of debiased/double machine learning
(DML) was introduced by \citet{CHERNOZHUKOVETAL2018}, extending classical
semi-parametric literature to high-dimensional situations. High dimensionality
refers typically to control variables that, unlike in the traditional
frameworks with a fixed dimension of the parameter space, have their
dimension increasing with the sample size. Since then, DML has further
been extended amongst others to logit models \citep{LIUETAL2021},
dynamic treatments \citep{BODORYETAL2022}, mediation analysis \citep{FARBMACHERETAL2022},
sample selection models \citep{BIAETAL2024}, and panel data \citep{CLARKEPOLSELLI2026}.
The less restrictive nature of these methods resulted in applications
in various fields, ranging from finance, utilizing the large number
of parameters in DML \citep{HANSENSIGGAARD2024}, climate risk of
artificial intelligence using the non-parametric capacities of DML
\citep{YINETAL2025l}, to renewable energy surrounding climate change
\citep{YANGETAL2026}.

There are various types of robustness relevant to DML. The robustness
directly addressed by DML is the robustness to misspecification of
the regression function \citep[cf.][]{CHERNOZHUKOVETAL2018}. Another
relevant concept is double robustness, which ensures that an estimator
will be consistent even if one of the nuisance functions in the model
is not consistently estimated. Although DML by \citet{CHERNOZHUKOVETAL2018}
is not innately doubly robust, some of its forms are as established
and studied by \citet{DUKESWHITNEY2024} and \citet{LIUETAL2021}.
In addition to these robustness concepts, another type of robustness
highly relevant in complex data is robustness to atypical, erroneous,
and outlying observations stemming, for example, from data following
other model specifications, from heavy-tailed distributions, or simply
from data errors. Since the elements of DML are based on sample averages,
DML is naturally sensitive to erroneous observations and outliers.
In this article, we study DML from the perspective of this last type
of robustness, and therefore, we will further refer to it as robustness.

It is difficult to detect outliers in high-dimensional setting \citep{Aggarwal2017}
and to evaluate their impact on the DML estimation, which involves
regressors generated by machine learning methods and affected by sample
splitting and possibly endogeneity. In the original DML method, the
moment conditions used for estimating the treatment effects are mean
based and thus sensitive to atypical observations and outliers in
outcome variables, treatment levels, and control variables as will
be shown both theoretically and using simulations. As we show formally
in this paper, (non)robustness is further affected by the estimates
of the nuisance functions as they typically require subsampling and
local estimation \citep[cf.][]{CHERNOZHUKOVETAL2018}. The increased
structural errors from the machine learning (ML) estimates and the
approximation errors of the nuisance estimates in the presence of
atypical observations can further lead to heteroskedasticity, heavy
tails, influential observations, or split-specific errors.  To address
these concerns, the goal of this work is to design robust extensions
of DML in the context of the partial linear models (PLM) that are
insensitive to atypical, erroneous, and outlying observations, while
maintaining its asymptotic properties. 

\subsubsection*{Existing methods}

We will focus on the DML estimation of PLM. The robust estimation
of PLM has been studied for many years, amongst others by \citet{BIANCOBOENTE2004},
\citet{BOENTEETAL2006}, \citet{HEETAL2005}, and \citet{BOENTEETAL2020}.
Many of these methods \citep[e.g.][]{BIANCOBOENTE2004,BOENTEETAL2018,HEETAL2005}
rely on $M$-estimators to limit the impact of outliers in the outcome
variable, and to ensure robustness, they downweight or drop observations
with high-leverage values in control variables. While the usual
downweighting based on the Euclidean or Mahalanobis distances of observations
in the covariate space works reliably in a low-dimensional setting,
it is difficult to apply in a high-dimensional context studied in
this article. This is caused by the fact that the diameter of the
usual elliptical confidence regions is increasing with the dimension
of covariate vector to infinity \citep[cf.][]{anderson2003introduction},
making the downweighting of observations outside of a confidence region
ineffective against outliers in high-dimensional data.

 There has also been some very limited research done specifically
on robust DML by \citet{WANGETAL2024} and \citet{LIUETAL2021}.
Both works make use of median regression for DML with exogenous and
endogenous treatment, respectively, and evaluate its robustness purely
by simulation or not at all. In Section \ref{sec:Robust-properties}
and \ref{sec:Simulation-results}, we will however show formally and
in simulations that these methods are in general not globally robust.

Many of the above mentioned works do not study PLM based on general
ML methods, but rely on specific methods such as B-splines for non-parametric
estimation \citep[e.g.][]{BIANCOBOENTE2004,HEETAL2005,BOENTEETAL2006},
or their transformations \citep{BOENTEETAL2018}. They also focus
exclusively on the estimation with exogenous treatment and control
variables, with the exception of \citet{CHENHUANGTIEN2021}. More
importantly, many of the above mentioned articles do not formally
analyse the robust properties of the proposed estimators although
\citet{BOENTEETAL2018} numerically evaluates the empirical influence
function for a specific model, for instance.

\subsubsection*{Contribution and structure}

To address the robustness of the existing DML methods for PLM, we
first generalize the existing mean and median regression moment conditions
used in the literature and prove their validity and Neyman orthogonality
both for exogeneous and endogeneous treatments. Next, we introduce
and derive robust characteristics of the predictions generated by
machine learning methods, demonstrating how generated regressors can
amplify the impact of atypical, erroneous, and outlying observations.
Subsequently for the existing and proposed moment conditions, we establish
their robust properties for general ML methods and both sample-splitting
algorithms introduced in \citet{CHERNOZHUKOVETAL2018}. In addition
to the results of \citet{CHERNOZHUKOVETAL2018}, we derive the asymptotic
distribution of DML with the proposed nonlinear moment conditions,
and since they often dependent on additional auxiliary parameters
in practice, we show under what assumptions the infeasible and feasible
DML estimators are asymptotically first-order equivalent. These new
results will rely on the assumption of conditional symmetry of the
distribution of the response variable or the instrumental variable
or both, which has been frequently used in nonlinear estimation
of conditional-mean models, including semiparametric PLM discussed
earlier \citep{BIANCOBOENTE2004,BOENTEETAL2020}.

In the rest of this paper, we will first introduce the notation, the
partial linear model as well as the proposed estimation methods in
Section \ref{sec:Model-and-its}. Along with it, we will introduce
the assumptions used with PLM. The robustness and asymptotic properties
of the existing and proposed methods will be studied in Sections \ref{sec:Robust-properties}
and \ref{sec:Asymptotic-properties}, respectively. Later in Section
\ref{sec:Simulation-results}, the finite-sample performance will
be studied using Monte Carlo simulation, comparing different moment
conditions for a range of different ML methods. Finally, the proposed
method will be applied to real-data examples in Section \ref{sec:Applications}.
The proofs are collected in the Appendices.

\section{Model and its assumptions}\label{sec:Model-and-its}

Suppose the data are collected on $N$ individuals. Let observations
$w_{i}=(y_{i},x^{\top}_{i},d^{\top}_{i},z^{\top}_{i})^{\top}$ for
$i=1,...,N$ be independent and identically distributed, where $y_{i}\in Y\subseteq\mathbb{R}$
is the outcome variable, $d_{i}\in D\subseteq\mathbb{R}^{q}$ are
$q$ treatment variables, $z_{i}\in Z\subseteq\mathbb{R}^{q}$ equals
$d_{i}$ for exogenous treatments $d_{i}$ or represents the instrumental
variables (IV) for endogenous treatments $d_{i}$, and $x_{i}=(x_{i1},...,x_{ip})^{\top}\in X\subseteq\mathbb{R}^{p}$
consists of $p$ control variables. Each treatment $d_{ik},k=1,\ldots,q$,
can either be interpreted as the treatment dummy if it is a binary
variable or as the treatment level if it is continuous. Going forward,
we will simply refer to it as the treatment variable.

We focus on the partially linear model (PLM) proposed by \citet{ROBINSON1988}
and extensively studied by \citet{CHERNOZHUKOVETAL2018},
\begin{equation}
y_{i}=d^{\top}_{i}\theta_{0}+g_{0}(x_{i})+\varepsilon_{i},\label{eq:plm-model}
\end{equation}
where $g_{0}$ is a nonlinear nuisance function of $x_{i}$ and $\varepsilon_{i}$
is an unobserved error. In the case of a single continuous treatment,
the target parameter $\theta_{0}$ is the treatment effect or the
average marginal effect of $d_{i}$ such that $d\theta_{0}=E[y_{i}(d)-y_{i}(0)|x_{i}]$,
where $y_{i}(d)$ is the potential realization of the outcome for
individual $i$ with treatment level set to $d$. Similarly for a
single binary treatment, the target parameter is the average treatment
effect $\theta_{0}=E[y_{i}(1)-y_{i}(0)|x_{i}]$ defined by the potential
outcomes $y_{i}(d),d\in\{0,1\}$. Using the model proposed by \citet{CHERNOZHUKOVETAL2018},
$z_{i}$ representing exogenous treatment $d_{i}$ or the IVs for
endogenous treatment $d_{i}$ can be related to $x_{i}$ such that
\[
z_{i}=m_{0}(x_{i})+\nu_{i}
\]
for some nuisance function $m_{0}$ and error $\nu_{i}$ with zero
mean. We also define an additional nuisance function such that $r_{0}(x_{i})=E[d_{i}|x_{i}]$
and thus $d_{i}=r_{0}(x_{i})+\eta_{i}$ for error $\eta_{i}$ with
zero mean. This indicates that, for exogenous treatment levels, we
have $r_{0}(x_{i})=m_{0}(x_{i})$, $\eta_{i}\equiv\nu_{i}$, and $d_{i}=m_{0}(x_{i})+\nu_{i}$.
Furthermore, we also consider the partialled-out form of this partially
linear model (PO-PLM) 
\begin{equation}
y_{i}=(d_{i}-r_{0}(x_{i}))^{\top}\theta_{0}+l_{0}(x_{i})+\varepsilon_{i},\label{eq:po-plm-model}
\end{equation}
where $l_{0}$ is a nuisance function defined by $l_{0}(x_{i})=E[y_{i}|x_{i}]=r_{0}(x_{i})^{\top}\theta_{0}+g_{0}(x_{i})$. 

\subsection{Model assumptions}\label{subsec:Model-assumptions}

Now we will discuss the assumptions required for the identification
and interpretation of $\theta_{0}$. First, we impose several basic
assumptions on the distributions of the errors $\varepsilon_{i}$,
$\nu_{i}$, and $\eta_{i}$ that identify the unknown functions $(g_{0},m_{0})$
or $(l_{0},m_{0},r_{0})$, which are jointly denoted $\tau_{0}$.
Assumption \ref{assu:error-distribution-assumptions} is commonly
used in literature on DML \citep{Ahrensetal2024,CLARKEPOLSELLI2026}
to facilitate ML estimation of unknown functions.
\begin{assumption}
\label{assu:error-distribution-assumptions}The three error terms
$\varepsilon_{i},\nu_{i},\eta_{i}$ satisfy

(a) $E[\varepsilon_{i}|x_{i}]=0$, $E[\eta_{i}|x_{i}]=0$, and $E[\nu_{i}|x_{i}]=0$;

(b) $Var[\varepsilon_{i}|x_{i}]=\sigma^{2}_{\varepsilon}(x_{i})\in(0,\infty)$,
$Var[\nu_{i}|x_{i}]=\sigma^{2}_{\nu}(x_{i})\in(0,\infty)$, and $Var[\eta_{i}|x_{i}]=\sigma^{2}_{\eta}(x_{i})\in(0,\infty)$;
and

(c) $\sup_{x\in\mathbb{R}^{p}}[\max\{\sigma_{\varepsilon}(x),\sigma_{\nu}(x),\sigma_{\eta}(x)\}]<\infty$
and $\inf_{x\in\mathbb{R}^{p}}[\min\{\sigma_{\varepsilon}(x),\sigma_{\nu}(x),\sigma_{\eta}(x)\}]>0$. 
\end{assumption}
Next, we also assume the validity and strength of the instrumental
variables in Assumption \ref{assu:instruments}, covering the exogenous
treatment $d_{i}\equiv z_{i}$ as well as endogenous treatment $d_{i}$
instrumented by $z_{i}$. While the validity and strength of IVs are
standard and identify $\theta_{0}$, DML also requires that IV $z_{i}$
cannot be perfectly predicted by the controls \citep[cf.][]{Ahrensetal2024,CHERNOZHUKOVETAL2018}.
This however follows from Assumption \ref{assu:error-distribution-assumptions}(c).

\begin{assumption}
\label{assu:instruments}For the treatment $d_{i}$ and instrumental
variables $z_{i}$, it holds that 

(a) $E[\varepsilon_{i}|z_{i},x_{i}]=0$; and

(b) $E[Cov(d_{i},z_{i}|x_{i})]\neq0$.
\end{assumption}
Further, we impose the assumptions on the treatment -- conditional
unconfoundedness and the linearity of the treatment effect -- which
are necessary for causal interpretation of $\theta_{0}$ \citep[cf.][]{BODORYETAL2022,CLARKEPOLSELLI2026}.
\begin{assumption}
\label{assu:treatment}The treatment $d_{i}$ satisfies 

(a) $\{y_{i}(d)\}_{d\in D}\perp d_{i}|x_{i}$; and

(b)$E[y_{i}(d)-y_{i}(0)|x_{i}]=d^{\top}\theta_{0}$. 
\end{assumption}
Finally, to extend the standard DML moment conditions in the following
Section \ref{subsec:Moment-conditions} to their robust alternatives,
we add the assumption of conditional symmetry for one or both error
terms, which is a frequently used assumption in nonlinear estimation
of conditional-mean models.
\begin{assumption}
\label{assu:symmetry}Let one of the following conditions hold:

(a) $\varepsilon_{i}$ and $\nu_{i}$ are mutually independent and
symmetrically distributed; or

(b) $\varepsilon_{i}$ and $\nu_{i}$ are mutually independent and
$\varepsilon_{i}$ is symmetrically distributed.
\end{assumption}

\subsection{Estimation}\label{subsec:Moment-conditions}

To estimate $\theta_{0}$ for given nuisance functions $\tau=(g,m)$,
\citet{CHERNOZHUKOVETAL2018} suggests estimating it using the moment
conditions $E\psi(w;\theta,\tau)=0$ with score function 
\begin{equation}
\psi(w;\theta,\tau)=(y-d^{\top}\theta-g(x))(z-m(x)).\label{eq:plm-mc}
\end{equation}
This score can be rewritten in a form based on the PO-PLM as 
\begin{equation}
\psi(w;\theta,\tau)=(y-l(x)-\theta^{\top}(d-r(x)))(z-m(x))\label{eq:plm-pomc}
\end{equation}
with nuisance functions $\tau=(l,r,m)$. Considering only nuisance
functions $\tau$ such that $E\|\tau(x_{i})\|^{2}$ exist and is finite,
it can then be shown that the moment conditions for both scores hold
at the true parameter values: $E[\psi(w;\theta_{0},\tau_{0})]=0$
for $\tau_{0}=(g_{0},m_{0})$ in the former or $\tau_{0}=(l_{0},r_{0},m_{0})$
in the latter score \citep{CHERNOZHUKOVETAL2018}. 

To create a robust version of DML for PLM, we suggest to generalize
the above scores using a function $f(\varepsilon,\nu,x):\mathbb{R}^{1+q+p}\to\mathbb{R}^{q}$
of regression residuals, centred instrumental variables, and control
variables to scores 
\begin{equation}
\psi(w;\theta,\tau|f)=f(y-g(x)-\theta^{\top}d,z-m(x),x)\label{eq:plm-mc-f}
\end{equation}
 and
\begin{equation}
\psi(w;\theta,\tau|f)=f(y-l(x)-\theta^{\top}(d-r(x)),z-m(x),x),\label{eq:plm-pomc-f}
\end{equation}
respectively. At $\theta=\theta_{0}$ and $\tau=\tau_{0}$, they are
both equivalent to $\psi(w_{i};\theta_{0},\tau_{0}|f)=f(\varepsilon_{i},\nu_{i},x_{i})$.
Later, we will verify for the classes of functions $f$ specified
in Assumption \ref{assu:odd-function} below that the corresponding
moment conditions (\ref{eq:plm-mc-f}) and (\ref{eq:plm-pomc-f})
hold and satisfy the Neyman-orthogonality property 
\[
\partial_{\tau}E[f(\varepsilon_{i},\nu_{i},x_{i})][\tau-\tau_{0}]=\partial_{\tau}E[f(y_{i}-l_{0}(x_{i})-\theta^{\top}(d_{i}-r_{0}(x_{i})),z_{i}-m_{0}(x_{i}),x_{i})][\tau-\tau_{0}]=0.
\]

\begin{assumption}
\label{assu:odd-function}For function $f:\mathbb{R}^{1+q+p}\to\mathbb{R}^{q}$,
let there be $f_{\varepsilon\nu}:\mathbb{R}^{1+q}\to\mathbb{R}^{q}$
and $f_{x}:\mathbb{R}^{p}\to\mathbb{R}$ such that $f(\varepsilon,\nu,x)=f_{\varepsilon\nu}(\varepsilon,\nu)f_{x}(x)$
with $\|f_{\varepsilon\nu}(\varepsilon,\nu)\|\le C\|\varepsilon\nu\|,\|f_{x}(x)\|<C$
for all $(\varepsilon,\nu,x)\in\mathbb{R}^{1+q+p}$ and some $C>0$.
If Assumption \ref{assu:symmetry}(a) holds, let function $f$ be
odd in each parameter, $f(\varepsilon,\nu,x)=-f(-\varepsilon,\nu,x)$
and $f(\varepsilon,-\nu,x)=-f(\varepsilon,\nu,x)$, at any value of
$x$. If Assumption \ref{assu:symmetry}(b) holds, let function $f$
be odd in the first parameter, $f(\varepsilon,\nu,x)=-f(-\varepsilon,\nu,x)$
and linear in its second parameter, $f(\varepsilon,\nu,x)=f(\varepsilon,x)\nu$.
\end{assumption}
To verify the mentioned properties of the score functions (\ref{eq:plm-mc-f})
and (\ref{eq:plm-pomc-f}), we also have to assume that the $s$th
moments of all random variables exist  and are finite for $s>5$
\citep[cf.][]{CHERNOZHUKOVETAL2018}.
\begin{assumption}
\label{assu:finite-moments}Let $E[|y_{i}|^{s}]\leq C,E[\|d_{i}\|^{s}]\leq C,\mbox{ and }E[\|z_{i}\|^{s}]\leq C$
for some $C\in(0,\infty)$ and $s>5$.
\end{assumption}
Although the estimation based on the moment conditions (\ref{eq:plm-mc})
and (\ref{eq:plm-pomc}) by the generalized method of moments (GMM)
is standard for known functions $\tau$, the estimation of unknown
functions $\tau$ requires a combination of GMM with sample splitting
\citep[e.g.][]{CHERNOZHUKOVETAL2018,CLARKEPOLSELLI2026} to achieve
the asymptotic behaviour of the $\theta$ estimate that is first-order
independent of the $\tau$ estimates. 

Denoting the full sample of observations $w_{i}=(y_{i},x^{\top}_{i},d^{\top}_{i},z^{\top}_{i})^{\top}$
by $W_{N}=\{w_{i}\}^{N}_{i=1}$, let us partition the observation
indices $\{1,...,N\}$ into $K$ folds $I_{k}$ of equal size $n=N/K$.
We will only use partitions for $K>2$. For folds $k=1,..,K$, we
define the units in the fold by $\mathbb{W}_{k}=\{w_{i}\}_{i\in I_{k}}$
and the units of its complement by $\mathbb{W}^{C}_{k}=\mathbb{W}_{N}\setminus\mathbb{W}_{k}$.
The sample splitting uses $\mathbb{W}_{k}$ to estimate $\theta_{0}$,
while the larger set $\mathbb{W}^{C}_{k}$ is used to estimate the
nuisance functions $\tau_{0}$. For each $k=1,...,K$, we thus construct
the ML estimator $\hat{\tau}_{k}=\hat{\tau}(\mathbb{W}^{C}_{k})$
of the nuisance $\tau_{0}.$ (Note that the folds are mutually exclusive,
$\mathbb{W}_{k}\cap\mathbb{W}_{j}=\emptyset,\forall j\neq k$, and
the complement can thus be written as the union of all other folds
$\mathbb{W}^{C}_{k}=\bigcup_{i\neq k}\mathbb{W}_{i}$.)

For the procedure named DML1 by \citet{CHERNOZHUKOVETAL2018}, one
first constructs the estimator $\check{\theta}_{k}$ of $\theta_{0}$
for each fold $\mathbb{W}_{k}$ that solves $n^{-1}\sum_{i\in I_{k}}\psi(w_{i};\check{\theta}_{k},\hat{\tau}_{k}|f)=0$.
The DML1 estimator is then defined as the mean or median of the $\check{\theta}_{k}$
estimates of the folds: 
\begin{equation}
\tilde{\theta}_{\mu}=K^{-1}\sum_{k\in\{1,...,K\}}\check{\theta}_{k}\quad\text{ and }\quad\tilde{\theta}_{m}=\mbox{med}_{k\in\{1,...,K\}}\check{\theta}_{k}.\label{eq:dml1}
\end{equation}
For the DML2 procedure by \citet{CHERNOZHUKOVETAL2018}, the estimator
$\tilde{\theta}_{mc}$ is defined as the solution of the sample moment
conditions summed up across the individual folds, 
\begin{equation}
\frac{1}{K}\sum^{K}_{k=1}\frac{1}{n}\sum_{i\in I_{k}}\psi(w_{i};\tilde{\theta}_{mc},\hat{\tau}_{k_{i}}|f)]=\frac{1}{N}\sum^{N}_{i=1}\psi(W;\tilde{\theta}_{mc},\hat{\tau}_{k_{i}}|f)=0,\label{eq:dml2}
\end{equation}
where $k_{i}$ represents the fold such that $i\in I_{k_{i}}$. 

To facilitate the analysis of the sample-splitting estimators using
a general ML method, we formulate one additional assumption on the
estimator of the $\tau$ functions. Consider a sequence of random
subsets $I_{n,N}$ of $\{1,\ldots,N\}$ with size $n=N/K$ for $K\geq2$,
and additionally, let $a_{N}\in(0,1)$ and $\varDelta_{N}\in(0,1)$
be arbitrary deterministic sequences converging to 0 for $N\to\infty$.
Then we make the following assumptions on the nuisance function estimator
$\hat{\tau}$ of $\tau_{0}$.
\begin{assumption}
\label{assu:nuisance-estimator}Consider a convex subset $\mathscr{T}$
of some normed vector space such that $E_{x}\|\tau(x_{i})\|^{2}$
for $\tau\in\mathscr{T}$. With probability at least $1-\varDelta_{N}$,
it holds as $N\to\infty$ for estimators $\hat{\tau}=(\hat{g},\hat{m})$
or $\hat{\tau}=(\hat{l},\hat{r},\hat{m})$ of $\tau_{0}=(g_{0},m_{0})\in\mathscr{T}$
or $\tau_{0}=(l_{0},r_{0},m_{0})\in\mathscr{T}$, respectively, and
a sequence $\{I_{n,N}\}^{\infty}_{N=1}$ that $a_{N}=CN^{-1/4-\varrho}$
for some $C,\rho>0$ and

(a) $E_{x}[\|\hat{\tau}(x_{i})-\tau_{0}(x_{i})\|^{4}]<\infty$;

(b) $E_{x}[\|\hat{\tau}(x_{i})-\tau_{0}(x_{i})\|^{2}]\leq a^{2}_{N}$;

(c) $E_{x}[\|\hat{m}(x_{i})-m_{0}(x_{i})\|^{2}]E_{x}[\|\hat{g}(x_{i})-g_{0}(x_{i})\|^{2}]\leq a^{2}_{N}/N$
or\\
 $E_{x}[\|\hat{m}(x_{i})-m_{0}(x_{i})\|^{2}]\{E_{x}[\|\hat{r}(x_{i})-r_{0}(x_{i})\|^{2}]+E_{x}[(\hat{l}(x_{i})-l_{0}(x_{i}))^{2}]\}\leq a^{2}_{N}/N$.
\end{assumption}
Under Assumptions \ref{assu:error-distribution-assumptions}--\ref{assu:treatment}
and \ref{assu:finite-moments}--\ref{assu:nuisance-estimator}, \citet[Lemma 2.6]{CHERNOZHUKOVETAL2018}
have shown that the moment conditions (\ref{eq:plm-mc}) and (\ref{eq:plm-pomc})
satisfy the Neyman-orthogonality condition. Due to the additional
assumption of error symmetry in Assumption \ref{assu:symmetry}, the
stronger result can be derived in the following theorem. 
\begin{thm}
\label{thm:moment-conditions}Under Assumptions \ref{assu:error-distribution-assumptions}--\ref{assu:nuisance-estimator},
consider the moment conditions 
\[
E\psi(w_{i};\theta_{0},\tau_{0}|f)=Ef(y_{i}-d^{\top}_{i}\theta_{0}-g_{0}(x_{i}),z_{i}-m_{0}(x_{i}),x_{i})=0
\]
 and 
\[
E\psi(w_{i};\theta_{0},\tau_{0}|f)=Ef(y_{i}-l_{0}(x_{i})-\theta^{\top}_{0}(d_{i}-r_{0}(x_{i})),z_{i}-m_{0}(x_{i}),x_{i})=0.
\]
 Then the scores $E\psi(w_{i};\theta_{0},\tau_{0}|f)$ satisfy the
Neyman-orthogonality condition on $\mathscr{T}$. 
\end{thm}

\subsection{Examples of moment conditions }\label{subsec:Examples-of-momentconditions}

Let us now provide some examples of functions $f$ that satisfy the
conditions of Theorem \ref{thm:moment-conditions}. The simplest example
of function $f$ defining an alternative moment condition is 
\begin{equation}
f_{me}(\varepsilon,\nu,x)=\text{sign}(\varepsilon)\nu,\label{eq:mede}
\end{equation}
which forms an analog of the median-regression moment condition \citep[cf.][]{HonoreHu2004}.
Although this can provide reasonably reliable estimates for binary
treatment as discussed in Section (\ref{subsec:Breakdown-scores}),
it is not generally reliable, especially in the case of continuous
treatment \citep[cf.][]{CIZEK2016}. Denoting the $k$th element of
$\nu$ by $\nu_{k}$, we will demonstrate in the next sections that
a simple generalization to 
\begin{equation}
f_{mev}(\varepsilon,\nu,x)=\{\text{sign}(\varepsilon\nu_{k})\}^{q}_{k=1},\label{eq:medev}
\end{equation}
can substantially improve robustness of the estimator in that case. 

To improve performance of the method, the sign function can of course
be replaced by a symmetric distribution function $G$ such as $f(\varepsilon,\nu,x)=2G(\varepsilon\nu)-1$.
In such a case, the function $f$ is usually not fully known, but
typically depends on an additional parameter. For example, the Huber
function would result for $c>0$ in the scores
\begin{equation}
f_{he,c}(\varepsilon,\nu,x)=[I(\varepsilon\ge c)+c^{-1}\varepsilon I(-c<\varepsilon<c)-I(\varepsilon\le-c)]\nu\label{eq:hube}
\end{equation}
and 
\begin{equation}
f_{hev,c}(\varepsilon,\nu,x)=\{I(\varepsilon\nu_{k}\ge c)+c^{-1}\varepsilon\nu_{k}I(-c<\varepsilon\nu_{k}<c)-I(\varepsilon\nu_{k}\le-c)]\}^{q}_{k=1}.\label{eq:hubev}
\end{equation}
The parameter $c$ can be fixed (e.g., $c=1$) or estimated as it
is often defined using the variance of error terms, $c=C\sigma_{\varepsilon}$,
for some $C>0$. In the latter case, the feasible scores for a given
estimate $\hat{c}$ of $c$ are denoted $\hat{f}_{c}(\varepsilon,\nu,x)=f_{\hat{c}}(\varepsilon,\nu,x)$
for any function $f_{c}$ depending on parameter $c$. Such a feasible
estimate is typically based on regression residuals evaluated at initial
estimates $\hat{\tau}_{ini}$ and $\hat{\theta}_{ini}$ obtained using
some ML method and fully known moment conditions such as those defined
by $f_{mev}$ or $f_{hev,1}$. We will label all parameters defining
a function $f$ by $\gamma$ and their estimate by $\hat{\gamma}(\hat{\tau}_{ini},\hat{\theta}_{ini})$
to indicate its dependence on the initial parameters. In general,
we also allow parameters $\gamma$ defining function $f_{\gamma}$
to be functions $\gamma(x_{i})$ of explanatory variables, and we
label their estimates $\hat{\gamma}(x_{i};\hat{\tau}_{ini},\hat{\theta}_{ini})$.
This is relevant for example in (\ref{eq:hube})--(\ref{eq:hubev})
if we define $c=C\sigma_{\varepsilon}(x)$ to account for heteroskedasticity. 

Nevertheless, the estimation precision of (\ref{eq:mede})--(\ref{eq:hubev})
is suboptimal such as in the case of normally distributed errors $\varepsilon_{i}$.
One can therefore try to preserve the original linear form of the
moment condition and just reject extreme observations from estimation.
For this purpose, one can apply the following approach pioneered by
\citet{Gervini2002}. For each $k=1,\ldots,q$, let us denote the
distribution functions of $\varepsilon^{2}$ and $(\varepsilon\nu_{k})^{2}$
by $G_{e}$ and $G_{ev,k}$, respectively, while $\Phi_{e}$ and $\Phi_{ev,k}$
are the distributions of $\varepsilon^{2}_{i}$ and $(\varepsilon_{i}\nu_{ik})^{2}$
under some error distributions for which the standard moment estimator
based on (\ref{eq:plm-mc}) performs (close to) optimally, for example,
corresponding to $\varepsilon_{i},\nu_{ik}\sim N(0,\sigma^{2})$.
Suppose that $\lambda_{e}\in(0.5,1]$ and $\lambda_{ev,k}\in(0.5,1]$
denote the largest quantity such that $G_{e}(\lambda_{e})\le\Phi_{e}(\max\{0.99,\lambda_{e}\})$
and $G_{ev,k}(\lambda_{ev,k})\le\Phi_{ev,k}(\max\{0.99,\lambda_{ev,k}\})$
or simply 0.99 if they do not exist. Similarly to \citet{CIZEK2016},
the trimmed moment conditions analogous to (\ref{eq:mede}) and (\ref{eq:medev})
can be defined by 
\begin{equation}
f_{te,\lambda_{e}}(\varepsilon,\nu,x)=\varepsilon\nu\cdot I(\varepsilon^{2}\le G^{-1}_{e}(\lambda_{e}))\label{eq:trime}
\end{equation}
 and 
\begin{equation}
f_{tev,\lambda_{ev,k}}(\varepsilon,\nu,x)=\{\varepsilon\nu_{k}\cdot I((\varepsilon\nu_{k})^{2}\le G^{-1}_{ev,k}(\lambda_{ev,k}))\}^{q}_{k=1}.\label{eq:trimev}
\end{equation}

To construct a feasible moment condition, the fractions $\lambda_{e}$
and $\lambda_{ev,k}$ have to be estimated as described in Appendix
\ref{sec:Adaptive-choice-h} unless they are chosen to be fixed to
a specific value. Additionally for any known values of $\lambda_{e}$
and $\lambda_{ev,k}$, the estimates $\text{\ensuremath{\hat{G}^{-1}_{e}}(\ensuremath{\lambda_{e}}) }$
and $\hat{G}^{-1}_{ev,k}(\lambda_{ev,k})$ of $\text{\ensuremath{G^{-1}_{e}}(\ensuremath{\lambda_{e}}) }$and
$G^{-1}_{ev,k}(\lambda_{ev,k})$ need to be estimated by finding the
$[\lambda_{e}N]$th and $[\lambda_{ev,k}N]$th order statistics of
the corresponding random variables. Hence, the moment conditions (\ref{eq:trime})
and (\ref{eq:trimev}) are not feasible unless the unknown quantities
are replaced by their estimates. More specifically, suppose we obtain
initial estimates $\hat{\tau}_{ini}$ and $\hat{\theta}_{ini}$ using
some ML method and moment condition $f_{mev}$, $f_{hev,1}$, or $f_{tev}$
with some fixed value of $G^{-1}_{ev,k}(\lambda_{ev,k})$. Then we
can evaluate $e_{i}(\theta,\tau)=y_{i}-l_{i}(x)-\theta^{\top}(d_{i}-r(x_{i}))$,
$v_{i}(\tau)=z_{i}-m(x_{i})$, and $ev_{i}(\theta,\tau)=e_{i}(\theta,\tau)v_{i}(\tau)$
to compute $e_{i}(\hat{\theta}_{ini},\hat{\tau}_{ini})$, $ev_{i}(\hat{\theta}_{ini},\hat{\tau}_{ini})$,
and for fixed fractions $\lambda_{e},\lambda_{ev,k}$ or their adaptive
estimates $\hat{\lambda}_{e},\hat{\lambda}_{ev,k}$ described in Appendix
\ref{sec:Adaptive-choice-h}, their corresponding rank statistics
$e^{2}_{[\lambda_{e}N]}(\hat{\theta}_{ini},\hat{\tau}_{ini}),ev^{2}_{[\lambda_{ev,k}N]}(\hat{\theta}_{ini},\hat{\tau}_{ini})$.
The feasible versions of the moment conditions (\ref{eq:trime}) and
(\ref{eq:trimev}) are then based on the scores
\begin{equation}
\hat{f}_{te,\lambda_{e}}(\varepsilon,\nu,x)=e_{i}(\theta,\hat{\tau})v_{i}(\hat{\tau})\cdot I(e^{2}_{i}(\theta,\hat{\tau})\le e^{2}_{[\lambda_{e}N]}(\hat{\theta}_{ini},\hat{\tau}_{ini}))\label{eq:trimef}
\end{equation}
and 
\begin{equation}
\hat{f}_{tev,\lambda_{ev,k}}(\varepsilon,\nu,x)=\{e_{i}(\theta,\hat{\tau})v_{ik}(\hat{\tau})\cdot I(ev^{2}_{ik}(\theta,\hat{\tau})\le ev^{2}_{[\lambda_{ev,k}N]}(\hat{\theta}_{ini},\hat{\tau}_{ini}))\}^{q}_{k=1}.\label{eq:trimevf}
\end{equation}
 In this example, $\gamma=(\lambda_{e},G^{-1}_{e}(\lambda_{e}))$
or $\gamma=(\lambda_{ev,1},\ldots,\lambda_{ev,k},G^{-1}_{ev,k}(\lambda_{ev,1}),\ldots,G^{-1}_{ev,k}(\lambda_{ev,k}))^{\top}$.

The properties of these moment conditions will be studied further
in Sections \ref{sec:Robust-properties} and \ref{sec:Asymptotic-properties}.
Although we have not included specific weighting functions of $x$
in the moment conditions, noting that downweighting of observations
for example on the confidence regions for the control variables is
difficult in a high-dimensional setting, additional weights or functions
of controls $x_{i}$ can be added. For example, including a weighting
function in the above scores can be used to suppress observations,
where the treatment or the instrument would be almost perfectly predicted
and/or where the estimated nuisance functions exhibit discontinuities
or very high derivatives or other violations of the assumptions defining
the function space $\mathscr{T}$.

\section{Robust properties}\label{sec:Robust-properties}

To examine the differences between robustness of various score functions
introduced in Section \ref{sec:Model-and-its}, we first explain how
to quantify robustness in Section \ref{subsec:Breakdown-point}. Later,
we discuss the role of ML methods used to generate covariate values
in the DML1 and DML2 procedures in Section \ref{subsec:Robustness-of-generated-regressors}
and establish the robustness of the moment conditions based on different
score functions in Section \ref{subsec:Breakdown-scores}. 

\subsection{Breakdown point}\label{subsec:Breakdown-point}

In this paper, we focus on estimators that are globally robust, that
is, estimators that are not sensitive to contamination of a positive
fraction of the sample data (contrary to an asymptotically negligible
fraction). Since establishing analytically an estimator's bias is
difficult and requires restrictive assumptions, the global robustness
of an estimator can be measured by its breakdown point (BP) instead.
BP can be defined as the smallest fraction of the data that can be
modified (contamined) such that the estimator no longer reflects information
contained in the remaining unchanged (non-contaminated) observations
\citep{GentonLucas2003}. Data contamination represents here any data
not following model (\ref{eq:plm-model}) with given values of parameters
$\theta$ and nuisance functions $\tau$, be it data errors, outliers,
unlikely outcomes due to heavy-tailed error distributions, or data
following a different model or model (\ref{eq:plm-model}) with different
parameter values.

Similarly to \citet{GentonLucas2003}, BP can be defined asymptotically
using the limit of an estimator $\mathcal{T}$ evaluated at samples
$W_{N}+W^{\epsilon}_{N}(\xi)=\{w_{i}+w^{\varepsilon}_{i}(\xi)\}^{N}_{i=1}$
of size $N$, where $W_{N}=\{w_{i}\}^{N}_{i=1}$ follows model (\ref{eq:plm-model})
with given parameter values, while $W^{\epsilon}_{N}(\xi)=\{w^{\epsilon}_{i}(\xi)\}^{N}_{i=1}$
represents contaminating sample following a data generating process
(DGP) fully determined by a parameter $\xi$ and the probability $\epsilon$
of data contamination. Denoting the limit $\mathcal{T}(\theta,\xi,\epsilon)=\mbox{plim}_{N\to\infty}\mathcal{T}(W_{N}+W^{\epsilon}_{N}(\xi))$,
the asymptotic breakdown point $\epsilon$ of an estimator $\mathcal{T}$
of $\theta$ to a constant $c\not=\theta$ can be defined as 
\begin{equation}
\epsilon^{*}(\mathcal{T}):=\inf_{\epsilon\ge0}\left\{ \epsilon\left|\mathcal{T}(\theta,\xi,\epsilon)=c\right.\right\} .\label{eq:bp.def}
\end{equation}
BP thus characterizes the smallest fraction $\epsilon$ of contamination
that will drive the estimator $\mathcal{T}(\theta,\xi,\epsilon)$
to constant $c$ independent of original sample $W_{N}$ and thus
of the original DGP, where the data contamination is allowed to be
defined by any value of parameter $\xi$. In the models linear with
respect to the parameters such as (\ref{eq:plm-model}), it is sufficient
to consider constants $\|c\|=\infty$ \citep{GentonLucas2003}. Regarding
the contaminating DGP in the presence of random sampling and no time
or cross-sectional dependence, the contamination by independent additive
outliers following some multivariate distribution $G_{\xi}$ with
a parameter $\xi$ is typically considered (e.g., the point-mass distribution
at $\xi$): 
\begin{equation}
W^{\epsilon}_{N}(\xi)=\{w^{\epsilon}_{i}\}^{N}_{i=1},\qquad P(w^{\epsilon}_{i}\not=0)=\epsilon,\qquad P(w^{\epsilon}_{i}\le u|w^{\epsilon}_{i}\not=0)=G_{\xi}(u)\label{eq:cont}
\end{equation}
(the inequality $w^{\epsilon}_{i}\le u$ in (\ref{eq:cont}) is to
be understood elementwise).

While the definition (\ref{eq:bp.def}) of BP is designed for the
parametric estimators of $\theta$, it can be directly adapted to
the local or nonparametric setting. The DML1 and DML2 estimators rely
on ML estimates $\hat{\tau}(x)$, which are estimating function values
$\tau(x)$ at different points $x$. Therefore, we also consider the
conditional version of BP defined by (\ref{eq:bp.def}) at a given
point $x$ and denoted by $\epsilon^{*}(\mathcal{T}|x_{i}=x)$. As
discussed by \citet{Giloni2005}, the conditional BP of an estimator
${\cal T}$ depends additionally on the definition of the neighborhood
$I_{N}(x)$ containing the observations to which the estimator ${\cal T}$
is applied when estimating $\tau(x)$. For observations $W_{N}(x)=\{w_{i}:x_{i}\in I_{N}(x)\}$
and contamination $W^{\epsilon}_{N}(x,\xi)=\{w^{\epsilon}_{i}(\xi):x^{\epsilon}_{i}(\xi)\in I_{N}(x)\},$
we can again denote the probability limit $\mathcal{T}(\tau(x),\xi,\epsilon)=\mbox{plim}_{n\to\infty}\mathcal{T}(W_{n}(x)+W^{\epsilon}_{n}(x,\xi))$
and define the conditional asymptotic breakdown point of an estimator
$\mathcal{T}$ of $\tau(x)$ to a constant $c\not=\tau(x)$ by 
\[
\epsilon^{*}(\mathcal{T}|x_{i}=x):=\inf_{\epsilon\ge0}\left\{ \epsilon\left|\mathcal{T}(\tau(x),\xi,\epsilon)=c\right.\right\} .
\]

\subsection{Robustness of generated regressors}\label{subsec:Robustness-of-generated-regressors}

Given the general concept of ML methods used in this work, we assume
a given (parametric or nonparametric) machine learner is characterized
by the local domain $\{I_{N}(x)\}_{x\in X}$ of observations considered
for estimation at each point $x\in X$ and the corresponding conditional
BP $\{\epsilon^{*}(\mathcal{T}|X=x)\}_{x\in X}$, where $X$ denotes
the support of random vector $x_{i}$. While the parametric machine
learners -- for example, the linear regression or lasso under the
assumption of sparse representation -- correspond to $I_{N}(x)=X$
for all $x\in X$, the ML methods estimating locally -- for example,
the $k$th nearest neighbour estimator, various spline estimators,
or many methods based on the regression trees -- correspond to $I_{N}(x)\to\{x\}$
as $N\to\infty$. For simplicity of notation, we do not formalize
the results below for the machine learners based on the sieve estimation:
their robust properties can be treated analogously to local estimators
and the same results hold since the basis functions forming the sieve
have to become increasingly concentrated on decreasing subsets or
subspaces of the support $X$. 

Although the (conditional) BP has been studied for various estimators
and summarized by characteristics such as the conditional and average
probability of breakdown at some point of the support \citep[e.g.,][]{Giloni2005},
the machine learning in the context of DML is used to generate values
of the dependent variable $y_{i}-\hat{l}(x_{i})$, regressors $d_{i}-\hat{r}(x_{i})$,
and instruments $z_{i}-\hat{m}(x_{i})$. Therefore, we have to introduce
a different measure of robustness: the largest asymptotic fraction
$\varphi^{*}(\mathcal{T},\epsilon)$ of predictions $\hat{\tau}(x_{i})$
that are based on broken-down ML estimates and that can thus be arbitrarily
biased if the fraction of contaminated observations equals $\epsilon\in[0,1)$. 

To introduce a more precise definition of $\varphi^{*}(\mathcal{T},\epsilon)$,
let us first consider a parametrically-specified machine learner and
a fraction $\epsilon$ of contaminated observations. In this case,
the estimator ${\cal T}$ and the corresponding parameter estimates
can break down if the fraction $\epsilon$ of contaminated observation
exceeds the BP $\epsilon^{*}(\mathcal{T})$, $\epsilon\ge\epsilon^{*}(\mathcal{T})$.
Since this implies that at least some parameter estimates will not
converge to their true values due to the data contamination, every
predicted value $\hat{\tau}(x_{i})$ is based on biased or diverging
estimates and can be arbitrarily biased or diverging itself; therefore,
$\varphi^{*}(\mathcal{T},\epsilon)=1$. On the other hand, if $\epsilon<\epsilon^{*}(\mathcal{T})$,
the parameter estimates are not broken down and thus $\varphi^{*}(\mathcal{T},\epsilon)=0$.
Hence, $\varphi^{*}(\mathcal{T},\epsilon)=I\{\epsilon\ge\epsilon^{*}(\mathcal{T})\}$. 

Next, let us consider ML methods estimating $\tau(x)$ locally using
$\{I_{N}(x)\}_{x\in X}$ with shrinking neighbourhood sizes, $\sup_{x}|I_{N}(x)|\to0$
as $N\to\infty$, such as the local linear regression, spline estimators,
or trees in random forests. Let us assume that $g_{x}$ and $g_{\xi}$
represent the marginal generalized probability density functions of
the original covariates $x$ and of the contaminated $x$-observations,
respectively. Then at a given sample size $N$ and fraction $\epsilon$
of contaminated data, the fraction of sample observations in $I_{N}(x)$
at a given $x\in X$ equals $|I_{N}(x)|[(1-\epsilon)g_{x}(x)+\epsilon g_{\xi}(x)]+o(1)$
as $N\to\infty$. At a given point $x\in X$, the estimator thus asymptotically
breaks down if 
\begin{equation}
\epsilon^{*}(\mathcal{T}|x_{i}=x)\le\frac{\epsilon g_{\xi}(x)}{(1-\epsilon)g_{x}(x)+\epsilon g_{\xi}(x)}.\label{eq:local-break}
\end{equation}
If ${\cal T}$ breaks down at $x$, the corresponding predictions
are broken-down as well. Hence, the fraction of predicted observations
based on broken-down estimates equals
\begin{align*}
\varphi^{*}(\mathcal{T},\epsilon)= & \int_{X}I\left\{ \epsilon^{*}(\mathcal{T}|X=x)\le\frac{\epsilon g_{\xi}(x)}{(1-\epsilon)g_{x}(x)+\epsilon g_{\xi}(x)}\right\} [(1-\epsilon)g_{x}(x)+\epsilon g_{\xi}(x)]dx\\
= & E_{\xi}I\left\{ \epsilon^{*}(\mathcal{T}|X=x_{i})\le\frac{\epsilon g_{\xi}(x_{i})}{(1-\epsilon)g_{x}(x_{i})+\epsilon g_{\xi}(x_{i})}\right\} ,
\end{align*}
where $E_{\xi}$ represents an expectation with respect to $x_{i}$
in contaminated data.

Based on these definitions, it is first important to notice that any
local estimator can break down at least at some points of the support.
Since the breakdown point of an equivariant estimator lies in $\epsilon\in[0,1/2]$,
any such estimator can locally break down: (\ref{eq:local-break})
holds whenever $g_{x}(x)\le g_{\xi}(x)$. Second, the number of observations
with broken-down arbitrarily biased predictions $\hat{\tau}(x_{i})$
can be generally larger than the number of contaminated observations.
In the obvious case of $\epsilon^{*}(\mathcal{T}|x_{i}=x)\le\epsilon\le1/2$
for all $x\in X$, a simple choice of $g_{\xi}\equiv g_{x}$ leads
to (\ref{eq:local-break}) being satisfied at every point $x\in X$
and $\varphi^{*}(\mathcal{T},\epsilon)=1>\epsilon$. The general case
is characterized in the following theorem.
\begin{thm}
\label{thm:breakdown-ml}Consider a ML method ${\cal T}_{ML}$ estimating
$\tau(x)=(E(y_{i}|x_{i}=x),E(d_{i}|x_{i}=x),E(z_{i}|x_{i}=x))$ using
local neighborhoods $\{I_{N}(x)\}_{x\in X}$ such that $\sup_{x\in X}|I_{N}(x)|\to0$
as $N\to\infty$. Let the conditional breakdown point of ${\cal T}_{ML}$
be $\{\epsilon^{*}(\mathcal{T}_{ML}|x_{i}=x)\}_{x\in X}$ and define
\[
C(x)=\frac{(1-\epsilon)\epsilon^{*}(\mathcal{T}|x_{i}=x)}{\epsilon(1-\epsilon^{*}(\mathcal{T}|x_{i}=x))}.
\]
If one of the response variables $y_{i},d_{i},z_{i}$ has an unbounded
support, it holds for any data contamination $\epsilon\in[0,1/2]$
that $\varphi^{*}(\mathcal{T},\epsilon)=P(x\in A_{\epsilon})$, where
$A_{\epsilon}=X$ if $\epsilon^{*}(\mathcal{T}|x_{i}=x)\equiv0$,
and otherwise, $A_{\epsilon}\subseteq X$ is such that $\sup_{x\in A_{\epsilon}}\epsilon^{*}(\mathcal{T}|x_{i}=x)\le\inf_{x\in X\backslash A_{\epsilon}}\epsilon^{*}(\mathcal{T}|x_{i}=x)$
and $\int_{A_{\epsilon}}g_{x}(x)C(x)dx=\min\{1,\int_{X}g_{x}(x)C(x)dx\}$
for generalized density $g_{x}(x)$ of original $x_{i}$.
\end{thm}
To interpret the results of Theorem \ref{thm:breakdown-ml}, let
us assume for simplicity that $\epsilon^{*}(\mathcal{T}|x_{i}=x)=\epsilon^{*}$
since then $C(x)\equiv C$ and 
\begin{equation}
\varphi^{*}(\mathcal{T},\epsilon)=P(x\in A_{\epsilon})=\frac{1}{C}=\frac{\epsilon(1-\epsilon^{*})}{(1-\epsilon)\epsilon^{*}}.\label{eq:prediction-breakdown}
\end{equation}
This documents that (i) even an arbitrarily small fractions $\epsilon$
of contaminated data can lead to positive $\varphi^{*}(\mathcal{T},\epsilon)$,
and even for the estimator with the highest BP $\epsilon^{*}(\mathcal{T}|x_{i}=x)=1/2$,
(ii) the fraction $\epsilon$ of contaminated observations can result
in a larger fraction $\epsilon/(1-\epsilon)>\epsilon$ of unreliable
predictions, $\varphi^{*}(\mathcal{T},\epsilon)>\epsilon$ for $\epsilon>0$.
This impact increases quickly with a decreasing (conditional) breakdown
point $\epsilon^{*}$: if $\epsilon^{*}=1/2$, $\epsilon=1/10$ and
$1/4$ correspond to $\varphi^{*}(\mathcal{T},\epsilon)=1/9$ and
$1/3$, respectively, but for $\epsilon^{*}=1/4$ corresponding approximately
to the case of weighted least absolute value estimation \citep{Giloni2006},
the effect of contamination $\epsilon$ is much stronger as $\epsilon=1/10$
or $1/4$ correspond to $\varphi^{*}(\mathcal{T},\epsilon)=1/3$ and
$1$, respectively. This demonstrates that the robustness of the ML
algorithm is very important to minimize the number of unreliable predictions
$\hat{\tau}(x_{i})$, and otherwise, even a rather small number of
erroneous observations can result in a substantial fraction of contaminated
predictions.

As documented later in Section \ref{sec:Simulation-results}, there
are substantial differences in the robustness of various machine learners.
The standard linear regression and lasso are well known to be very
sensitive to atypical observations with asymptotic BP equal to or
close to 0. There are various robust alternative available such as
sparse least trimmed squares \citep{Alfons2013,KURNAZ2018} though.
Similarly, lack of robustness concerns also methods such as gradient
boosting based on the least squares loss; although one can try to
improve these properties by using the absolute loss, for instance,
positive BP would still require some additional weighting analogously
to median regression \citep[cf.][]{Giloni2006}. This is difficult
in high dimensions, and robust gradient boosting needs to be recommended
instead \citep[e.g.,][]{JU2021}. Last example worth mentioning are
frequently used tree-based methods such as random forests which behave
similarly to robust nonparametric regression. While the tree- or smoothing-based
estimators relying on the least-squares loss are non-robust with BP
asymptotically equal to 0, the use of the absolute loss results in
BP up to 0.5 when estimating local constants by trees or nonparametric
smoothers \citep{CizekSadikoglu2020}. 

Finally, note that the above robustness concerns are less pronounced
if the response values are very limited as in the case of the binary
treatment $d_{i}$ or instrument $z_{i}$, but in model (\ref{eq:plm-model}),
this rarely applies to all variables $y_{i},d_{i},z_{i}$ relevant
in Theorem \ref{thm:breakdown-ml}.

\subsection{Breakdown point of score functions}\label{subsec:Breakdown-scores}

Taking the characteristic $\varphi^{*}(\mathcal{T},\epsilon)$ of
a ML method introduced in the previous section as given, we will now
characterize the BP of the DML1 and DML2 estimators. 
\begin{thm}
\label{thm:breakdown-theorem}Under Assumption \ref{assu:error-distribution-assumptions}--\ref{assu:nuisance-estimator},
consider the contamination by independent additive outliers (\ref{eq:cont})
for a contaminating distribution function $G_{\xi}$ with location
parameter $\xi$ and a ML method ${\cal T}_{ML}$ with the asymptotic
fraction $\varphi^{*}(\mathcal{T}_{ML},\epsilon)$ of broken-down
predictions at contamination level $\epsilon\in[0,1]$. Let $\epsilon_{\lambda}>0$
be the smallest value such that $\max\{\epsilon_{\lambda},\varphi^{*}(\mathcal{T}_{ML},\epsilon_{\lambda})\}=1-\lambda$
for $\lambda\in(1/2,1]$ and $\tilde{f}:\mathbb{R}\to\mathbb{R}$
be an odd function uniformly bounded from below and from above. Then
the DML estimator based on the moment condition with the score $\psi(w;\theta,\tau|\tilde{f})$
and sample splitting with $K\ge2$ folds has the following asymptotic
breakdown point:

(1) for the estimators based on $f(\varepsilon,\nu,x)=\varepsilon\nu$,
$\epsilon^{*}(\tilde{\theta}_{\mu})=\epsilon^{*}(\tilde{\theta}_{m})=\epsilon^{*}(\tilde{\theta}_{mc})=0$;

(2) for the estimators based on $f(\varepsilon,\nu,x)=\tilde{f}(\varepsilon)\nu$
such as $f_{me}(\varepsilon,\nu,x)$ in (\ref{eq:mede}) and $f_{he,c}(\varepsilon,\nu,x)$
in (\ref{eq:hube}) for a fixed $c>0$, $\epsilon^{*}(\tilde{\theta}_{\mu})=\epsilon^{*}(\tilde{\theta}_{m})=\epsilon^{*}(\tilde{\theta}_{mc})=0$
if $\nu_{i}$ has an unbounded support;

(3) for the estimators based on $f(\varepsilon,\nu,x)=(\tilde{f}(\varepsilon\nu_{1}),\ldots,\tilde{f}(\varepsilon\nu_{q}))^{\top}$
such as $f_{mev}(\varepsilon,\nu,x)$ in (\ref{eq:medev}) and $f_{hev,c}(\varepsilon,\nu,x)$
in (\ref{eq:hube}) for a fixed $c>0$, $\epsilon^{*}(\tilde{\theta}_{\mu})=\epsilon_{1/2}/K$,
$\epsilon^{*}(\tilde{\theta}_{m})=\epsilon_{1/2}\lfloor K/2\rfloor/K$,
$\epsilon^{*}(\tilde{\theta}_{mc})=\epsilon_{1/2}$. 

(4) for the estimators based on $f(\varepsilon,\nu,x)=f_{te}(\varepsilon,\nu,x)$
in (\ref{eq:trime}) with $\lambda\in(1/2,1]$, $\epsilon^{*}(\tilde{\theta}_{\mu})=\epsilon^{*}(\tilde{\theta}_{m})=\epsilon^{*}(\tilde{\theta}_{mc})=0$
if $\nu_{i}$ has an unbounded support;

(5) for the estimators based on $f(\varepsilon,\nu,x)=f_{tev}(\varepsilon,\nu,x)$
in (\ref{eq:trimev}) with $\lambda\in(1/2,1]$, $\epsilon^{*}(\tilde{\theta}_{\mu})=\epsilon_{\lambda}/K$,
$\epsilon^{*}(\tilde{\theta}_{m})=\epsilon_{\lambda}\lfloor K/2\rfloor/K$,
$\epsilon^{*}(\tilde{\theta}_{mc})=\epsilon_{\lambda}$. 
\end{thm}
Theorem \ref{thm:breakdown-theorem} formulates several important
observations. First, the asymptotic breakdown point of the standard
DML estimators proposed by \citet{CHERNOZHUKOVETAL2018} is 0 and
thus the method cannot withstand a positive fraction of data contamination.
Focusing first on the case of continuous instruments, the same claim
holds also for the DML based on the sign-of-residuals scores $\psi(w_{i},\theta,\tau|f_{me})$
and for the DML with trimmed-residuals scores $\psi(w_{i},\theta,\tau|f_{te})$. 

Second, the only methods that exhibit positive breakdown point for
general continuous instruments are the DML methods applying a bounded
function such as the sign and Huber function or trimming to the whole
moment condition. The asymptotic BP is the same in both cases if the
initial choice of trimming is $\lambda_{0}=1/2$. In both cases, BP
depends also on the sample-splitting scheme used for estimation with
DML2 achieving the largest BP and DML1 averaging the individual estimates
achieving the smallest BP.

Third, the robustness of any methods with a positive BP critically
depends on the employed ML method and its $\varphi^{*}(\mathcal{T}_{ML},\epsilon)$.
If the ML method exhibits uniformly conditional breakdown point $1/2$,
$\varphi^{*}(\mathcal{T}_{ML},1/3)=1/2$ by (\ref{eq:prediction-breakdown})
and the asymptotic breakdown point $\epsilon_{1/2}=1/3$. If the ML
method has its conditional breakdown point at least $1/4$, $\varphi^{*}(\mathcal{T}_{ML},1/7)=1/2$
by (\ref{eq:prediction-breakdown}) and the asymptotic breakdown point
$\epsilon_{1/2}=1/7$. The breakdown point of DML can thus become
arbitrarily close to zero if the ML method is not sufficiently robust
itself. 

Finally, the situation is more complex in the case of treatments and
instruments that are discrete, most typically binary. On the one hand,
the use of score functions based on (\ref{eq:medev}) and (\ref{eq:trimev})
are not advisable due to the loss of the Neyman-orthogonality property.
On the other hand, score functions using (\ref{eq:mede}) and (\ref{eq:trime})
can be applied and have a positive BP if the employed ML method guarantees
bounded predictions within $[0,1]$ as discussed in the proof of Theorem
\ref{thm:breakdown-theorem}. This is because (i) if the instrument
values are restricted to be binary 0 and 1 and (ii) if the ML method
guarantees the predictions to be in the interval $[0,1]$ (e.g., random
forest or Nadaraya-Watson estimators), the transformed instrumental
variable $z_{i}-\hat{m}(x_{i})\in[0,1]$, the claims in Theorem \ref{thm:breakdown-theorem},
points (2) and (4), do not apply, and the DML procedure still exhibits
a positive BP similarly to weighted median regression \citep{Giloni2006}.
See Section \ref{sec:Simulation-results} for further details.

\section{Asymptotic properties}\label{sec:Asymptotic-properties}

Given that the score functions (\ref{eq:plm-mc-f}) and (\ref{eq:plm-pomc-f})
used for the DML1 and DML2 estimation in (\ref{eq:dml1}) and (\ref{eq:dml2})
were introduced using a general function $f$, we need to introduce
additional assumptions on the function $f$ to guarantee the asymptotic
normality of the estimators. As discussed in Section \ref{subsec:Examples-of-momentconditions},
the function $f_{\gamma}$ defining the moment conditions can also
depend on some parameters $\gamma$. We will first discuss the estimation
with a known function $f$ or with $f_{\gamma_{0}}$ at the true values
of auxiliary parameters $\gamma=\gamma_{0}$, which corresponds to
feasible estimation for fully known functions such as (\ref{eq:mede})
and (\ref{eq:medev}) and to infeasible estimation for functions depending
on auxiliary parameters $\gamma$ such as (\ref{eq:hube})--(\ref{eq:trimev}).
In both cases, we write simply refer to the function by $f$. Later,
we study the feasible estimation, where the score functions $\psi(w_{i};\theta_{0},\tau_{0}|f_{\gamma})$
of DML1 and DML2 depend on the estimates of the auxiliary parameters
$\gamma$ via $f_{\gamma}$, and establish conditions on the auxiliary-parameter
estimates under which the feasible and infeasible DML1 and DML2 estimates
are first-order asymptotically equivalent.

First, we define sufficient conditions on functions $f$ to guarantee
the Donsker property for the class of moment score functions it generates.
Separate variants of the assumption cover the cases with function
$f$ being smooth, piecewise Lipschitz with kinks, and piecewise monotonic
with discontinuities with respect to $\varepsilon$ or $\varepsilon$
and $\nu$.
\begin{assumption}
\label{assu:monotonicity-continuity}Let $f:\mathbb{R}^{1+q+p}\to\mathbb{R}^{q}$
be piecewise twice differentiable with respect to its first two parameters
on their support partitioned into a finite number of hyperrectangles,
$f(\varepsilon,\nu,x_{i})$ is uniformly bounded for any given values
$(\varepsilon,\nu^{\top})^{\top}\in\mathbb{R}^{1+q}$, and $f(\varepsilon_{i},\nu_{i},x_{i})$
and its first- and second-order derivatives with respect to $\varepsilon$
and $\nu$ have finite expectations. We also assume that one of the
following statements hold:

(a) $f:\mathbb{R}^{1+q+p}\to\mathbb{R}^{q}$ be piecewise coordinate-wise
monotonic and the distribution function of $(\varepsilon_{i},\nu_{i})$
conditional on $x_{i}$ is twice differentiable with respect to $\varepsilon_{i}$
and $\nu_{i}$ and its first- and second-order derivatives are uniformly
bounded and have finite expectations;

(b) $f:\mathbb{R}^{1+q+p}\to\mathbb{R}^{q}$ be monotonic and Lipschitz
in its first two arguments, $\|f(\varepsilon_{i},\nu_{i},x_{i})-f(\varepsilon^{'}_{i},\nu^{'}_{i},x_{i})\|\le M(x_{i})\|(\varepsilon_{i},\nu^{\top}_{i})^{\top}-(\varepsilon^{'}_{i},\nu^{'\top}_{i})^{\top}\|$,
where $E|M(x_{i})|<\infty$, and the distribution function of $(\varepsilon_{i},\nu_{i})$
is continuously differentiable; 

(c) $f:\mathbb{R}^{1+q+p}\to\mathbb{R}^{q}$ be twice differentiable
on its whole support and Lipschitz in its first two argument, $\|f(\varepsilon_{i},\nu_{i},x_{i})-f(\varepsilon^{'}_{i},\nu^{'}_{i},x_{i})\|\le M(x_{i})\|(\varepsilon_{i},\nu^{\top}_{i})^{\top}-(\varepsilon^{'}_{i},\nu^{'\top}_{i})^{\top}\|$,
where $E|M(x_{i})|<\infty$;

(d) $f:\mathbb{R}^{1+q+p}\to\mathbb{R}^{q}$ be piecewise monotonic
in its first argument, twice differentiable and Lipschitz in its second
argument, and the distribution function of $\varepsilon_{i}$ conditional
on $(\nu_{i},x_{i})$ is twice differentiable with respect to $\varepsilon_{i}$
and its first- and second-order derivatives are uniformly bounded
and have finite expectations;
\end{assumption}
Next, the standard assumptions required for the asymptotic normality
of the GMM estimators based on DML1 and DML2 are listed. Given a general
function $f$, these include also the full-rank identification assumption.
\begin{assumption}
\label{assu:jacobian-variance}Let us assume that for some $c>0$
and $\delta>0$, it holds that

(a) $U(\theta_{0},\delta)\subset\Theta$ given the compact parameter
space $\Theta$;

(b) \textup{\emph{Jacobian $J_{0}=[\partial E\psi(w_{i};\theta_{0},\tau_{0}|f)/\partial\theta^{\top}]$
has bounded strictly positive singular values and}} $2\|E\psi(w_{i};\theta,\tau|f)\|\ge\min\{c,\|J_{0}(\theta-\theta_{0})\|\}$;

(c) variance matrix $V_{0}=E\psi(w_{i};\theta_{0},\tau_{0}|f)\psi(w_{i};\theta_{0},\tau_{0}|f)^{\top}$
exist and is positive definite.
\end{assumption}
Under the above stated assumptions, it is possible to establish the
asymptotic normality of the DML1 and DML2 estimators as in \citet{CHERNOZHUKOVETAL2018}
given that the function $f$ is assumed to be known now.
\begin{thm}
\label{thm:infeasible-cdf}Under Assumptions \ref{assu:error-distribution-assumptions}--\ref{assu:jacobian-variance},
the DML1 and DML2 estimators $\tilde{\theta}_{\mu}$ and $\tilde{\theta}_{mc}$
are asymptotically normal as $N\to\infty$:
\[
\sqrt{n}(\tilde{\theta}_{\mu}-\theta_{0})\stackrel{d}{\to}N(0,J^{-1}_{0}V_{0}J^{-1\top}_{0}),\quad\sqrt{n}(\tilde{\theta}_{mc}-\theta_{0})\stackrel{d}{\to}N(0,J^{-1}_{0}V_{0}J^{-1\top}_{0}).
\]
(For the asymptotic distribution of $\tilde{\theta}_{m}$, see Appendix
\ref{sec:Proofs-of-asymptotic}.)
\end{thm}
The results of Theorem \ref{thm:infeasible-cdf} directly apply to
the sign score functions (\ref{eq:mede}) and (\ref{eq:medev}) or
the Huber functions (\ref{eq:hube}) and (\ref{eq:hubev}) with a
fixed value of constant $c$, but other examples of the moment functions
depend on parameters such as the error variance in (\ref{eq:hube})
and (\ref{eq:hubev}) or squared error quantile in (\ref{eq:trime})
and (\ref{eq:trimev}) that has to be estimated. Given that these
quantities are typically estimated using the regression residuals
in model (\ref{eq:plm-model}) at an initial estimator of $\theta_{0}$,
their convergence rate is typically lower than that of $\tilde{\theta}$
since they depend on the ML estimate of $\hat{\tau}$. Their use can
therefore substantially affect the asymptotic distribution unless
the score functions and moment conditions satisfy the Neyman-orthogonality
property with respect to these initial estimators. This property holds
if the parameters $\gamma$ defining function $f_{\gamma}$ are such
that the corresponding moment conditions are valid for any value of
$\gamma$ from its parameter space as in the examples introduced in
Section \ref{subsec:Examples-of-momentconditions}. The additional
assumptions on the parameters $\gamma$ and their estimates are summarized
in the following assumption. Let us recall that parameters $\gamma$
are considered to be functions of the explanatory variables $x_{i}$
in the most general case, and since they typically depend on the data
generating process and thus values of parameter $\theta$ and functions
$\tau$, we denote them $\gamma(x_{i};\theta,\tau)$ whenever this
dependence is relevant. The estimate of parameters or parameter functions
$\hat{\gamma}(x_{i};\hat{\theta},\hat{\tau})$ is then typically computed
using some initial estimates $\hat{\theta},\hat{\tau}$, see Section
\ref{subsec:Examples-of-momentconditions} for details.

\begin{assumption}
\label{assu:gamma-assumptions}Let multivariate functions $\gamma(x)=\gamma(x;\theta,\tau)$
belong to a convex subset $\mathscr{G}$ of some normed vector space.
$\mathscr{G}$ only contains uniformly bounded elements $\gamma\in\mathscr{G}$
such that Assumptions \ref{assu:symmetry}, \ref{assu:odd-function},
and \ref{assu:monotonicity-continuity} hold for the moment functions
$\psi(w_{i};\theta_{0},\tau_{0}|f_{\gamma})$ defined by $f_{\gamma}$
uniformly in $\gamma$. Additionally, Assumption \ref{assu:jacobian-variance}
holds for the moment function $\psi(w_{i};\theta_{0},\tau_{0}|f_{\gamma_{0}})$
defined by $f_{\gamma_{0}}$ and $\gamma_{0}(x_{i})=\gamma(x_{i};\theta_{0},\tau_{0})$.
Finally given Assumption \ref{assu:monotonicity-continuity}, $f_{\gamma}$
is assumed to have the following form with respect to function $\gamma\in\mathscr{G}$
for some $K_{\varepsilon},K_{\nu},J_{\varepsilon},J_{\nu}\in\mathbb{N}_{0}$:
\begin{align*}
f_{\gamma}(\varepsilon,\nu,x) & =f_{c}(\varepsilon,\nu,x;\gamma)\\
 & +\sum^{K_{\varepsilon}}_{k=1}f_{\varepsilon k}(\varepsilon,\nu,x;\gamma)I(\varepsilon\ge\kappa^{\top}_{\varepsilon j}\gamma(x))+\sum^{J_{\varepsilon}}_{j=1}J_{\varepsilon j}(x)I(\varepsilon\ge\kappa^{\top}_{\varepsilon j}\gamma(x))\\
 & +\sum^{K_{\nu}}_{k=1}f_{\nu k}(\varepsilon,\nu,x;\gamma)I((\varepsilon,\nu^{\top})^{\top}\ge\kappa^{\top}_{vj}\gamma(x))\\
 & +\sum^{J_{\nu}}_{j=1}J_{\nu j}(x)I((\varepsilon,\nu^{\top})^{\top}\ge\kappa^{\top}_{vj}\gamma(x)),
\end{align*}
 where $f_{c}$, $f_{\varepsilon k}$, $k=1,\ldots,K_{\varepsilon}$,
and $f_{\nu k}$,$k=1,\ldots,K_{\nu}$, represent the twice differentiable
components of piecewise differentiable$f_{\gamma}$, $J_{\varepsilon j}$,$j=1,\ldots,J_{\varepsilon}$,
and $J_{vj}$,$j=1,\ldots,J_{\nu}$, are uniformly bound functions
representing the discontinuities of $f_{\gamma}$, and vectors $\kappa_{\varepsilon j}$
and $\kappa_{\nu j}$ represent fixed finite real vectors and matrices.
\end{assumption}
Assumption \ref{assu:gamma-assumptions} is formulated generally for
function $f_{\gamma}$ depending on a vector function $\gamma$ to
be estimated. In the standard examples in Section \ref{subsec:Examples-of-momentconditions},
the moment conditions depend on some finite-dimensional parameters
$\gamma$, which can be represented by constant functions. Given generality
of functions $\gamma$, Assumption \ref{assu:gamma-assumptions} further
imposes sufficient assumptions for the parameter space $\mathscr{G}$
to contain only values such that the moment conditions stay valid,
Neyman-orthogonal, and uniquely identify the parameters. Finally,
functions $f_{\gamma}$ are assumed to be either differentiable with
respect to $\gamma$ or to be affected by $\gamma$ via indicator
functions similarly to the examples provided in Section \ref{subsec:Examples-of-momentconditions}
to accommodate functions with a finite number of kinks or discontinuities.
\begin{thm}
\label{thm:feasible-cdf}Under Assumptions \ref{assu:error-distribution-assumptions}--\ref{assu:jacobian-variance},
consider the DML1 and DML2 estimators $\tilde{\theta}_{\mu}$, $\tilde{\theta}_{m}$,
and $\tilde{\theta}_{mc}$ with moment conditions defined by the score
function $\psi(w_{i};\theta_{0},\tau_{0}|f_{\gamma})$ that satisfies
all assumptions for any value $\gamma(\theta,\tau)$ from a compact
parameter space $\mathscr{G}$. Additionally, the parameter value
$\gamma(x;\theta,\tau)$ is locally Lipschitz at $\theta_{0}$ and
$\tau_{0}$, $E_{x}\|\gamma(x;\theta,\tau)-\gamma(x;\theta_{0},\tau_{0})\|<C[\|\theta-\theta_{0}\|+E_{x}\|\tau(x_{i})-\tau_{0}(x_{i})\|]$
for some $C>0$, and for $N\to\infty$, its estimator $\hat{\gamma}$
is consistent at $\theta_{0}$ and $\tau_{0}$, $E_{x}\|\hat{\gamma}(x_{i};\theta_{0},\tau_{0})-\gamma(x_{i};\theta_{0},\tau_{0})\|\stackrel{P}{\to}0$,
and stochastically equicontinuous for $C_{1},C_{2}>0$ and $a_{N}$
defined in Assumption \ref{assu:nuisance-estimator}, 
\[
\sup_{\|\theta-\theta_{0}\|\le C_{1}a_{N},\|\tau-\tau_{0}\|\le C_{2}a_{N}}\|[\hat{\gamma}(x_{i};\theta,\tau)-\gamma(x_{i};\theta,\tau)]-[\hat{\gamma}(x_{i};\theta_{0},\tau_{0})-\gamma(x_{i};\theta_{0},\tau_{0})]\|=O_{p}(a_{N}).
\]

 \noindent If the initial estimators are $a_{N}$-consistent, $\|\hat{\theta}_{ini}-\theta\|=O_{p}(a_{N})$
and $E_{x}\|\hat{\tau}_{ini}-\tau_{0}\|=a_{N}$ as $N\to\infty$,
then the DML1 and DML2 estimators $\hat{\theta}_{\mu}$ and $\hat{\theta}_{mc}$
are asymptotically normal as $N\to\infty$:
\[
\sqrt{n}(\tilde{\theta}_{\mu}-\theta_{0})\stackrel{d}{\to}N(0,J^{-1}_{0}V_{0}J^{-1\top}_{0}),\quad\sqrt{n}(\tilde{\theta}_{mc}-\theta_{0})\stackrel{d}{\to}N(0,J^{-1}_{0}V_{0}J^{-1\top}_{0}).
\]
(For the asymptotic distribution of $\tilde{\theta}_{m}$, see Appendix
\ref{sec:Proofs-of-asymptotic}.)
\end{thm}
Theorem \ref{thm:feasible-cdf} establishes that the proposed feasible
DML1 and DML2 estimators defined by an estimate $\hat{\gamma}(x_{i};\hat{\theta}_{ini},\hat{\tau}_{ini})$
have the same asymptotic distribution as the infeasible estimators
in Theorem \ref{thm:infeasible-cdf}; while consistency of $\hat{\tau}_{ini}$
is imposed by Assumption \ref{assu:nuisance-estimator}, consistency
$\hat{\theta}_{ini}$ follows from Theorem \ref{thm:infeasible-cdf}.
Additionally, the parameter estimator $\hat{\gamma}(x_{i};\theta,\tau)$
is assumed to be locally Lipschitz and consistent, which can be easily
verified in many practical situations; examples in Section \ref{subsec:Examples-of-momentconditions}
involved finite-dimensional parameters $\gamma$ such as population
error variance or quantiles that are estimated using regression residuals
obtained for the initial estimates $\hat{\theta}_{ini},\hat{\tau}_{ini}$.

\section{Simulation results}\label{sec:Simulation-results}

We now evaluate the finite-sample performance of the proposed and
existing estimators by Monte Carlo simulations. Data are generated
using model (\ref{eq:plm-model}) with an exogenous univariate treatment
$d_{i}=z_{i}$ and $p\in\{10,50\}$ explanatory variables. The sample
sizes are $N=250,500,1000$. There are 4 data generating processes
(DGP) used in this study: two with continuous treatment and regression
functions $g_{0}$ and $m_{0}$ with homoskedastic and heteroskedasticity
errors, one with binary regression function $g_{0}$, and one with
binary treatment $d_{i}$. These processes are defined as follows
using control variables $x_{i}\sim N(0,I_{p})$ and error terms $\eta_{i}\sim N(0,1)$
and $\varepsilon_{i}\sim N(0,1)$ as follows.
\begin{description}
\item [{DGP1}] $y_{i}=d^{\top}_{i}\theta_{0}+g_{0}(x_{i})+\varepsilon_{i}=d_{i}+0.1x_{i1}x_{i2}-0.5x_{i3}x_{i4}+0.4x^{2}_{i5}+x_{i6}+\varepsilon_{i}$
and $d_{i}=r_{0}(x_{i})+\eta_{i}=0.2x_{i1}x_{i2}+0.4x^{2}_{i2}-x_{i3}+0.2\exp(x_{i4})+\eta_{i}$
with $p=50$. 
\item [{DGP2}] the same as DGP1, but with $\eta_{i}\sim N(0,(r_{0}(x_{i})+1)^{2}/\sum^{N}_{i=1}(r_{0}(x_{i})+1)^{2})$
and $\varepsilon_{i}\sim N(0,(d_{i}+g_{0}(x_{i})+1)^{2}/\sum^{N}_{i=1}(d_{i}+g_{0}(x_{i})+1)^{2})$
with $p=50$.
\item [{DGP3}] $y_{i}=d^{\top}_{i}\theta_{0}+g_{0}(x_{i})+\varepsilon_{i}=d_{i}+I[x_{i1}>0.3]I[x_{i2}>0]I[x_{i3}>-1]+\varepsilon_{i}$
and $d_{i}=r_{0}(x_{i})+\eta_{i}=(1+e^{x_{i1}})^{-1}-(1+e^{x_{i2}})^{-1}+0.5x_{i3}+0.25x_{i4}-0.5x_{i5}+\eta_{i}$
with $p=50$.
\item [{DGP4}] $y_{i}=d^{\top}_{i}\theta_{0}+g_{0}(x_{i})+\varepsilon_{i}=d_{i}+x_{i1}/3+x_{i2}/3+x_{i3}/3+\varepsilon_{i}$
and $d_{i}=I[r_{0}(x_{i})+\eta_{i}>0]=I[x_{i1}/3+x_{i2}/3+x_{i3}/3+\eta_{i}>0]$
with $p=10$. 
\end{description}
If data contamination is present, the values of 10\% observations
in variables $x_{i}$, $d_{i}$, or $y_{i}$ used in the respective
regression model are replaced by values generated from the distribution
with location $l\in\{3,10\}$ as indicated in Table \ref{Table 1 - contamination}.
In the text, results with $l=10$ are presented, while the qualitatively
similar results for $l=3$ are reported in Appendix \ref{sec:Appendix-simulation}.

For each DGP, simulations are based on 250 generated samples, and
for all estimators, are compared by means of their mean bias and root
mean squared error (RMSE). In the following simulation results, we
compare five different moment conditions for different machine learning
methods. Next to the standard moment condition (\ref{eq:plm-pomc})
(\emph{Std}), we employ the moment conditions defined by (\ref{eq:mede})
and labelled \emph{Me}, (\ref{eq:medev}) labelled \emph{Mev}, (\ref{eq:trimef})
labelled \emph{Te}, and (\ref{eq:trimevf}) labelled \emph{Tev} with
the trimming parameter $\lambda$ estimated as described in Appendix
\ref{sec:Adaptive-choice-h} for the initial value $\lambda_{0}=0.6$.
In all cases, the DML2 procedure is discussed here; the results for
DML1 are reported in Appendix \ref{sec:Appendix-simulation}.

\begin{table}
\caption{Overview of the data contamination schemes; $N$ and $Be$ represent
the Gaussian and Bernoulli distributions.}
\label{Table 1 - contamination}
\centering{}%
\begin{tabular}{cccccccc}
\hline 
 & \multicolumn{3}{c}{DGP1--DGP3} &  & \multicolumn{3}{c}{DGP4}\tabularnewline
\cline{2-4}\cline{6-8}
 & $x_{i}$ & $d_{i}$ & $y_{i}$ &  & $x_{i}$ & $d_{i}$ & $y_{i}$\tabularnewline
\hline 
$Clean$ & -- & -- & -- &  & -- & -- & --\tabularnewline
$X$ & $N(l,1)$ & -- & -- &  & $N(l,1)$ & -- & --\tabularnewline
$D$ & -- & $N(l,1)$ & -- &  & -- & $Be(0.5)$ & --\tabularnewline
$Y$ & -- & -- & $N(l,1)$ &  & -- & -- & $N(l,1)$\tabularnewline
$XD$ & $N(-l,1)$ & $N(-l,1)$ & -- &  & $N(-l,1)$ & $Be(0.5)$ & --\tabularnewline
$XY$ & $N(l,1)$ & -- & $N(-l,1)$ &  & $N(l,1)$ & -- & $N(-l,1)$\tabularnewline
$DY$ & -- & $N(l,1)$ & $N(-l,1)$ &  & -- & $Be(0.5)$ & $N(-l,1)$\tabularnewline
$XDY$ & $N(-l,1)$ & $N(l,1)$ & $N(l,1)$ &  & $N(-l,1)$ & $Be(0.5)$ & $N(l,1)$\tabularnewline
\hline 
\end{tabular}
\end{table}

We apply these methods to several machine learners, namely random
forests (RF) with 500 trees of depth 10, lasso (Lasso), its robust
equivalent the sparse least trimmed squares \citep[SLTS,][]{Alfons2013},
least squares (LS), and gradient boosting (XB) with learning rate
0.2 and tree depth 6; in the case of binary treatment, SLTS is replaced
by the robust sparse logistic regression \citep[ELTS,][]{KURNAZ2018}.
In the case of RF, we report results both for the mean (RFSqr) and
median (RFAbs) RF; for predicting the binary treatment, the mean RF
is always used though. In the case of gradient boosting, we report
results both with the absolute loss (XBAbs) and square loss (XBSqr)
functions; for modelling binary treatment, the absolute loss is replaced
by the Huber loss with constant 1. For the sparse estimators such
as Lasso, SLTS, ELTS, we have estimated the models both with the baseline
variables as well as with their squares and interactions. The penalty
parameters are selected by the Bayesian information criterion. For
all methods, other choices of tuning parameters or basis functions
were tested and led to comparable results. 

\begin{table}
\begin{centering}
\caption{The bias of all DML2 estimators of $\theta_{0}$ for $DGP1$ with
sample size $500$.}
\label{Table 2}
\par\end{centering}
\centering{}%
\begin{tabular}{ll|rrrrrrrr}
\hline 
 &  & \multicolumn{8}{c}{$10\%$ Contamination, $l=10$}\tabularnewline
\cline{4-10}
MC & ML & $Clean$ & $X$ & $D$ & $Y$ & $XD$ & $XY$ & $DY$ & $XDY$\tabularnewline
\hline 
\foreignlanguage{american}{Std} & \foreignlanguage{american}{RFSqr} & \foreignlanguage{american}{0.025} & \foreignlanguage{american}{0.028} & \foreignlanguage{american}{-0.876} & \foreignlanguage{american}{-0.106} & \foreignlanguage{american}{-0.074} & \foreignlanguage{american}{-0.070} & \foreignlanguage{american}{-1.863} & \foreignlanguage{american}{-0.050}\tabularnewline
 & \foreignlanguage{american}{RFAbs} & \foreignlanguage{american}{0.022} & \foreignlanguage{american}{0.029} & \foreignlanguage{american}{-0.866} & \foreignlanguage{american}{-0.076} & \foreignlanguage{american}{-0.061} & \foreignlanguage{american}{-0.079} & \foreignlanguage{american}{-1.855} & \foreignlanguage{american}{-0.063}\tabularnewline
 & \foreignlanguage{american}{Lasso} & \foreignlanguage{american}{0.004} & \foreignlanguage{american}{0.024} & \foreignlanguage{american}{-0.890} & \foreignlanguage{american}{-0.064} & \foreignlanguage{american}{-0.378} & \foreignlanguage{american}{-0.092} & \foreignlanguage{american}{-1.865} & \foreignlanguage{american}{-0.364}\tabularnewline
 & \foreignlanguage{american}{SLTS} & \foreignlanguage{american}{0.011} & \foreignlanguage{american}{0.012} & \foreignlanguage{american}{-0.783} & \foreignlanguage{american}{-0.081} & \foreignlanguage{american}{-0.840} & \foreignlanguage{american}{-0.118} & \foreignlanguage{american}{-1.727} & \foreignlanguage{american}{-1.726}\tabularnewline
 & \foreignlanguage{american}{LS} & \foreignlanguage{american}{0.002} & \foreignlanguage{american}{0.008} & \foreignlanguage{american}{-0.901} & \foreignlanguage{american}{-0.107} & \foreignlanguage{american}{-0.375} & \foreignlanguage{american}{-0.100} & \foreignlanguage{american}{-1.927} & \foreignlanguage{american}{-0.362}\tabularnewline
 & \foreignlanguage{american}{XBAbs} & \foreignlanguage{american}{-0.046} & \foreignlanguage{american}{-0.047} & \foreignlanguage{american}{-0.859} & \foreignlanguage{american}{-0.105} & \foreignlanguage{american}{-0.363} & \foreignlanguage{american}{-0.130} & \foreignlanguage{american}{-1.784} & \foreignlanguage{american}{-0.408}\tabularnewline
 & \foreignlanguage{american}{XBSqr} & \foreignlanguage{american}{-0.016} & \foreignlanguage{american}{-0.020} & \foreignlanguage{american}{-0.847} & \foreignlanguage{american}{-0.068} & \foreignlanguage{american}{-0.283} & \foreignlanguage{american}{-0.111} & \foreignlanguage{american}{-1.749} & \foreignlanguage{american}{-0.359}\tabularnewline
\hline 
\foreignlanguage{american}{Te} & \foreignlanguage{american}{RFSqr} & \foreignlanguage{american}{0.023} & \foreignlanguage{american}{0.029} & \foreignlanguage{american}{-0.872} & \foreignlanguage{american}{0.029} & \foreignlanguage{american}{-0.048} & \foreignlanguage{american}{-0.064} & \foreignlanguage{american}{-1.801} & \foreignlanguage{american}{-0.054}\tabularnewline
 & \foreignlanguage{american}{RFAbs} & \foreignlanguage{american}{0.019} & \foreignlanguage{american}{0.021} & \foreignlanguage{american}{-0.547} & \foreignlanguage{american}{0.020} & \foreignlanguage{american}{-0.049} & \foreignlanguage{american}{-0.069} & \foreignlanguage{american}{-0.837} & \foreignlanguage{american}{-0.056}\tabularnewline
 & \foreignlanguage{american}{Lasso} & \foreignlanguage{american}{0.004} & \foreignlanguage{american}{0.021} & \foreignlanguage{american}{-0.871} & \foreignlanguage{american}{0.057} & \foreignlanguage{american}{-0.206} & \foreignlanguage{american}{-0.018} & \foreignlanguage{american}{-1.541} & \foreignlanguage{american}{-0.127}\tabularnewline
 & \foreignlanguage{american}{SLTS} & \foreignlanguage{american}{0.012} & \foreignlanguage{american}{0.012} & \foreignlanguage{american}{-0.356} & \foreignlanguage{american}{0.021} & \foreignlanguage{american}{-0.352} & \foreignlanguage{american}{-0.001} & \foreignlanguage{american}{-0.750} & \foreignlanguage{american}{-0.623}\tabularnewline
 & \foreignlanguage{american}{LS} & \foreignlanguage{american}{0.007} & \foreignlanguage{american}{0.010} & \foreignlanguage{american}{-0.896} & \foreignlanguage{american}{-0.007} & \foreignlanguage{american}{-0.278} & \foreignlanguage{american}{-0.048} & \foreignlanguage{american}{-1.913} & \foreignlanguage{american}{-0.216}\tabularnewline
 & \foreignlanguage{american}{XBAbs} & \foreignlanguage{american}{-0.052} & \foreignlanguage{american}{-0.056} & \foreignlanguage{american}{-0.797} & \foreignlanguage{american}{0.021} & \foreignlanguage{american}{-0.235} & \foreignlanguage{american}{-0.119} & \foreignlanguage{american}{-1.070} & \foreignlanguage{american}{-0.242}\tabularnewline
 & \foreignlanguage{american}{XBSqr} & \foreignlanguage{american}{-0.023} & \foreignlanguage{american}{-0.022} & \foreignlanguage{american}{-0.836} & \foreignlanguage{american}{0.077} & \foreignlanguage{american}{-0.120} & \foreignlanguage{american}{-0.093} & \foreignlanguage{american}{-1.451} & \foreignlanguage{american}{-0.168}\tabularnewline
\hline 
\foreignlanguage{american}{Tev} & \foreignlanguage{american}{RFSqr} & \foreignlanguage{american}{0.019} & \foreignlanguage{american}{0.025} & \foreignlanguage{american}{-0.596} & \foreignlanguage{american}{0.042} & \foreignlanguage{american}{-0.051} & \foreignlanguage{american}{-0.068} & \foreignlanguage{american}{-1.171} & \foreignlanguage{american}{-0.065}\tabularnewline
 & \foreignlanguage{american}{RFAbs} & \foreignlanguage{american}{0.013} & \foreignlanguage{american}{0.018} & \foreignlanguage{american}{-0.053} & \foreignlanguage{american}{0.023} & \foreignlanguage{american}{-0.065} & \foreignlanguage{american}{-0.066} & \foreignlanguage{american}{-0.104} & \foreignlanguage{american}{-0.064}\tabularnewline
 & \foreignlanguage{american}{Lasso} & \foreignlanguage{american}{0.002} & \foreignlanguage{american}{0.020} & \foreignlanguage{american}{-0.576} & \foreignlanguage{american}{0.085} & \foreignlanguage{american}{-0.136} & \foreignlanguage{american}{-0.040} & \foreignlanguage{american}{-0.923} & \foreignlanguage{american}{-0.117}\tabularnewline
 & \foreignlanguage{american}{SLTS} & \foreignlanguage{american}{0.001} & \foreignlanguage{american}{-0.001} & \foreignlanguage{american}{0.006} & \foreignlanguage{american}{0.023} & \foreignlanguage{american}{-0.003} & \foreignlanguage{american}{0.008} & \foreignlanguage{american}{0.003} & \foreignlanguage{american}{-0.000}\tabularnewline
 & \foreignlanguage{american}{LS} & \foreignlanguage{american}{0.008} & \foreignlanguage{american}{0.012} & \foreignlanguage{american}{-0.827} & \foreignlanguage{american}{0.011} & \foreignlanguage{american}{-0.210} & \foreignlanguage{american}{-0.048} & \foreignlanguage{american}{-1.771} & \foreignlanguage{american}{-0.197}\tabularnewline
 & \foreignlanguage{american}{XBAbs} & \foreignlanguage{american}{-0.055} & \foreignlanguage{american}{-0.061} & \foreignlanguage{american}{-0.266} & \foreignlanguage{american}{0.026} & \foreignlanguage{american}{-0.166} & \foreignlanguage{american}{-0.130} & \foreignlanguage{american}{-0.298} & \foreignlanguage{american}{-0.196}\tabularnewline
 & \foreignlanguage{american}{XBSqr} & \foreignlanguage{american}{-0.024} & \foreignlanguage{american}{-0.024} & \foreignlanguage{american}{-0.498} & \foreignlanguage{american}{0.086} & \foreignlanguage{american}{-0.124} & \foreignlanguage{american}{-0.097} & \foreignlanguage{american}{-0.756} & \foreignlanguage{american}{-0.181}\tabularnewline
\hline 
\foreignlanguage{american}{Me} & \foreignlanguage{american}{RFSqr} & \foreignlanguage{american}{0.037} & \foreignlanguage{american}{0.027} & \foreignlanguage{american}{-0.864} & \foreignlanguage{american}{0.017} & \foreignlanguage{american}{-0.041} & \foreignlanguage{american}{-0.055} & \foreignlanguage{american}{-1.846} & \foreignlanguage{american}{-0.047}\tabularnewline
 & \foreignlanguage{american}{RFAbs} & \foreignlanguage{american}{0.021} & \foreignlanguage{american}{0.032} & \foreignlanguage{american}{-0.849} & \foreignlanguage{american}{0.024} & \foreignlanguage{american}{-0.042} & \foreignlanguage{american}{-0.063} & \foreignlanguage{american}{-1.852} & \foreignlanguage{american}{-0.044}\tabularnewline
 & \foreignlanguage{american}{Lasso} & \foreignlanguage{american}{0.010} & \foreignlanguage{american}{0.028} & \foreignlanguage{american}{-0.871} & \foreignlanguage{american}{0.065} & \foreignlanguage{american}{-0.239} & \foreignlanguage{american}{-0.030} & \foreignlanguage{american}{-1.876} & \foreignlanguage{american}{-0.173}\tabularnewline
 & \foreignlanguage{american}{SLTS} & \foreignlanguage{american}{0.012} & \foreignlanguage{american}{0.011} & \foreignlanguage{american}{-0.736} & \foreignlanguage{american}{0.005} & \foreignlanguage{american}{-0.814} & \foreignlanguage{american}{-0.004} & \foreignlanguage{american}{-1.522} & \foreignlanguage{american}{-1.510}\tabularnewline
 & \foreignlanguage{american}{LS} & \foreignlanguage{american}{0.009} & \foreignlanguage{american}{0.019} & \foreignlanguage{american}{-0.890} & \foreignlanguage{american}{-0.032} & \foreignlanguage{american}{-0.283} & \foreignlanguage{american}{-0.053} & \foreignlanguage{american}{-1.903} & \foreignlanguage{american}{-0.239}\tabularnewline
 & \foreignlanguage{american}{XBAbs} & \foreignlanguage{american}{-0.049} & \foreignlanguage{american}{-0.045} & \foreignlanguage{american}{-0.842} & \foreignlanguage{american}{0.011} & \foreignlanguage{american}{-0.243} & \foreignlanguage{american}{-0.112} & \foreignlanguage{american}{-1.798} & \foreignlanguage{american}{-0.250}\tabularnewline
 & \foreignlanguage{american}{XBSqr} & \foreignlanguage{american}{-0.016} & \foreignlanguage{american}{-0.012} & \foreignlanguage{american}{-0.832} & \foreignlanguage{american}{0.060} & \foreignlanguage{american}{-0.154} & \foreignlanguage{american}{-0.084} & \foreignlanguage{american}{-1.751} & \foreignlanguage{american}{-0.183}\tabularnewline
\hline 
\foreignlanguage{american}{Mev} & \foreignlanguage{american}{RFSqr} & \foreignlanguage{american}{0.021} & \foreignlanguage{american}{0.021} & \foreignlanguage{american}{-0.544} & \foreignlanguage{american}{0.041} & \foreignlanguage{american}{-0.044} & \foreignlanguage{american}{-0.074} & \foreignlanguage{american}{-1.209} & \foreignlanguage{american}{-0.076}\tabularnewline
 & \foreignlanguage{american}{RFAbs} & \foreignlanguage{american}{0.015} & \foreignlanguage{american}{0.017} & \foreignlanguage{american}{-0.035} & \foreignlanguage{american}{0.017} & \foreignlanguage{american}{-0.058} & \foreignlanguage{american}{-0.088} & \foreignlanguage{american}{-0.093} & \foreignlanguage{american}{-0.080}\tabularnewline
 & \foreignlanguage{american}{Lasso} & \foreignlanguage{american}{0.005} & \foreignlanguage{american}{0.024} & \foreignlanguage{american}{-0.568} & \foreignlanguage{american}{0.073} & \foreignlanguage{american}{-0.145} & \foreignlanguage{american}{-0.030} & \foreignlanguage{american}{-1.108} & \foreignlanguage{american}{-0.145}\tabularnewline
 & \foreignlanguage{american}{SLTS} & \foreignlanguage{american}{0.008} & \foreignlanguage{american}{0.003} & \foreignlanguage{american}{0.012} & \foreignlanguage{american}{-0.002} & \foreignlanguage{american}{0.000} & \foreignlanguage{american}{-0.007} & \foreignlanguage{american}{-0.001} & \foreignlanguage{american}{0.003}\tabularnewline
 & \foreignlanguage{american}{LS} & \foreignlanguage{american}{0.003} & \foreignlanguage{american}{0.013} & \foreignlanguage{american}{-0.793} & \foreignlanguage{american}{-0.032} & \foreignlanguage{american}{-0.214} & \foreignlanguage{american}{-0.052} & \foreignlanguage{american}{-1.730} & \foreignlanguage{american}{-0.199}\tabularnewline
 & \foreignlanguage{american}{XBAbs} & \foreignlanguage{american}{-0.054} & \foreignlanguage{american}{-0.069} & \foreignlanguage{american}{-0.233} & \foreignlanguage{american}{0.018} & \foreignlanguage{american}{-0.162} & \foreignlanguage{american}{-0.124} & \foreignlanguage{american}{-0.269} & \foreignlanguage{american}{-0.188}\tabularnewline
 & \foreignlanguage{american}{XBSqr} & \foreignlanguage{american}{-0.016} & \foreignlanguage{american}{-0.023} & \foreignlanguage{american}{-0.461} & \foreignlanguage{american}{0.080} & \foreignlanguage{american}{-0.107} & \foreignlanguage{american}{-0.098} & \foreignlanguage{american}{-0.844} & \foreignlanguage{american}{-0.173}\tabularnewline
\hline 
\end{tabular}
\end{table}

\begin{table}
\caption{The RMSE of all DML2 estimators of $\theta_{0}$ for $DGP1$ with
sample size $500$.}
\label{Table 3}
\begin{centering}
\begin{tabular}{ll|rrrrrrrr}
\hline 
 &  & \multicolumn{8}{c}{$10\%$ Contamination, $l=10$}\tabularnewline
\cline{1-2}\cline{4-10}
MC  & ML  & $Clean$ & $X$  & $D$  & $Y$  & $XD$  & $XY$  & $DY$  & $XDY$ \tabularnewline
\hline 
\foreignlanguage{american}{Std} & \foreignlanguage{american}{RFSqr} & \foreignlanguage{american}{0.059} & \foreignlanguage{american}{0.056} & \foreignlanguage{american}{0.877} & \foreignlanguage{american}{0.159} & \foreignlanguage{american}{0.092} & \foreignlanguage{american}{0.089} & \foreignlanguage{american}{1.863} & \foreignlanguage{american}{0.074}\tabularnewline
 & \foreignlanguage{american}{RFAbs} & \foreignlanguage{american}{0.058} & \foreignlanguage{american}{0.060} & \foreignlanguage{american}{0.866} & \foreignlanguage{american}{0.137} & \foreignlanguage{american}{0.082} & \foreignlanguage{american}{0.097} & \foreignlanguage{american}{1.856} & \foreignlanguage{american}{0.081}\tabularnewline
 & \foreignlanguage{american}{Lasso} & \foreignlanguage{american}{0.048} & \foreignlanguage{american}{0.055} & \foreignlanguage{american}{0.890} & \foreignlanguage{american}{0.157} & \foreignlanguage{american}{0.384} & \foreignlanguage{american}{0.112} & \foreignlanguage{american}{1.866} & \foreignlanguage{american}{0.372}\tabularnewline
 & \foreignlanguage{american}{SLTS} & \foreignlanguage{american}{0.045} & \foreignlanguage{american}{0.048} & \foreignlanguage{american}{0.783} & \foreignlanguage{american}{0.126} & \foreignlanguage{american}{0.841} & \foreignlanguage{american}{0.162} & \foreignlanguage{american}{1.728} & \foreignlanguage{american}{1.726}\tabularnewline
 & \foreignlanguage{american}{LS} & \foreignlanguage{american}{0.069} & \foreignlanguage{american}{0.066} & \foreignlanguage{american}{0.901} & \foreignlanguage{american}{0.207} & \foreignlanguage{american}{0.384} & \foreignlanguage{american}{0.125} & \foreignlanguage{american}{1.928} & \foreignlanguage{american}{0.374}\tabularnewline
 & \foreignlanguage{american}{XBAbs} & \foreignlanguage{american}{0.071} & \foreignlanguage{american}{0.075} & \foreignlanguage{american}{0.860} & \foreignlanguage{american}{0.147} & \foreignlanguage{american}{0.371} & \foreignlanguage{american}{0.145} & \foreignlanguage{american}{1.785} & \foreignlanguage{american}{0.418}\tabularnewline
 & \foreignlanguage{american}{XBSqr} & \foreignlanguage{american}{0.045} & \foreignlanguage{american}{0.051} & \foreignlanguage{american}{0.847} & \foreignlanguage{american}{0.124} & \foreignlanguage{american}{0.295} & \foreignlanguage{american}{0.124} & \foreignlanguage{american}{1.749} & \foreignlanguage{american}{0.369}\tabularnewline
\hline 
\foreignlanguage{american}{Te} & \foreignlanguage{american}{RFSqr} & \foreignlanguage{american}{0.062} & \foreignlanguage{american}{0.062} & \foreignlanguage{american}{0.873} & \foreignlanguage{american}{0.080} & \foreignlanguage{american}{0.077} & \foreignlanguage{american}{0.089} & \foreignlanguage{american}{1.810} & \foreignlanguage{american}{0.077}\tabularnewline
 & \foreignlanguage{american}{RFAbs} & \foreignlanguage{american}{0.058} & \foreignlanguage{american}{0.058} & \foreignlanguage{american}{0.626} & \foreignlanguage{american}{0.061} & \foreignlanguage{american}{0.073} & \foreignlanguage{american}{0.090} & \foreignlanguage{american}{1.195} & \foreignlanguage{american}{0.078}\tabularnewline
 & \foreignlanguage{american}{Lasso} & \foreignlanguage{american}{0.051} & \foreignlanguage{american}{0.053} & \foreignlanguage{american}{0.872} & \foreignlanguage{american}{0.093} & \foreignlanguage{american}{0.219} & \foreignlanguage{american}{0.059} & \foreignlanguage{american}{1.601} & \foreignlanguage{american}{0.143}\tabularnewline
 & \foreignlanguage{american}{SLTS} & \foreignlanguage{american}{0.050} & \foreignlanguage{american}{0.052} & \foreignlanguage{american}{0.462} & \foreignlanguage{american}{0.056} & \foreignlanguage{american}{0.505} & \foreignlanguage{american}{0.047} & \foreignlanguage{american}{1.160} & \foreignlanguage{american}{1.060}\tabularnewline
 & \foreignlanguage{american}{LS} & \foreignlanguage{american}{0.069} & \foreignlanguage{american}{0.065} & \foreignlanguage{american}{0.897} & \foreignlanguage{american}{0.140} & \foreignlanguage{american}{0.290} & \foreignlanguage{american}{0.088} & \foreignlanguage{american}{1.914} & \foreignlanguage{american}{0.231}\tabularnewline
 & \foreignlanguage{american}{XBAbs} & \foreignlanguage{american}{0.076} & \foreignlanguage{american}{0.083} & \foreignlanguage{american}{0.808} & \foreignlanguage{american}{0.075} & \foreignlanguage{american}{0.248} & \foreignlanguage{american}{0.135} & \foreignlanguage{american}{1.300} & \foreignlanguage{american}{0.253}\tabularnewline
 & \foreignlanguage{american}{XBSqr} & \foreignlanguage{american}{0.052} & \foreignlanguage{american}{0.053} & \foreignlanguage{american}{0.837} & \foreignlanguage{american}{0.112} & \foreignlanguage{american}{0.132} & \foreignlanguage{american}{0.108} & \foreignlanguage{american}{1.524} & \foreignlanguage{american}{0.178}\tabularnewline
\hline 
\foreignlanguage{american}{Tev} & \foreignlanguage{american}{RFSqr} & \foreignlanguage{american}{0.060} & \foreignlanguage{american}{0.057} & \foreignlanguage{american}{0.598} & \foreignlanguage{american}{0.100} & \foreignlanguage{american}{0.077} & \foreignlanguage{american}{0.094} & \foreignlanguage{american}{1.173} & \foreignlanguage{american}{0.092}\tabularnewline
 & \foreignlanguage{american}{RFAbs} & \foreignlanguage{american}{0.059} & \foreignlanguage{american}{0.060} & \foreignlanguage{american}{0.076} & \foreignlanguage{american}{0.083} & \foreignlanguage{american}{0.087} & \foreignlanguage{american}{0.090} & \foreignlanguage{american}{0.120} & \foreignlanguage{american}{0.089}\tabularnewline
 & \foreignlanguage{american}{Lasso} & \foreignlanguage{american}{0.057} & \foreignlanguage{american}{0.061} & \foreignlanguage{american}{0.578} & \foreignlanguage{american}{0.126} & \foreignlanguage{american}{0.151} & \foreignlanguage{american}{0.070} & \foreignlanguage{american}{0.925} & \foreignlanguage{american}{0.130}\tabularnewline
 & \foreignlanguage{american}{SLTS} & \foreignlanguage{american}{0.052} & \foreignlanguage{american}{0.055} & \foreignlanguage{american}{0.055} & \foreignlanguage{american}{0.070} & \foreignlanguage{american}{0.051} & \foreignlanguage{american}{0.055} & \foreignlanguage{american}{0.043} & \foreignlanguage{american}{0.053}\tabularnewline
 & \foreignlanguage{american}{LS} & \foreignlanguage{american}{0.073} & \foreignlanguage{american}{0.068} & \foreignlanguage{american}{0.828} & \foreignlanguage{american}{0.162} & \foreignlanguage{american}{0.223} & \foreignlanguage{american}{0.084} & \foreignlanguage{american}{1.772} & \foreignlanguage{american}{0.211}\tabularnewline
 & \foreignlanguage{american}{XBAbs} & \foreignlanguage{american}{0.083} & \foreignlanguage{american}{0.085} & \foreignlanguage{american}{0.274} & \foreignlanguage{american}{0.094} & \foreignlanguage{american}{0.179} & \foreignlanguage{american}{0.147} & \foreignlanguage{american}{0.310} & \foreignlanguage{american}{0.208}\tabularnewline
 & \foreignlanguage{american}{XBSqr} & \foreignlanguage{american}{0.064} & \foreignlanguage{american}{0.062} & \foreignlanguage{american}{0.500} & \foreignlanguage{american}{0.132} & \foreignlanguage{american}{0.135} & \foreignlanguage{american}{0.114} & \foreignlanguage{american}{0.760} & \foreignlanguage{american}{0.191}\tabularnewline
\hline 
\foreignlanguage{american}{Me} & \foreignlanguage{american}{RFSqr} & \foreignlanguage{american}{0.071} & \foreignlanguage{american}{0.065} & \foreignlanguage{american}{0.865} & \foreignlanguage{american}{0.098} & \foreignlanguage{american}{0.076} & \foreignlanguage{american}{0.092} & \foreignlanguage{american}{1.847} & \foreignlanguage{american}{0.081}\tabularnewline
 & \foreignlanguage{american}{RFAbs} & \foreignlanguage{american}{0.072} & \foreignlanguage{american}{0.068} & \foreignlanguage{american}{0.849} & \foreignlanguage{american}{0.082} & \foreignlanguage{american}{0.075} & \foreignlanguage{american}{0.092} & \foreignlanguage{american}{1.853} & \foreignlanguage{american}{0.077}\tabularnewline
 & \foreignlanguage{american}{Lasso} & \foreignlanguage{american}{0.063} & \foreignlanguage{american}{0.063} & \foreignlanguage{american}{0.872} & \foreignlanguage{american}{0.121} & \foreignlanguage{american}{0.248} & \foreignlanguage{american}{0.071} & \foreignlanguage{american}{1.877} & \foreignlanguage{american}{0.188}\tabularnewline
 & \foreignlanguage{american}{SLTS} & \foreignlanguage{american}{0.057} & \foreignlanguage{american}{0.062} & \foreignlanguage{american}{0.738} & \foreignlanguage{american}{0.060} & \foreignlanguage{american}{0.815} & \foreignlanguage{american}{0.058} & \foreignlanguage{american}{1.536} & \foreignlanguage{american}{1.526}\tabularnewline
 & \foreignlanguage{american}{LS} & \foreignlanguage{american}{0.077} & \foreignlanguage{american}{0.076} & \foreignlanguage{american}{0.890} & \foreignlanguage{american}{0.165} & \foreignlanguage{american}{0.296} & \foreignlanguage{american}{0.097} & \foreignlanguage{american}{1.904} & \foreignlanguage{american}{0.256}\tabularnewline
 & \foreignlanguage{american}{XBAbs} & \foreignlanguage{american}{0.084} & \foreignlanguage{american}{0.082} & \foreignlanguage{american}{0.843} & \foreignlanguage{american}{0.088} & \foreignlanguage{american}{0.254} & \foreignlanguage{american}{0.132} & \foreignlanguage{american}{1.800} & \foreignlanguage{american}{0.262}\tabularnewline
 & \foreignlanguage{american}{XBSqr} & \foreignlanguage{american}{0.055} & \foreignlanguage{american}{0.060} & \foreignlanguage{american}{0.832} & \foreignlanguage{american}{0.111} & \foreignlanguage{american}{0.168} & \foreignlanguage{american}{0.103} & \foreignlanguage{american}{1.752} & \foreignlanguage{american}{0.192}\tabularnewline
\hline 
\foreignlanguage{american}{Mev} & \foreignlanguage{american}{RFSqr} & \foreignlanguage{american}{0.084} & \foreignlanguage{american}{0.078} & \foreignlanguage{american}{0.547} & \foreignlanguage{american}{0.121} & \foreignlanguage{american}{0.099} & \foreignlanguage{american}{0.113} & \foreignlanguage{american}{1.213} & \foreignlanguage{american}{0.115}\tabularnewline
 & \foreignlanguage{american}{RFAbs} & \foreignlanguage{american}{0.083} & \foreignlanguage{american}{0.080} & \foreignlanguage{american}{0.086} & \foreignlanguage{american}{0.099} & \foreignlanguage{american}{0.097} & \foreignlanguage{american}{0.119} & \foreignlanguage{american}{0.127} & \foreignlanguage{american}{0.113}\tabularnewline
 & \foreignlanguage{american}{Lasso} & \foreignlanguage{american}{0.079} & \foreignlanguage{american}{0.077} & \foreignlanguage{american}{0.570} & \foreignlanguage{american}{0.144} & \foreignlanguage{american}{0.165} & \foreignlanguage{american}{0.085} & \foreignlanguage{american}{1.111} & \foreignlanguage{american}{0.164}\tabularnewline
 & \foreignlanguage{american}{SLTS} & \foreignlanguage{american}{0.075} & \foreignlanguage{american}{0.071} & \foreignlanguage{american}{0.075} & \foreignlanguage{american}{0.072} & \foreignlanguage{american}{0.078} & \foreignlanguage{american}{0.076} & \foreignlanguage{american}{0.066} & \foreignlanguage{american}{0.068}\tabularnewline
 & \foreignlanguage{american}{LS} & \foreignlanguage{american}{0.087} & \foreignlanguage{american}{0.083} & \foreignlanguage{american}{0.794} & \foreignlanguage{american}{0.173} & \foreignlanguage{american}{0.232} & \foreignlanguage{american}{0.104} & \foreignlanguage{american}{1.732} & \foreignlanguage{american}{0.217}\tabularnewline
 & \foreignlanguage{american}{XBAbs} & \foreignlanguage{american}{0.102} & \foreignlanguage{american}{0.108} & \foreignlanguage{american}{0.247} & \foreignlanguage{american}{0.113} & \foreignlanguage{american}{0.184} & \foreignlanguage{american}{0.153} & \foreignlanguage{american}{0.289} & \foreignlanguage{american}{0.208}\tabularnewline
 & \foreignlanguage{american}{XBSqr} & \foreignlanguage{american}{0.072} & \foreignlanguage{american}{0.081} & \foreignlanguage{american}{0.466} & \foreignlanguage{american}{0.149} & \foreignlanguage{american}{0.136} & \foreignlanguage{american}{0.121} & \foreignlanguage{american}{0.849} & \foreignlanguage{american}{0.188}\tabularnewline
\hline 
\end{tabular}
\par\end{centering}
.
\end{table}

First, Table 2 provides the biases for DGP1, while Table 3 gives
the RMSE for the same experiment with $n=500$ for DML2. (The results
are qualitatively similar also for sample sizes $N=250$ and $1000$
and for DML1 as documented in Appendix \ref{sec:Appendix-simulation}.)
These results show that all the moment conditions and ML methods work
well on clean data with negligible biases and RMSEs bounded at approximately
$0.1$. Considering first the moment condition $Std$ in cases with
data contamination only in the control variables ($X$), the results
are comparable to the clean data, likely because the outliers are
far off from the regular data so the machine learners cluster them
separately, while for outliers in only outcome variables ($Y$) or
even in both outcome and control variables ($XY$), the biases of
the standard moment conditions have magnitude around 0.1 and become
comparable to the clean-data RMSEs, leading to increased RMSEs. For
the other moment conditions, biases have also increased, especially
for XB, while they are generally smaller for Lasso, SLTS, and LS;
again, RMSEs behave similarly. The largest effects are however observed
in data contamination involving also the treatment variable ($D$,
$XD,$ $DY$, $XDY$) since we are comparing the estimates of coefficient
$\theta$ of $D$. In these cases, nearly all methods fail to stay
precise and unbiased. The biases range from $(-0.4,-0.2)$ for $XD$
and $YXD$ to $(-0.5,-0.8)$ for $D$ and $(-1.9,\lyxmathsym{–}1.0)$
for $DY$ and the corresponding RMSE become thus substantially larger,
primarily due to the biases rather than their standard errors. This
applies to both the standard and $Me$ and $Te$ moment conditions
with all ML methods and to the proposed moment conditions $Mev$ and
$Tev$ with nonrobust ML methods. The only methods with negligible
bias across all possible contamination schemes are the proposed robust
moment conditions $Mev$ and $Tev$ combined with the robust ML method,
which are in this case high BP methods RFAbs ans SLTS as discussed
in Section \ref{sec:Robust-properties}. In terms of RMSEs, $Tev$
performs better than $Mev$ as $Tev$ uses the linear score for the
majority of observations, and SLTS performs better than RFAbs.

\begin{table}
\caption{The biases of all DML2 estimators of $\theta_{0}$ for $DGP2$ with
sample size $500$. }
\label{Table 4}
\begin{centering}
\begin{tabular}{ll|rrrrrrrr}
\hline 
 &  & \multicolumn{8}{c}{$10\%$ Contamination, $l=10$}\tabularnewline
\cline{4-10}
MC  & ML  & $Clean$ & $X$  & $D$  & $Y$  & $XD$  & $XY$  & $DY$  & $XDY$ \tabularnewline
\hline 
\foreignlanguage{american}{Std} & \foreignlanguage{american}{RFSqr} & \foreignlanguage{american}{0.262} & \foreignlanguage{american}{0.256} & \foreignlanguage{american}{-0.972} & \foreignlanguage{american}{0.061} & \foreignlanguage{american}{-0.173} & \foreignlanguage{american}{0.141} & \foreignlanguage{american}{-2.066} & \foreignlanguage{american}{-0.126}\tabularnewline
 & \foreignlanguage{american}{RFAbs} & \foreignlanguage{american}{0.244} & \foreignlanguage{american}{0.236} & \foreignlanguage{american}{-0.952} & \foreignlanguage{american}{0.332} & \foreignlanguage{american}{-0.135} & \foreignlanguage{american}{0.123} & \foreignlanguage{american}{-2.050} & \foreignlanguage{american}{-0.125}\tabularnewline
 & \foreignlanguage{american}{Lasso} & \foreignlanguage{american}{0.003} & \foreignlanguage{american}{0.320} & \foreignlanguage{american}{-0.995} & \foreignlanguage{american}{0.423} & \foreignlanguage{american}{-0.880} & \foreignlanguage{american}{0.202} & \foreignlanguage{american}{-2.069} & \foreignlanguage{american}{-1.150}\tabularnewline
 & \foreignlanguage{american}{SLTS} & \foreignlanguage{american}{0.017} & \foreignlanguage{american}{0.016} & \foreignlanguage{american}{-0.847} & \foreignlanguage{american}{-0.049} & \foreignlanguage{american}{-0.903} & \foreignlanguage{american}{-0.137} & \foreignlanguage{american}{-1.872} & \foreignlanguage{american}{-1.874}\tabularnewline
 & \foreignlanguage{american}{LS} & \foreignlanguage{american}{0.002} & \foreignlanguage{american}{0.324} & \foreignlanguage{american}{-0.997} & \foreignlanguage{american}{-0.216} & \foreignlanguage{american}{-0.884} & \foreignlanguage{american}{0.162} & \foreignlanguage{american}{-2.146} & \foreignlanguage{american}{-1.238}\tabularnewline
 & \foreignlanguage{american}{XBAbs} & \foreignlanguage{american}{0.079} & \foreignlanguage{american}{0.087} & \foreignlanguage{american}{-0.950} & \foreignlanguage{american}{0.185} & \foreignlanguage{american}{-0.824} & \foreignlanguage{american}{0.035} & \foreignlanguage{american}{-1.957} & \foreignlanguage{american}{-0.908}\tabularnewline
 & \foreignlanguage{american}{XBSqr} & \foreignlanguage{american}{-0.021} & \foreignlanguage{american}{-0.019} & \foreignlanguage{american}{-0.927} & \foreignlanguage{american}{-0.075} & \foreignlanguage{american}{-0.467} & \foreignlanguage{american}{-0.114} & \foreignlanguage{american}{-1.934} & \foreignlanguage{american}{-0.631}\tabularnewline
\hline 
\foreignlanguage{american}{Te} & \foreignlanguage{american}{RFSqr} & \foreignlanguage{american}{0.308} & \foreignlanguage{american}{0.303} & \foreignlanguage{american}{-0.985} & \foreignlanguage{american}{0.396} & \foreignlanguage{american}{0.012} & \foreignlanguage{american}{0.245} & \foreignlanguage{american}{-1.987} & \foreignlanguage{american}{0.113}\tabularnewline
 & \foreignlanguage{american}{RFAbs} & \foreignlanguage{american}{0.244} & \foreignlanguage{american}{0.244} & \foreignlanguage{american}{-0.144} & \foreignlanguage{american}{0.171} & \foreignlanguage{american}{0.001} & \foreignlanguage{american}{0.203} & \foreignlanguage{american}{-0.202} & \foreignlanguage{american}{0.051}\tabularnewline
 & \foreignlanguage{american}{Lasso} & \foreignlanguage{american}{0.008} & \foreignlanguage{american}{0.403} & \foreignlanguage{american}{-0.999} & \foreignlanguage{american}{0.657} & \foreignlanguage{american}{-0.752} & \foreignlanguage{american}{0.349} & \foreignlanguage{american}{-1.977} & \foreignlanguage{american}{-0.467}\tabularnewline
 & \foreignlanguage{american}{SLTS} & \foreignlanguage{american}{0.012} & \foreignlanguage{american}{0.019} & \foreignlanguage{american}{-0.411} & \foreignlanguage{american}{0.014} & \foreignlanguage{american}{-0.355} & \foreignlanguage{american}{0.008} & \foreignlanguage{american}{-0.397} & \foreignlanguage{american}{-0.600}\tabularnewline
 & \foreignlanguage{american}{LS} & \foreignlanguage{american}{-0.001} & \foreignlanguage{american}{0.359} & \foreignlanguage{american}{-0.999} & \foreignlanguage{american}{-0.045} & \foreignlanguage{american}{-0.856} & \foreignlanguage{american}{0.237} & \foreignlanguage{american}{-2.138} & \foreignlanguage{american}{-1.002}\tabularnewline
 & \foreignlanguage{american}{XBAbs} & \foreignlanguage{american}{0.050} & \foreignlanguage{american}{0.055} & \foreignlanguage{american}{-0.945} & \foreignlanguage{american}{0.280} & \foreignlanguage{american}{-0.787} & \foreignlanguage{american}{0.089} & \foreignlanguage{american}{-1.224} & \foreignlanguage{american}{-0.385}\tabularnewline
 & \foreignlanguage{american}{XBSqr} & \foreignlanguage{american}{-0.018} & \foreignlanguage{american}{-0.010} & \foreignlanguage{american}{-0.950} & \foreignlanguage{american}{0.084} & \foreignlanguage{american}{-0.200} & \foreignlanguage{american}{-0.036} & \foreignlanguage{american}{-1.666} & \foreignlanguage{american}{-0.171}\tabularnewline
\hline 
\foreignlanguage{american}{Tev} & \foreignlanguage{american}{RFSqr} & \foreignlanguage{american}{0.325} & \foreignlanguage{american}{0.307} & \foreignlanguage{american}{-0.856} & \foreignlanguage{american}{1.036} & \foreignlanguage{american}{0.121} & \foreignlanguage{american}{0.240} & \foreignlanguage{american}{-1.851} & \foreignlanguage{american}{0.195}\tabularnewline
 & \foreignlanguage{american}{RFAbs} & \foreignlanguage{american}{0.211} & \foreignlanguage{american}{0.213} & \foreignlanguage{american}{0.070} & \foreignlanguage{american}{0.173} & \foreignlanguage{american}{0.057} & \foreignlanguage{american}{0.152} & \foreignlanguage{american}{-0.012} & \foreignlanguage{american}{0.099}\tabularnewline
 & \foreignlanguage{american}{Lasso} & \foreignlanguage{american}{0.018} & \foreignlanguage{american}{0.377} & \foreignlanguage{american}{-0.994} & \foreignlanguage{american}{0.931} & \foreignlanguage{american}{-0.588} & \foreignlanguage{american}{0.341} & \foreignlanguage{american}{-1.666} & \foreignlanguage{american}{-0.440}\tabularnewline
 & \foreignlanguage{american}{SLTS} & \foreignlanguage{american}{-0.013} & \foreignlanguage{american}{-0.007} & \foreignlanguage{american}{0.007} & \foreignlanguage{american}{0.001} & \foreignlanguage{american}{0.010} & \foreignlanguage{american}{-0.001} & \foreignlanguage{american}{0.002} & \foreignlanguage{american}{0.005}\tabularnewline
 & \foreignlanguage{american}{LS} & \foreignlanguage{american}{0.003} & \foreignlanguage{american}{0.352} & \foreignlanguage{american}{-0.998} & \foreignlanguage{american}{0.116} & \foreignlanguage{american}{-0.783} & \foreignlanguage{american}{0.275} & \foreignlanguage{american}{-2.147} & \foreignlanguage{american}{-0.968}\tabularnewline
 & \foreignlanguage{american}{XBAbs} & \foreignlanguage{american}{-0.028} & \foreignlanguage{american}{-0.032} & \foreignlanguage{american}{-0.554} & \foreignlanguage{american}{0.360} & \foreignlanguage{american}{-0.384} & \foreignlanguage{american}{-0.046} & \foreignlanguage{american}{-0.548} & \foreignlanguage{american}{-0.233}\tabularnewline
 & \foreignlanguage{american}{XBSqr} & \foreignlanguage{american}{-0.048} & \foreignlanguage{american}{-0.040} & \foreignlanguage{american}{-0.682} & \foreignlanguage{american}{0.238} & \foreignlanguage{american}{-0.175} & \foreignlanguage{american}{-0.089} & \foreignlanguage{american}{-1.145} & \foreignlanguage{american}{-0.233}\tabularnewline
\hline 
\foreignlanguage{american}{Me} & \foreignlanguage{american}{RFSqr} & \foreignlanguage{american}{0.305} & \foreignlanguage{american}{0.310} & \foreignlanguage{american}{-0.976} & \foreignlanguage{american}{0.311} & \foreignlanguage{american}{-0.008} & \foreignlanguage{american}{0.256} & \foreignlanguage{american}{-2.015} & \foreignlanguage{american}{0.042}\tabularnewline
 & \foreignlanguage{american}{RFAbs} & \foreignlanguage{american}{0.248} & \foreignlanguage{american}{0.248} & \foreignlanguage{american}{-0.979} & \foreignlanguage{american}{0.226} & \foreignlanguage{american}{-0.017} & \foreignlanguage{american}{0.187} & \foreignlanguage{american}{-2.036} & \foreignlanguage{american}{0.005}\tabularnewline
 & \foreignlanguage{american}{Lasso} & \foreignlanguage{american}{0.009} & \foreignlanguage{american}{0.380} & \foreignlanguage{american}{-0.999} & \foreignlanguage{american}{0.767} & \foreignlanguage{american}{-0.880} & \foreignlanguage{american}{0.334} & \foreignlanguage{american}{-2.023} & \foreignlanguage{american}{-0.844}\tabularnewline
 & \foreignlanguage{american}{SLTS} & \foreignlanguage{american}{0.015} & \foreignlanguage{american}{0.012} & \foreignlanguage{american}{-0.846} & \foreignlanguage{american}{0.020} & \foreignlanguage{american}{-0.894} & \foreignlanguage{american}{0.003} & \foreignlanguage{american}{-1.964} & \foreignlanguage{american}{-1.966}\tabularnewline
 & \foreignlanguage{american}{LS} & \foreignlanguage{american}{0.001} & \foreignlanguage{american}{0.353} & \foreignlanguage{american}{-0.998} & \foreignlanguage{american}{0.161} & \foreignlanguage{american}{-0.871} & \foreignlanguage{american}{0.219} & \foreignlanguage{american}{-2.140} & \foreignlanguage{american}{-1.094}\tabularnewline
 & \foreignlanguage{american}{XBAbs} & \foreignlanguage{american}{0.075} & \foreignlanguage{american}{0.075} & \foreignlanguage{american}{-0.975} & \foreignlanguage{american}{0.297} & \foreignlanguage{american}{-0.872} & \foreignlanguage{american}{0.087} & \foreignlanguage{american}{-1.975} & \foreignlanguage{american}{-0.675}\tabularnewline
 & \foreignlanguage{american}{XBSqr} & \foreignlanguage{american}{-0.008} & \foreignlanguage{american}{-0.001} & \foreignlanguage{american}{-0.926} & \foreignlanguage{american}{0.113} & \foreignlanguage{american}{-0.271} & \foreignlanguage{american}{-0.045} & \foreignlanguage{american}{-1.935} & \foreignlanguage{american}{-0.287}\tabularnewline
\hline 
\foreignlanguage{american}{Mev} & \foreignlanguage{american}{RFSqr} & \foreignlanguage{american}{0.514} & \foreignlanguage{american}{0.512} & \foreignlanguage{american}{-0.762} & \foreignlanguage{american}{2.023} & \foreignlanguage{american}{0.297} & \foreignlanguage{american}{0.429} & \foreignlanguage{american}{-1.817} & \foreignlanguage{american}{0.367}\tabularnewline
 & \foreignlanguage{american}{RFAbs} & \foreignlanguage{american}{0.327} & \foreignlanguage{american}{0.329} & \foreignlanguage{american}{0.167} & \foreignlanguage{american}{0.415} & \foreignlanguage{american}{0.164} & \foreignlanguage{american}{0.259} & \foreignlanguage{american}{-0.000} & \foreignlanguage{american}{0.228}\tabularnewline
 & \foreignlanguage{american}{Lasso} & \foreignlanguage{american}{0.017} & \foreignlanguage{american}{0.365} & \foreignlanguage{american}{-0.996} & \foreignlanguage{american}{-0.837} & \foreignlanguage{american}{-0.645} & \foreignlanguage{american}{0.320} & \foreignlanguage{american}{-1.771} & \foreignlanguage{american}{-0.445}\tabularnewline
 & \foreignlanguage{american}{SLTS} & \foreignlanguage{american}{-0.006} & \foreignlanguage{american}{0.003} & \foreignlanguage{american}{0.010} & \foreignlanguage{american}{-0.016} & \foreignlanguage{american}{0.013} & \foreignlanguage{american}{-0.008} & \foreignlanguage{american}{-0.003} & \foreignlanguage{american}{0.004}\tabularnewline
 & \foreignlanguage{american}{LS} & \foreignlanguage{american}{0.000} & \foreignlanguage{american}{0.349} & \foreignlanguage{american}{-0.997} & \foreignlanguage{american}{-0.303} & \foreignlanguage{american}{-0.791} & \foreignlanguage{american}{0.286} & \foreignlanguage{american}{-2.153} & \foreignlanguage{american}{-0.991}\tabularnewline
 & \foreignlanguage{american}{XBAbs} & \foreignlanguage{american}{0.010} & \foreignlanguage{american}{0.018} & \foreignlanguage{american}{-0.439} & \foreignlanguage{american}{0.447} & \foreignlanguage{american}{-0.280} & \foreignlanguage{american}{-0.011} & \foreignlanguage{american}{-0.416} & \foreignlanguage{american}{-0.192}\tabularnewline
 & \foreignlanguage{american}{XBSqr} & \foreignlanguage{american}{0.025} & \foreignlanguage{american}{0.048} & \foreignlanguage{american}{-0.622} & \foreignlanguage{american}{0.548} & \foreignlanguage{american}{-0.096} & \foreignlanguage{american}{-0.021} & \foreignlanguage{american}{-1.271} & \foreignlanguage{american}{-0.179}\tabularnewline
\hline 
\end{tabular}
\par\end{centering}
\end{table}

\begin{table}
\caption{The RMSE of all DML2 estimators of $\theta_{0}$ in $DGP2$ with sample
size $500$.}
\label{Table 5}
\begin{centering}
\begin{tabular}{ll|rrrrrrrr}
\hline 
 &  & \multicolumn{8}{c}{$10\%$ Contamination, $l=10$}\tabularnewline
\cline{4-10}
MC  & ML  & $Clean$  & $X$  & $D$  & $Y$  & $XD$  & $XY$  & $DY$  & $XDY$ \tabularnewline
\hline 
\foreignlanguage{american}{Std} & \foreignlanguage{american}{RFSqr} & \foreignlanguage{american}{0.276} & \foreignlanguage{american}{0.269} & \foreignlanguage{american}{0.972} & \foreignlanguage{american}{0.202} & \foreignlanguage{american}{0.195} & \foreignlanguage{american}{0.184} & \foreignlanguage{american}{2.067} & \foreignlanguage{american}{0.161}\tabularnewline
 & \foreignlanguage{american}{RFAbs} & \foreignlanguage{american}{0.261} & \foreignlanguage{american}{0.253} & \foreignlanguage{american}{0.952} & \foreignlanguage{american}{0.385} & \foreignlanguage{american}{0.166} & \foreignlanguage{american}{0.175} & \foreignlanguage{american}{2.051} & \foreignlanguage{american}{0.159}\tabularnewline
 & \foreignlanguage{american}{Lasso} & \foreignlanguage{american}{0.032} & \foreignlanguage{american}{0.326} & \foreignlanguage{american}{0.995} & \foreignlanguage{american}{0.944} & \foreignlanguage{american}{0.882} & \foreignlanguage{american}{0.335} & \foreignlanguage{american}{2.069} & \foreignlanguage{american}{1.164}\tabularnewline
 & \foreignlanguage{american}{SLTS} & \foreignlanguage{american}{0.047} & \foreignlanguage{american}{0.052} & \foreignlanguage{american}{0.847} & \foreignlanguage{american}{0.120} & \foreignlanguage{american}{0.904} & \foreignlanguage{american}{0.198} & \foreignlanguage{american}{1.872} & \foreignlanguage{american}{1.874}\tabularnewline
 & \foreignlanguage{american}{LS} & \foreignlanguage{american}{0.031} & \foreignlanguage{american}{0.331} & \foreignlanguage{american}{0.997} & \foreignlanguage{american}{1.335} & \foreignlanguage{american}{0.886} & \foreignlanguage{american}{0.372} & \foreignlanguage{american}{2.147} & \foreignlanguage{american}{1.249}\tabularnewline
 & \foreignlanguage{american}{XBAbs} & \foreignlanguage{american}{0.117} & \foreignlanguage{american}{0.121} & \foreignlanguage{american}{0.950} & \foreignlanguage{american}{0.284} & \foreignlanguage{american}{0.825} & \foreignlanguage{american}{0.157} & \foreignlanguage{american}{1.958} & \foreignlanguage{american}{0.916}\tabularnewline
 & \foreignlanguage{american}{XBSqr} & \foreignlanguage{american}{0.055} & \foreignlanguage{american}{0.053} & \foreignlanguage{american}{0.927} & \foreignlanguage{american}{0.142} & \foreignlanguage{american}{0.475} & \foreignlanguage{american}{0.134} & \foreignlanguage{american}{1.934} & \foreignlanguage{american}{0.646}\tabularnewline
\hline 
\foreignlanguage{american}{Te} & \foreignlanguage{american}{RFSqr} & \foreignlanguage{american}{0.323} & \foreignlanguage{american}{0.317} & \foreignlanguage{american}{0.985} & \foreignlanguage{american}{0.460} & \foreignlanguage{american}{0.131} & \foreignlanguage{american}{0.264} & \foreignlanguage{american}{1.988} & \foreignlanguage{american}{0.162}\tabularnewline
 & \foreignlanguage{american}{RFAbs} & \foreignlanguage{american}{0.260} & \foreignlanguage{american}{0.260} & \foreignlanguage{american}{0.456} & \foreignlanguage{american}{0.204} & \foreignlanguage{american}{0.122} & \foreignlanguage{american}{0.226} & \foreignlanguage{american}{0.822} & \foreignlanguage{american}{0.130}\tabularnewline
 & \foreignlanguage{american}{Lasso} & \foreignlanguage{american}{0.032} & \foreignlanguage{american}{0.405} & \foreignlanguage{american}{0.999} & \foreignlanguage{american}{0.932} & \foreignlanguage{american}{0.768} & \foreignlanguage{american}{0.381} & \foreignlanguage{american}{1.979} & \foreignlanguage{american}{0.513}\tabularnewline
 & \foreignlanguage{american}{SLTS} & \foreignlanguage{american}{0.053} & \foreignlanguage{american}{0.060} & \foreignlanguage{american}{0.568} & \foreignlanguage{american}{0.055} & \foreignlanguage{american}{0.557} & \foreignlanguage{american}{0.050} & \foreignlanguage{american}{0.877} & \foreignlanguage{american}{1.077}\tabularnewline
 & \foreignlanguage{american}{LS} & \foreignlanguage{american}{0.029} & \foreignlanguage{american}{0.365} & \foreignlanguage{american}{0.999} & \foreignlanguage{american}{1.022} & \foreignlanguage{american}{0.859} & \foreignlanguage{american}{0.308} & \foreignlanguage{american}{2.139} & \foreignlanguage{american}{1.021}\tabularnewline
 & \foreignlanguage{american}{XBAbs} & \foreignlanguage{american}{0.104} & \foreignlanguage{american}{0.121} & \foreignlanguage{american}{0.953} & \foreignlanguage{american}{0.320} & \foreignlanguage{american}{0.813} & \foreignlanguage{american}{0.146} & \foreignlanguage{american}{1.374} & \foreignlanguage{american}{0.449}\tabularnewline
 & \foreignlanguage{american}{XBSqr} & \foreignlanguage{american}{0.058} & \foreignlanguage{american}{0.061} & \foreignlanguage{american}{0.950} & \foreignlanguage{american}{0.143} & \foreignlanguage{american}{0.214} & \foreignlanguage{american}{0.071} & \foreignlanguage{american}{1.701} & \foreignlanguage{american}{0.191}\tabularnewline
\hline 
\foreignlanguage{american}{Tev} & \foreignlanguage{american}{RFSqr} & \foreignlanguage{american}{0.347} & \foreignlanguage{american}{0.325} & \foreignlanguage{american}{0.856} & \foreignlanguage{american}{1.081} & \foreignlanguage{american}{0.173} & \foreignlanguage{american}{0.269} & \foreignlanguage{american}{1.852} & \foreignlanguage{american}{0.230}\tabularnewline
 & \foreignlanguage{american}{RFAbs} & \foreignlanguage{american}{0.244} & \foreignlanguage{american}{0.246} & \foreignlanguage{american}{0.133} & \foreignlanguage{american}{0.233} & \foreignlanguage{american}{0.142} & \foreignlanguage{american}{0.197} & \foreignlanguage{american}{0.136} & \foreignlanguage{american}{0.160}\tabularnewline
 & \foreignlanguage{american}{Lasso} & \foreignlanguage{american}{0.041} & \foreignlanguage{american}{0.380} & \foreignlanguage{american}{0.994} & \foreignlanguage{american}{1.437} & \foreignlanguage{american}{0.597} & \foreignlanguage{american}{0.382} & \foreignlanguage{american}{1.671} & \foreignlanguage{american}{0.471}\tabularnewline
 & \foreignlanguage{american}{SLTS} & \foreignlanguage{american}{0.060} & \foreignlanguage{american}{0.059} & \foreignlanguage{american}{0.062} & \foreignlanguage{american}{0.061} & \foreignlanguage{american}{0.063} & \foreignlanguage{american}{0.063} & \foreignlanguage{american}{0.050} & \foreignlanguage{american}{0.053}\tabularnewline
 & \foreignlanguage{american}{LS} & \foreignlanguage{american}{0.030} & \foreignlanguage{american}{0.356} & \foreignlanguage{american}{0.998} & \foreignlanguage{american}{1.396} & \foreignlanguage{american}{0.786} & \foreignlanguage{american}{0.341} & \foreignlanguage{american}{2.148} & \foreignlanguage{american}{0.986}\tabularnewline
 & \foreignlanguage{american}{XBAbs} & \foreignlanguage{american}{0.138} & \foreignlanguage{american}{0.132} & \foreignlanguage{american}{0.562} & \foreignlanguage{american}{0.412} & \foreignlanguage{american}{0.411} & \foreignlanguage{american}{0.176} & \foreignlanguage{american}{0.569} & \foreignlanguage{american}{0.271}\tabularnewline
 & \foreignlanguage{american}{XBSqr} & \foreignlanguage{american}{0.082} & \foreignlanguage{american}{0.079} & \foreignlanguage{american}{0.683} & \foreignlanguage{american}{0.292} & \foreignlanguage{american}{0.190} & \foreignlanguage{american}{0.117} & \foreignlanguage{american}{1.147} & \foreignlanguage{american}{0.247}\tabularnewline
\hline 
\foreignlanguage{american}{Me} & \foreignlanguage{american}{RFSqr} & \foreignlanguage{american}{0.318} & \foreignlanguage{american}{0.322} & \foreignlanguage{american}{0.976} & \foreignlanguage{american}{0.370} & \foreignlanguage{american}{0.083} & \foreignlanguage{american}{0.276} & \foreignlanguage{american}{2.016} & \foreignlanguage{american}{0.100}\tabularnewline
 & \foreignlanguage{american}{RFAbs} & \foreignlanguage{american}{0.264} & \foreignlanguage{american}{0.264} & \foreignlanguage{american}{0.979} & \foreignlanguage{american}{0.249} & \foreignlanguage{american}{0.091} & \foreignlanguage{american}{0.209} & \foreignlanguage{american}{2.037} & \foreignlanguage{american}{0.094}\tabularnewline
 & \foreignlanguage{american}{Lasso} & \foreignlanguage{american}{0.029} & \foreignlanguage{american}{0.384} & \foreignlanguage{american}{0.999} & \foreignlanguage{american}{1.019} & \foreignlanguage{american}{0.881} & \foreignlanguage{american}{0.365} & \foreignlanguage{american}{2.024} & \foreignlanguage{american}{0.863}\tabularnewline
 & \foreignlanguage{american}{SLTS} & \foreignlanguage{american}{0.061} & \foreignlanguage{american}{0.067} & \foreignlanguage{american}{0.847} & \foreignlanguage{american}{0.066} & \foreignlanguage{american}{0.894} & \foreignlanguage{american}{0.063} & \foreignlanguage{american}{1.964} & \foreignlanguage{american}{1.966}\tabularnewline
 & \foreignlanguage{american}{LS} & \foreignlanguage{american}{0.028} & \foreignlanguage{american}{0.358} & \foreignlanguage{american}{0.998} & \foreignlanguage{american}{1.154} & \foreignlanguage{american}{0.873} & \foreignlanguage{american}{0.301} & \foreignlanguage{american}{2.140} & \foreignlanguage{american}{1.110}\tabularnewline
 & \foreignlanguage{american}{XBAbs} & \foreignlanguage{american}{0.117} & \foreignlanguage{american}{0.119} & \foreignlanguage{american}{0.976} & \foreignlanguage{american}{0.334} & \foreignlanguage{american}{0.873} & \foreignlanguage{american}{0.139} & \foreignlanguage{american}{1.975} & \foreignlanguage{american}{0.686}\tabularnewline
 & \foreignlanguage{american}{XBSqr} & \foreignlanguage{american}{0.052} & \foreignlanguage{american}{0.052} & \foreignlanguage{american}{0.926} & \foreignlanguage{american}{0.166} & \foreignlanguage{american}{0.280} & \foreignlanguage{american}{0.073} & \foreignlanguage{american}{1.936} & \foreignlanguage{american}{0.296}\tabularnewline
\hline 
\foreignlanguage{american}{Mev} & \foreignlanguage{american}{RFSqr} & \foreignlanguage{american}{0.534} & \foreignlanguage{american}{0.531} & \foreignlanguage{american}{0.763} & \foreignlanguage{american}{2.058} & \foreignlanguage{american}{0.330} & \foreignlanguage{american}{0.453} & \foreignlanguage{american}{1.819} & \foreignlanguage{american}{0.391}\tabularnewline
 & \foreignlanguage{american}{RFAbs} & \foreignlanguage{american}{0.365} & \foreignlanguage{american}{0.369} & \foreignlanguage{american}{0.212} & \foreignlanguage{american}{0.462} & \foreignlanguage{american}{0.220} & \foreignlanguage{american}{0.306} & \foreignlanguage{american}{0.144} & \foreignlanguage{american}{0.276}\tabularnewline
 & \foreignlanguage{american}{Lasso} & \foreignlanguage{american}{0.045} & \foreignlanguage{american}{0.368} & \foreignlanguage{american}{0.996} & \foreignlanguage{american}{2.076} & \foreignlanguage{american}{0.654} & \foreignlanguage{american}{0.373} & \foreignlanguage{american}{1.774} & \foreignlanguage{american}{0.478}\tabularnewline
 & \foreignlanguage{american}{SLTS} & \foreignlanguage{american}{0.075} & \foreignlanguage{american}{0.074} & \foreignlanguage{american}{0.085} & \foreignlanguage{american}{0.080} & \foreignlanguage{american}{0.078} & \foreignlanguage{american}{0.083} & \foreignlanguage{american}{0.075} & \foreignlanguage{american}{0.075}\tabularnewline
 & \foreignlanguage{american}{LS} & \foreignlanguage{american}{0.037} & \foreignlanguage{american}{0.353} & \foreignlanguage{american}{0.997} & \foreignlanguage{american}{1.627} & \foreignlanguage{american}{0.793} & \foreignlanguage{american}{0.365} & \foreignlanguage{american}{2.154} & \foreignlanguage{american}{1.007}\tabularnewline
 & \foreignlanguage{american}{XBAbs} & \foreignlanguage{american}{0.153} & \foreignlanguage{american}{0.166} & \foreignlanguage{american}{0.452} & \foreignlanguage{american}{0.530} & \foreignlanguage{american}{0.318} & \foreignlanguage{american}{0.219} & \foreignlanguage{american}{0.445} & \foreignlanguage{american}{0.267}\tabularnewline
 & \foreignlanguage{american}{XBSqr} & \foreignlanguage{american}{0.087} & \foreignlanguage{american}{0.092} & \foreignlanguage{american}{0.624} & \foreignlanguage{american}{0.584} & \foreignlanguage{american}{0.132} & \foreignlanguage{american}{0.100} & \foreignlanguage{american}{1.274} & \foreignlanguage{american}{0.194}\tabularnewline
\hline 
\end{tabular}
\par\end{centering}
\end{table}

Next, Tables \ref{Table 4} and \ref{Table 5} include the biases
and RMSEs for the simulations of DGP2 with heteroskedasticity (note
that unreported simulation results with the conditional variances
indirectly proportional to those in DGP2 are rather similar). In this
case, not all methods work well in the clean setting: most importantly,
the random forests ($RFAbs$ and $RFSqr$) have higher biases and
are hard to set up to perform well at this sample size. Other than
that, most biases and RMSEs for clean data have only slightly increased
compared to the homoskedastic DGP1. However, given that the conditional
error variances depend on the control variables, contamination in
these variables ($X$, $XY$) leads to larger biases also for regression-based
methods such as Lasso and LS compared to DGP1. For the other types
of contaminations, the magnitudes of the biases are large and comparable
to DGP1. For nearly all machine learners, the heteroskedasticity increases
the biases and RMSEs regardless of moment condition. The only methods
robust to all kinds of contamination in the sense that their biases
and RMSEs are similar in data with and without outliers are again
the proposed $Mev$ and $Tev$ moment conditions with the ML methods
RFAbs and SLTS. Given that RFAbs exhibits an additional bias even
in the clean data, its performance for $Mev$ and $Tev$ is stable,
but substantially worse compared to SLTS, which does not seem to be
affected by the heteroskedasticity. This highlights the necessity
to combine a robust ML methods with a robust moment condition. 

The results for the DGP3 simulation with a discrete regression function
are in Tables \ref{Table 6} and \ref{Table 7}. The column corresponding
to the clean data shows that all methods exhibit insignificant biases
for clean data with the exceptions of LS, which suffers from elevated
biases and large standard errors and RMSEs in all cases. The rest
of the results aligns with the those obtained for the homoskedastic
DGP1. 

Finally, Tables \ref{Table 8} and \ref{Table 9} reproduce the simulation
results of DGP4 with the binary treatment, which thus relies on a
different contamination in the treatment variable compared to the
previous models, see Table \ref{Table 1 - contamination}. Contrary
to the previous simulation models, the moment conditions $Tev$ and
$Mev$ do not satisfy the Neyman-orthogonality conditions (cf. Theorem
\ref{thm:moment-conditions}) and the convergence rates of the corresponding
estimates are thus affected by the nuisance function estimates. At
the same time, the moment conditions $Te$ and $Me$ are expected
to be robust due to the fact that treatment $d_{i}$ is binary and
thus with very limited support. Under DGP4, most methods exhibit small
biases and RMSEs for clean data with the exception of XB, especially
XBSqr, for which the substantial bias is present in all cases including
any kind of contamination. Otherwise, biases of most methods are relatively
small due to a different type of contamination in the now binary treatment
variable except for the $XDY$contamination scheme. The primary impact
of data contamination now lies in the standard errors and RMSEs, which
somewhat increase in the presence of contamination affecting only
$X$ or $D$ and which grows substantially once the responses are
contaminated as well ($Y,DY,XDY$). In the case of the standard moment
conditions $Std$, the RMSEs increase 3--4 times compared to the
clean data and even exceed those for $Mev$ and $Tev$, which are
no longer $\sqrt{N}$ consistent. On the other hand, the robust moment
conditions $Me$ and $Te$ generally result in smaller RMSEs. These
RMSEs stay however largely unaffected by various contamination schemes
only for the ML methods that are themselves robust. These are again
RFAbs and ELTS, which provide stable estimates irrespective of the
contamination scheme. Just as for the other DGPs, the moment condition
$Te$ provides more precise estimates than $Me.$

Altogether, the proposed moment conditions for the DML estimation
of PLM can provide precise and robust estimators of the treatment
parameter, but only if they are combined with a robust ML method for
estimation of the nuisance functions.

\begin{table}
\caption{The biases of all DML2 estimators of $\theta_{0}$ for $DGP3$ with
sample size $500$.}
\label{Table 6}
\centering{}%
\begin{tabular}{ll|rrrrrrrr}
\hline 
 &  & \multicolumn{8}{c}{$10\%$ Contamination, $l=10$}\tabularnewline
\cline{4-10}
MC & ML & $Clean$ & $X$ & $D$ & $Y$ & $XD$ & $XY$ & $DY$ & $XDY$\tabularnewline
\hline 
\foreignlanguage{american}{Std} & \foreignlanguage{american}{RFSqr} & \foreignlanguage{american}{-0.010} & \foreignlanguage{american}{-0.027} & \foreignlanguage{american}{-0.909} & \foreignlanguage{american}{-0.112} & \foreignlanguage{american}{-0.118} & \foreignlanguage{american}{-0.121} & \foreignlanguage{american}{-1.798} & \foreignlanguage{american}{-0.107}\tabularnewline
 & \foreignlanguage{american}{RFAbs} & \foreignlanguage{american}{-0.019} & \foreignlanguage{american}{-0.024} & \foreignlanguage{american}{-0.907} & \foreignlanguage{american}{-0.125} & \foreignlanguage{american}{-0.111} & \foreignlanguage{american}{-0.118} & \foreignlanguage{american}{-1.796} & \foreignlanguage{american}{-0.111}\tabularnewline
 & \foreignlanguage{american}{Lasso} & \foreignlanguage{american}{-0.005} & \foreignlanguage{american}{-0.020} & \foreignlanguage{american}{-0.896} & \foreignlanguage{american}{-0.061} & \foreignlanguage{american}{-0.375} & \foreignlanguage{american}{-0.129} & \foreignlanguage{american}{-1.759} & \foreignlanguage{american}{-0.361}\tabularnewline
 & \foreignlanguage{american}{SLTS} & \foreignlanguage{american}{0.010} & \foreignlanguage{american}{0.009} & \foreignlanguage{american}{-0.881} & \foreignlanguage{american}{-0.091} & \foreignlanguage{american}{-0.884} & \foreignlanguage{american}{-0.086} & \foreignlanguage{american}{-1.775} & \foreignlanguage{american}{-1.773}\tabularnewline
 & \foreignlanguage{american}{LS} & \foreignlanguage{american}{-0.118} & \foreignlanguage{american}{-0.066} & \foreignlanguage{american}{-0.874} & \foreignlanguage{american}{0.109} & \foreignlanguage{american}{-0.251} & \foreignlanguage{american}{-0.074} & \foreignlanguage{american}{-1.705} & \foreignlanguage{american}{-0.048}\tabularnewline
 & \foreignlanguage{american}{XBAbs} & \foreignlanguage{american}{-0.068} & \foreignlanguage{american}{-0.075} & \foreignlanguage{american}{-0.897} & \foreignlanguage{american}{-0.132} & \foreignlanguage{american}{-0.335} & \foreignlanguage{american}{-0.182} & \foreignlanguage{american}{-1.767} & \foreignlanguage{american}{-0.434}\tabularnewline
 & \foreignlanguage{american}{XBSqr} & \foreignlanguage{american}{-0.025} & \foreignlanguage{american}{-0.028} & \foreignlanguage{american}{-0.888} & \foreignlanguage{american}{-0.095} & \foreignlanguage{american}{-0.305} & \foreignlanguage{american}{-0.134} & \foreignlanguage{american}{-1.746} & \foreignlanguage{american}{-0.425}\tabularnewline
\hline 
\foreignlanguage{american}{Te} & \foreignlanguage{american}{RFSqr} & \foreignlanguage{american}{-0.014} & \foreignlanguage{american}{-0.027} & \foreignlanguage{american}{-0.903} & \foreignlanguage{american}{-0.020} & \foreignlanguage{american}{-0.084} & \foreignlanguage{american}{-0.100} & \foreignlanguage{american}{-1.816} & \foreignlanguage{american}{-0.096}\tabularnewline
 & \foreignlanguage{american}{RFAbs} & \foreignlanguage{american}{-0.016} & \foreignlanguage{american}{-0.027} & \foreignlanguage{american}{-0.456} & \foreignlanguage{american}{-0.015} & \foreignlanguage{american}{-0.082} & \foreignlanguage{american}{-0.103} & \foreignlanguage{american}{-0.657} & \foreignlanguage{american}{-0.101}\tabularnewline
 & \foreignlanguage{american}{Lasso} & \foreignlanguage{american}{-0.004} & \foreignlanguage{american}{-0.018} & \foreignlanguage{american}{-0.876} & \foreignlanguage{american}{0.051} & \foreignlanguage{american}{-0.217} & \foreignlanguage{american}{-0.079} & \foreignlanguage{american}{-1.309} & \foreignlanguage{american}{-0.122}\tabularnewline
 & \foreignlanguage{american}{SLTS} & \foreignlanguage{american}{0.010} & \foreignlanguage{american}{0.014} & \foreignlanguage{american}{-0.311} & \foreignlanguage{american}{0.009} & \foreignlanguage{american}{-0.309} & \foreignlanguage{american}{0.012} & \foreignlanguage{american}{-0.453} & \foreignlanguage{american}{-0.499}\tabularnewline
 & \foreignlanguage{american}{LS} & \foreignlanguage{american}{-0.051} & \foreignlanguage{american}{-0.029} & \foreignlanguage{american}{-0.912} & \foreignlanguage{american}{-0.433} & \foreignlanguage{american}{-0.455} & \foreignlanguage{american}{-0.104} & \foreignlanguage{american}{-1.735} & \foreignlanguage{american}{-0.113}\tabularnewline
 & \foreignlanguage{american}{XBAbs} & \foreignlanguage{american}{-0.069} & \foreignlanguage{american}{-0.067} & \foreignlanguage{american}{-0.542} & \foreignlanguage{american}{-0.049} & \foreignlanguage{american}{-0.166} & \foreignlanguage{american}{-0.164} & \foreignlanguage{american}{-0.735} & \foreignlanguage{american}{-0.252}\tabularnewline
 & \foreignlanguage{american}{XBSqr} & \foreignlanguage{american}{-0.026} & \foreignlanguage{american}{-0.033} & \foreignlanguage{american}{-0.867} & \foreignlanguage{american}{-0.000} & \foreignlanguage{american}{-0.120} & \foreignlanguage{american}{-0.094} & \foreignlanguage{american}{-1.356} & \foreignlanguage{american}{-0.157}\tabularnewline
\hline 
\foreignlanguage{american}{Tev} & \foreignlanguage{american}{RFSqr} & \foreignlanguage{american}{-0.009} & \foreignlanguage{american}{-0.018} & \foreignlanguage{american}{-0.687} & \foreignlanguage{american}{0.008} & \foreignlanguage{american}{-0.092} & \foreignlanguage{american}{-0.099} & \foreignlanguage{american}{-1.281} & \foreignlanguage{american}{-0.093}\tabularnewline
 & \foreignlanguage{american}{RFAbs} & \foreignlanguage{american}{-0.018} & \foreignlanguage{american}{-0.024} & \foreignlanguage{american}{-0.085} & \foreignlanguage{american}{-0.001} & \foreignlanguage{american}{-0.096} & \foreignlanguage{american}{-0.101} & \foreignlanguage{american}{-0.130} & \foreignlanguage{american}{-0.096}\tabularnewline
 & \foreignlanguage{american}{Lasso} & \foreignlanguage{american}{-0.005} & \foreignlanguage{american}{-0.017} & \foreignlanguage{american}{-0.565} & \foreignlanguage{american}{0.071} & \foreignlanguage{american}{-0.146} & \foreignlanguage{american}{-0.089} & \foreignlanguage{american}{-0.888} & \foreignlanguage{american}{-0.120}\tabularnewline
 & \foreignlanguage{american}{SLTS} & \foreignlanguage{american}{0.009} & \foreignlanguage{american}{0.012} & \foreignlanguage{american}{0.004} & \foreignlanguage{american}{0.011} & \foreignlanguage{american}{0.011} & \foreignlanguage{american}{0.014} & \foreignlanguage{american}{0.007} & \foreignlanguage{american}{0.013}\tabularnewline
 & \foreignlanguage{american}{LS} & \foreignlanguage{american}{0.001} & \foreignlanguage{american}{0.056} & \foreignlanguage{american}{-0.878} & \foreignlanguage{american}{-0.264} & \foreignlanguage{american}{-0.359} & \foreignlanguage{american}{0.004} & \foreignlanguage{american}{-1.726} & \foreignlanguage{american}{0.005}\tabularnewline
 & \foreignlanguage{american}{XBAbs} & \foreignlanguage{american}{-0.063} & \foreignlanguage{american}{-0.068} & \foreignlanguage{american}{-0.175} & \foreignlanguage{american}{-0.032} & \foreignlanguage{american}{-0.152} & \foreignlanguage{american}{-0.155} & \foreignlanguage{american}{-0.208} & \foreignlanguage{american}{-0.215}\tabularnewline
 & \foreignlanguage{american}{XBSqr} & \foreignlanguage{american}{-0.028} & \foreignlanguage{american}{-0.030} & \foreignlanguage{american}{-0.522} & \foreignlanguage{american}{0.029} & \foreignlanguage{american}{-0.114} & \foreignlanguage{american}{-0.097} & \foreignlanguage{american}{-0.891} & \foreignlanguage{american}{-0.151}\tabularnewline
\hline 
\foreignlanguage{american}{Me} & \foreignlanguage{american}{RFSqr} & \foreignlanguage{american}{-0.014} & \foreignlanguage{american}{-0.021} & \foreignlanguage{american}{-0.899} & \foreignlanguage{american}{-0.025} & \foreignlanguage{american}{-0.081} & \foreignlanguage{american}{-0.090} & \foreignlanguage{american}{-1.821} & \foreignlanguage{american}{-0.088}\tabularnewline
 & \foreignlanguage{american}{RFAbs} & \foreignlanguage{american}{-0.018} & \foreignlanguage{american}{-0.032} & \foreignlanguage{american}{-0.891} & \foreignlanguage{american}{-0.013} & \foreignlanguage{american}{-0.085} & \foreignlanguage{american}{-0.090} & \foreignlanguage{american}{-1.834} & \foreignlanguage{american}{-0.092}\tabularnewline
 & \foreignlanguage{american}{Lasso} & \foreignlanguage{american}{0.000} & \foreignlanguage{american}{-0.018} & \foreignlanguage{american}{-0.881} & \foreignlanguage{american}{0.050} & \foreignlanguage{american}{-0.250} & \foreignlanguage{american}{-0.083} & \foreignlanguage{american}{-1.815} & \foreignlanguage{american}{-0.170}\tabularnewline
 & \foreignlanguage{american}{SLTS} & \foreignlanguage{american}{0.015} & \foreignlanguage{american}{0.017} & \foreignlanguage{american}{-0.857} & \foreignlanguage{american}{0.011} & \foreignlanguage{american}{-0.858} & \foreignlanguage{american}{0.013} & \foreignlanguage{american}{-1.840} & \foreignlanguage{american}{-1.843}\tabularnewline
 & \foreignlanguage{american}{LS} & \foreignlanguage{american}{-0.006} & \foreignlanguage{american}{0.002} & \foreignlanguage{american}{-0.855} & \foreignlanguage{american}{-0.296} & \foreignlanguage{american}{-0.358} & \foreignlanguage{american}{-0.110} & \foreignlanguage{american}{-1.725} & \foreignlanguage{american}{-0.054}\tabularnewline
 & \foreignlanguage{american}{XBAbs} & \foreignlanguage{american}{-0.063} & \foreignlanguage{american}{-0.070} & \foreignlanguage{american}{-0.881} & \foreignlanguage{american}{-0.042} & \foreignlanguage{american}{-0.200} & \foreignlanguage{american}{-0.149} & \foreignlanguage{american}{-1.817} & \foreignlanguage{american}{-0.260}\tabularnewline
 & \foreignlanguage{american}{XBSqr} & \foreignlanguage{american}{-0.021} & \foreignlanguage{american}{-0.030} & \foreignlanguage{american}{-0.874} & \foreignlanguage{american}{0.009} & \foreignlanguage{american}{-0.153} & \foreignlanguage{american}{-0.090} & \foreignlanguage{american}{-1.794} & \foreignlanguage{american}{-0.184}\tabularnewline
\hline 
\foreignlanguage{american}{Mev} & \foreignlanguage{american}{RFSqr} & \foreignlanguage{american}{-0.010} & \foreignlanguage{american}{-0.017} & \foreignlanguage{american}{-0.646} & \foreignlanguage{american}{-0.021} & \foreignlanguage{american}{-0.086} & \foreignlanguage{american}{-0.094} & \foreignlanguage{american}{-1.281} & \foreignlanguage{american}{-0.095}\tabularnewline
 & \foreignlanguage{american}{RFAbs} & \foreignlanguage{american}{-0.014} & \foreignlanguage{american}{-0.020} & \foreignlanguage{american}{-0.081} & \foreignlanguage{american}{-0.011} & \foreignlanguage{american}{-0.091} & \foreignlanguage{american}{-0.105} & \foreignlanguage{american}{-0.113} & \foreignlanguage{american}{-0.091}\tabularnewline
 & \foreignlanguage{american}{Lasso} & \foreignlanguage{american}{0.000} & \foreignlanguage{american}{-0.014} & \foreignlanguage{american}{-0.567} & \foreignlanguage{american}{0.051} & \foreignlanguage{american}{-0.134} & \foreignlanguage{american}{-0.082} & \foreignlanguage{american}{-1.110} & \foreignlanguage{american}{-0.134}\tabularnewline
 & \foreignlanguage{american}{SLTS} & \foreignlanguage{american}{0.016} & \foreignlanguage{american}{0.013} & \foreignlanguage{american}{0.010} & \foreignlanguage{american}{0.009} & \foreignlanguage{american}{0.013} & \foreignlanguage{american}{0.020} & \foreignlanguage{american}{0.011} & \foreignlanguage{american}{0.016}\tabularnewline
 & \foreignlanguage{american}{LS} & \foreignlanguage{american}{0.024} & \foreignlanguage{american}{0.009} & \foreignlanguage{american}{-0.866} & \foreignlanguage{american}{-0.189} & \foreignlanguage{american}{-0.396} & \foreignlanguage{american}{0.016} & \foreignlanguage{american}{-1.719} & \foreignlanguage{american}{-0.049}\tabularnewline
 & \foreignlanguage{american}{XBAbs} & \foreignlanguage{american}{-0.059} & \foreignlanguage{american}{-0.062} & \foreignlanguage{american}{-0.155} & \foreignlanguage{american}{-0.035} & \foreignlanguage{american}{-0.142} & \foreignlanguage{american}{-0.150} & \foreignlanguage{american}{-0.175} & \foreignlanguage{american}{-0.213}\tabularnewline
 & \foreignlanguage{american}{XBSqr} & \foreignlanguage{american}{-0.019} & \foreignlanguage{american}{-0.030} & \foreignlanguage{american}{-0.514} & \foreignlanguage{american}{0.008} & \foreignlanguage{american}{-0.111} & \foreignlanguage{american}{-0.091} & \foreignlanguage{american}{-1.022} & \foreignlanguage{american}{-0.144}\tabularnewline
\hline 
\end{tabular}
\end{table}

\begin{table}
\caption{The RMSE of all DML2 estimators of $\theta_{0}$ for $DGP3$ with
sample size $500$.}
\label{Table 7}
\centering{}%
\begin{tabular}{ll|rrrrrrrr}
\hline 
 &  & \multicolumn{8}{c}{$10\%$ Contamination, $l=10$}\tabularnewline
\cline{4-10}
MC & ML & $Clean$ & $X$ & $D$ & $Y$ & $XD$ & $XY$ & $DY$ & $XDY$\tabularnewline
\hline 
\foreignlanguage{american}{Std} & \foreignlanguage{american}{RFSqr} & \foreignlanguage{american}{0.046} & \foreignlanguage{american}{0.050} & \foreignlanguage{american}{0.910} & \foreignlanguage{american}{0.179} & \foreignlanguage{american}{0.128} & \foreignlanguage{american}{0.130} & \foreignlanguage{american}{1.798} & \foreignlanguage{american}{0.120}\tabularnewline
 & \foreignlanguage{american}{RFAbs} & \foreignlanguage{american}{0.051} & \foreignlanguage{american}{0.051} & \foreignlanguage{american}{0.907} & \foreignlanguage{american}{0.181} & \foreignlanguage{american}{0.123} & \foreignlanguage{american}{0.129} & \foreignlanguage{american}{1.796} & \foreignlanguage{american}{0.122}\tabularnewline
 & \foreignlanguage{american}{Lasso} & \foreignlanguage{american}{0.051} & \foreignlanguage{american}{0.052} & \foreignlanguage{american}{0.896} & \foreignlanguage{american}{0.147} & \foreignlanguage{american}{0.380} & \foreignlanguage{american}{0.144} & \foreignlanguage{american}{1.759} & \foreignlanguage{american}{0.368}\tabularnewline
 & \foreignlanguage{american}{SLTS} & \foreignlanguage{american}{0.041} & \foreignlanguage{american}{0.038} & \foreignlanguage{american}{0.882} & \foreignlanguage{american}{0.154} & \foreignlanguage{american}{0.884} & \foreignlanguage{american}{0.140} & \foreignlanguage{american}{1.775} & \foreignlanguage{american}{1.773}\tabularnewline
 & \foreignlanguage{american}{LS} & \foreignlanguage{american}{1.693} & \foreignlanguage{american}{0.947} & \foreignlanguage{american}{1.027} & \foreignlanguage{american}{2.934} & \foreignlanguage{american}{0.938} & \foreignlanguage{american}{1.175} & \foreignlanguage{american}{1.938} & \foreignlanguage{american}{1.294}\tabularnewline
 & \foreignlanguage{american}{XBAbs} & \foreignlanguage{american}{0.084} & \foreignlanguage{american}{0.089} & \foreignlanguage{american}{0.897} & \foreignlanguage{american}{0.186} & \foreignlanguage{american}{0.345} & \foreignlanguage{american}{0.190} & \foreignlanguage{american}{1.767} & \foreignlanguage{american}{0.444}\tabularnewline
 & \foreignlanguage{american}{XBSqr} & \foreignlanguage{american}{0.045} & \foreignlanguage{american}{0.051} & \foreignlanguage{american}{0.889} & \foreignlanguage{american}{0.159} & \foreignlanguage{american}{0.313} & \foreignlanguage{american}{0.142} & \foreignlanguage{american}{1.746} & \foreignlanguage{american}{0.438}\tabularnewline
\hline 
\foreignlanguage{american}{Te} & \foreignlanguage{american}{RFSqr} & \foreignlanguage{american}{0.051} & \foreignlanguage{american}{0.052} & \foreignlanguage{american}{0.904} & \foreignlanguage{american}{0.077} & \foreignlanguage{american}{0.098} & \foreignlanguage{american}{0.114} & \foreignlanguage{american}{1.817} & \foreignlanguage{american}{0.108}\tabularnewline
 & \foreignlanguage{american}{RFAbs} & \foreignlanguage{american}{0.050} & \foreignlanguage{american}{0.054} & \foreignlanguage{american}{0.581} & \foreignlanguage{american}{0.052} & \foreignlanguage{american}{0.097} & \foreignlanguage{american}{0.116} & \foreignlanguage{american}{0.999} & \foreignlanguage{american}{0.115}\tabularnewline
 & \foreignlanguage{american}{Lasso} & \foreignlanguage{american}{0.054} & \foreignlanguage{american}{0.056} & \foreignlanguage{american}{0.877} & \foreignlanguage{american}{0.083} & \foreignlanguage{american}{0.227} & \foreignlanguage{american}{0.098} & \foreignlanguage{american}{1.377} & \foreignlanguage{american}{0.138}\tabularnewline
 & \foreignlanguage{american}{SLTS} & \foreignlanguage{american}{0.040} & \foreignlanguage{american}{0.042} & \foreignlanguage{american}{0.502} & \foreignlanguage{american}{0.045} & \foreignlanguage{american}{0.507} & \foreignlanguage{american}{0.045} & \foreignlanguage{american}{0.899} & \foreignlanguage{american}{0.939}\tabularnewline
 & \foreignlanguage{american}{LS} & \foreignlanguage{american}{0.641} & \foreignlanguage{american}{0.680} & \foreignlanguage{american}{0.994} & \foreignlanguage{american}{1.810} & \foreignlanguage{american}{0.849} & \foreignlanguage{american}{0.882} & \foreignlanguage{american}{1.840} & \foreignlanguage{american}{1.009}\tabularnewline
 & \foreignlanguage{american}{XBAbs} & \foreignlanguage{american}{0.085} & \foreignlanguage{american}{0.085} & \foreignlanguage{american}{0.614} & \foreignlanguage{american}{0.072} & \foreignlanguage{american}{0.176} & \foreignlanguage{american}{0.173} & \foreignlanguage{american}{1.029} & \foreignlanguage{american}{0.261}\tabularnewline
 & \foreignlanguage{american}{XBSqr} & \foreignlanguage{american}{0.048} & \foreignlanguage{american}{0.052} & \foreignlanguage{american}{0.867} & \foreignlanguage{american}{0.057} & \foreignlanguage{american}{0.130} & \foreignlanguage{american}{0.105} & \foreignlanguage{american}{1.417} & \foreignlanguage{american}{0.165}\tabularnewline
\hline 
\foreignlanguage{american}{Tev} & \foreignlanguage{american}{RFSqr} & \foreignlanguage{american}{0.053} & \foreignlanguage{american}{0.052} & \foreignlanguage{american}{0.688} & \foreignlanguage{american}{0.093} & \foreignlanguage{american}{0.107} & \foreignlanguage{american}{0.114} & \foreignlanguage{american}{1.283} & \foreignlanguage{american}{0.108}\tabularnewline
 & \foreignlanguage{american}{RFAbs} & \foreignlanguage{american}{0.054} & \foreignlanguage{american}{0.058} & \foreignlanguage{american}{0.099} & \foreignlanguage{american}{0.061} & \foreignlanguage{american}{0.111} & \foreignlanguage{american}{0.112} & \foreignlanguage{american}{0.139} & \foreignlanguage{american}{0.113}\tabularnewline
 & \foreignlanguage{american}{Lasso} & \foreignlanguage{american}{0.053} & \foreignlanguage{american}{0.055} & \foreignlanguage{american}{0.567} & \foreignlanguage{american}{0.112} & \foreignlanguage{american}{0.157} & \foreignlanguage{american}{0.109} & \foreignlanguage{american}{0.890} & \foreignlanguage{american}{0.134}\tabularnewline
 & \foreignlanguage{american}{SLTS} & \foreignlanguage{american}{0.045} & \foreignlanguage{american}{0.045} & \foreignlanguage{american}{0.043} & \foreignlanguage{american}{0.050} & \foreignlanguage{american}{0.044} & \foreignlanguage{american}{0.048} & \foreignlanguage{american}{0.043} & \foreignlanguage{american}{0.046}\tabularnewline
 & \foreignlanguage{american}{LS} & \foreignlanguage{american}{0.475} & \foreignlanguage{american}{0.454} & \foreignlanguage{american}{0.913} & \foreignlanguage{american}{1.432} & \foreignlanguage{american}{0.569} & \foreignlanguage{american}{0.467} & \foreignlanguage{american}{1.785} & \foreignlanguage{american}{0.474}\tabularnewline
 & \foreignlanguage{american}{XBAbs} & \foreignlanguage{american}{0.084} & \foreignlanguage{american}{0.089} & \foreignlanguage{american}{0.186} & \foreignlanguage{american}{0.071} & \foreignlanguage{american}{0.161} & \foreignlanguage{american}{0.167} & \foreignlanguage{american}{0.217} & \foreignlanguage{american}{0.223}\tabularnewline
 & \foreignlanguage{american}{XBSqr} & \foreignlanguage{american}{0.049} & \foreignlanguage{american}{0.053} & \foreignlanguage{american}{0.525} & \foreignlanguage{american}{0.082} & \foreignlanguage{american}{0.124} & \foreignlanguage{american}{0.107} & \foreignlanguage{american}{0.892} & \foreignlanguage{american}{0.160}\tabularnewline
\hline 
\foreignlanguage{american}{Me} & \foreignlanguage{american}{RFSqr} & \foreignlanguage{american}{0.064} & \foreignlanguage{american}{0.062} & \foreignlanguage{american}{0.899} & \foreignlanguage{american}{0.099} & \foreignlanguage{american}{0.102} & \foreignlanguage{american}{0.110} & \foreignlanguage{american}{1.822} & \foreignlanguage{american}{0.105}\tabularnewline
 & \foreignlanguage{american}{RFAbs} & \foreignlanguage{american}{0.058} & \foreignlanguage{american}{0.069} & \foreignlanguage{american}{0.891} & \foreignlanguage{american}{0.070} & \foreignlanguage{american}{0.104} & \foreignlanguage{american}{0.108} & \foreignlanguage{american}{1.834} & \foreignlanguage{american}{0.110}\tabularnewline
 & \foreignlanguage{american}{Lasso} & \foreignlanguage{american}{0.064} & \foreignlanguage{american}{0.062} & \foreignlanguage{american}{0.881} & \foreignlanguage{american}{0.108} & \foreignlanguage{american}{0.259} & \foreignlanguage{american}{0.105} & \foreignlanguage{american}{1.815} & \foreignlanguage{american}{0.183}\tabularnewline
 & \foreignlanguage{american}{SLTS} & \foreignlanguage{american}{0.053} & \foreignlanguage{american}{0.052} & \foreignlanguage{american}{0.858} & \foreignlanguage{american}{0.053} & \foreignlanguage{american}{0.858} & \foreignlanguage{american}{0.054} & \foreignlanguage{american}{1.841} & \foreignlanguage{american}{1.844}\tabularnewline
 & \foreignlanguage{american}{LS} & \foreignlanguage{american}{0.972} & \foreignlanguage{american}{0.811} & \foreignlanguage{american}{0.966} & \foreignlanguage{american}{2.786} & \foreignlanguage{american}{0.906} & \foreignlanguage{american}{1.015} & \foreignlanguage{american}{1.841} & \foreignlanguage{american}{1.008}\tabularnewline
 & \foreignlanguage{american}{XBAbs} & \foreignlanguage{american}{0.088} & \foreignlanguage{american}{0.093} & \foreignlanguage{american}{0.881} & \foreignlanguage{american}{0.081} & \foreignlanguage{american}{0.211} & \foreignlanguage{american}{0.165} & \foreignlanguage{american}{1.818} & \foreignlanguage{american}{0.272}\tabularnewline
 & \foreignlanguage{american}{XBSqr} & \foreignlanguage{american}{0.054} & \foreignlanguage{american}{0.056} & \foreignlanguage{american}{0.875} & \foreignlanguage{american}{0.077} & \foreignlanguage{american}{0.165} & \foreignlanguage{american}{0.104} & \foreignlanguage{american}{1.794} & \foreignlanguage{american}{0.194}\tabularnewline
\hline 
\foreignlanguage{american}{Mev} & \foreignlanguage{american}{RFSqr} & \foreignlanguage{american}{0.074} & \foreignlanguage{american}{0.074} & \foreignlanguage{american}{0.649} & \foreignlanguage{american}{0.131} & \foreignlanguage{american}{0.112} & \foreignlanguage{american}{0.122} & \foreignlanguage{american}{1.284} & \foreignlanguage{american}{0.119}\tabularnewline
 & \foreignlanguage{american}{RFAbs} & \foreignlanguage{american}{0.072} & \foreignlanguage{american}{0.080} & \foreignlanguage{american}{0.108} & \foreignlanguage{american}{0.091} & \foreignlanguage{american}{0.115} & \foreignlanguage{american}{0.127} & \foreignlanguage{american}{0.137} & \foreignlanguage{american}{0.121}\tabularnewline
 & \foreignlanguage{american}{Lasso} & \foreignlanguage{american}{0.072} & \foreignlanguage{american}{0.077} & \foreignlanguage{american}{0.569} & \foreignlanguage{american}{0.134} & \foreignlanguage{american}{0.155} & \foreignlanguage{american}{0.115} & \foreignlanguage{american}{1.113} & \foreignlanguage{american}{0.154}\tabularnewline
 & \foreignlanguage{american}{SLTS} & \foreignlanguage{american}{0.064} & \foreignlanguage{american}{0.063} & \foreignlanguage{american}{0.060} & \foreignlanguage{american}{0.071} & \foreignlanguage{american}{0.064} & \foreignlanguage{american}{0.070} & \foreignlanguage{american}{0.061} & \foreignlanguage{american}{0.069}\tabularnewline
 & \foreignlanguage{american}{LS} & \foreignlanguage{american}{0.402} & \foreignlanguage{american}{0.403} & \foreignlanguage{american}{0.892} & \foreignlanguage{american}{1.378} & \foreignlanguage{american}{0.554} & \foreignlanguage{american}{0.445} & \foreignlanguage{american}{1.755} & \foreignlanguage{american}{0.391}\tabularnewline
 & \foreignlanguage{american}{XBAbs} & \foreignlanguage{american}{0.096} & \foreignlanguage{american}{0.099} & \foreignlanguage{american}{0.172} & \foreignlanguage{american}{0.097} & \foreignlanguage{american}{0.162} & \foreignlanguage{american}{0.173} & \foreignlanguage{american}{0.196} & \foreignlanguage{american}{0.231}\tabularnewline
 & \foreignlanguage{american}{XBSqr} & \foreignlanguage{american}{0.065} & \foreignlanguage{american}{0.073} & \foreignlanguage{american}{0.518} & \foreignlanguage{american}{0.104} & \foreignlanguage{american}{0.128} & \foreignlanguage{american}{0.110} & \foreignlanguage{american}{1.026} & \foreignlanguage{american}{0.159}\tabularnewline
\hline 
\end{tabular}
\end{table}

\begin{table}
\caption{The biases of all DML2 estimators of $\theta_{0}$ for $DGP4$ with
sample size $500$.}
\label{Table 8}
\centering{}%
\begin{tabular}{ll|rrrrrrrr}
\hline 
 &  & \multicolumn{8}{c}{$10\%$ Contamination, $l=10$}\tabularnewline
\cline{4-10}
MC & ML & $Clean$ & $X$ & $D$ & $Y$ & $XD$ & $XY$ & $DY$ & $XDY$\tabularnewline
\hline 
\foreignlanguage{american}{Std} & \foreignlanguage{american}{RFSqr} & \foreignlanguage{american}{0.029} & \foreignlanguage{american}{0.056} & \foreignlanguage{american}{-0.097} & \foreignlanguage{american}{-0.072} & \foreignlanguage{american}{-0.074} & \foreignlanguage{american}{-0.069} & \foreignlanguage{american}{-0.045} & \foreignlanguage{american}{-0.373}\tabularnewline
 & \foreignlanguage{american}{RFAbs} & \foreignlanguage{american}{0.035} & \foreignlanguage{american}{0.060} & \foreignlanguage{american}{-0.105} & \foreignlanguage{american}{-0.088} & \foreignlanguage{american}{-0.090} & \foreignlanguage{american}{-0.075} & \foreignlanguage{american}{-0.060} & \foreignlanguage{american}{-0.297}\tabularnewline
 & \foreignlanguage{american}{Lasso} & \foreignlanguage{american}{0.018} & \foreignlanguage{american}{0.103} & \foreignlanguage{american}{-0.105} & \foreignlanguage{american}{-0.011} & \foreignlanguage{american}{-0.024} & \foreignlanguage{american}{0.036} & \foreignlanguage{american}{0.003} & \foreignlanguage{american}{-0.338}\tabularnewline
 & \foreignlanguage{american}{ELTS} & \foreignlanguage{american}{0.017} & \foreignlanguage{american}{0.064} & \foreignlanguage{american}{-0.102} & \foreignlanguage{american}{-0.102} & \foreignlanguage{american}{-0.083} & \foreignlanguage{american}{-0.046} & \foreignlanguage{american}{-0.094} & \foreignlanguage{american}{-0.333}\tabularnewline
 & \foreignlanguage{american}{LS} & \foreignlanguage{american}{0.003} & \foreignlanguage{american}{0.039} & \foreignlanguage{american}{-0.136} & \foreignlanguage{american}{-0.106} & \foreignlanguage{american}{-0.134} & \foreignlanguage{american}{-0.056} & \foreignlanguage{american}{-0.086} & \foreignlanguage{american}{-0.367}\tabularnewline
 & \foreignlanguage{american}{XBAbs} & \foreignlanguage{american}{0.078} & \foreignlanguage{american}{0.114} & \foreignlanguage{american}{-0.047} & \foreignlanguage{american}{0.090} & \foreignlanguage{american}{-0.016} & \foreignlanguage{american}{-0.055} & \foreignlanguage{american}{0.201} & \foreignlanguage{american}{0.008}\tabularnewline
 & \foreignlanguage{american}{XBSqr} & \foreignlanguage{american}{0.322} & \foreignlanguage{american}{0.325} & \foreignlanguage{american}{0.182} & \foreignlanguage{american}{0.170} & \foreignlanguage{american}{0.196} & \foreignlanguage{american}{0.184} & \foreignlanguage{american}{0.189} & \foreignlanguage{american}{-0.008}\tabularnewline
\hline 
\foreignlanguage{american}{Te} & \foreignlanguage{american}{RFSqr} & \foreignlanguage{american}{0.024} & \foreignlanguage{american}{0.055} & \foreignlanguage{american}{-0.089} & \foreignlanguage{american}{0.002} & \foreignlanguage{american}{-0.063} & \foreignlanguage{american}{-0.078} & \foreignlanguage{american}{-0.001} & \foreignlanguage{american}{-0.049}\tabularnewline
 & \foreignlanguage{american}{RFAbs} & \foreignlanguage{american}{0.030} & \foreignlanguage{american}{0.067} & \foreignlanguage{american}{-0.086} & \foreignlanguage{american}{0.036} & \foreignlanguage{american}{-0.077} & \foreignlanguage{american}{-0.075} & \foreignlanguage{american}{0.052} & \foreignlanguage{american}{-0.008}\tabularnewline
 & \foreignlanguage{american}{Lasso} & \foreignlanguage{american}{0.015} & \foreignlanguage{american}{0.111} & \foreignlanguage{american}{-0.099} & \foreignlanguage{american}{0.100} & \foreignlanguage{american}{-0.024} & \foreignlanguage{american}{0.094} & \foreignlanguage{american}{0.148} & \foreignlanguage{american}{-0.066}\tabularnewline
 & \foreignlanguage{american}{ELTS} & \foreignlanguage{american}{0.007} & \foreignlanguage{american}{0.061} & \foreignlanguage{american}{-0.105} & \foreignlanguage{american}{0.023} & \foreignlanguage{american}{-0.058} & \foreignlanguage{american}{0.014} & \foreignlanguage{american}{0.007} & \foreignlanguage{american}{0.015}\tabularnewline
 & \foreignlanguage{american}{LS} & \foreignlanguage{american}{-0.014} & \foreignlanguage{american}{0.038} & \foreignlanguage{american}{-0.122} & \foreignlanguage{american}{-0.003} & \foreignlanguage{american}{-0.108} & \foreignlanguage{american}{-0.019} & \foreignlanguage{american}{0.008} & \foreignlanguage{american}{-0.157}\tabularnewline
 & \foreignlanguage{american}{XBAbs} & \foreignlanguage{american}{0.086} & \foreignlanguage{american}{0.109} & \foreignlanguage{american}{-0.027} & \foreignlanguage{american}{0.243} & \foreignlanguage{american}{-0.007} & \foreignlanguage{american}{-0.048} & \foreignlanguage{american}{0.251} & \foreignlanguage{american}{0.102}\tabularnewline
 & \foreignlanguage{american}{XBSqr} & \foreignlanguage{american}{0.308} & \foreignlanguage{american}{0.319} & \foreignlanguage{american}{0.190} & \foreignlanguage{american}{0.331} & \foreignlanguage{american}{0.202} & \foreignlanguage{american}{0.214} & \foreignlanguage{american}{0.332} & \foreignlanguage{american}{0.178}\tabularnewline
\hline 
\foreignlanguage{american}{Tev} & \foreignlanguage{american}{RFSqr} & \foreignlanguage{american}{0.022} & \foreignlanguage{american}{0.060} & \foreignlanguage{american}{-0.100} & \foreignlanguage{american}{-0.007} & \foreignlanguage{american}{-0.077} & \foreignlanguage{american}{-0.080} & \foreignlanguage{american}{0.003} & \foreignlanguage{american}{-0.095}\tabularnewline
 & \foreignlanguage{american}{RFAbs} & \foreignlanguage{american}{0.030} & \foreignlanguage{american}{0.053} & \foreignlanguage{american}{-0.093} & \foreignlanguage{american}{0.094} & \foreignlanguage{american}{-0.084} & \foreignlanguage{american}{-0.071} & \foreignlanguage{american}{0.084} & \foreignlanguage{american}{0.093}\tabularnewline
 & \foreignlanguage{american}{Lasso} & \foreignlanguage{american}{0.017} & \foreignlanguage{american}{0.111} & \foreignlanguage{american}{-0.101} & \foreignlanguage{american}{0.178} & \foreignlanguage{american}{-0.041} & \foreignlanguage{american}{0.039} & \foreignlanguage{american}{0.312} & \foreignlanguage{american}{-0.027}\tabularnewline
 & \foreignlanguage{american}{ELTS} & \foreignlanguage{american}{0.023} & \foreignlanguage{american}{0.060} & \foreignlanguage{american}{-0.108} & \foreignlanguage{american}{0.117} & \foreignlanguage{american}{-0.086} & \foreignlanguage{american}{-0.034} & \foreignlanguage{american}{0.083} & \foreignlanguage{american}{0.230}\tabularnewline
 & \foreignlanguage{american}{LS} & \foreignlanguage{american}{-0.000} & \foreignlanguage{american}{0.049} & \foreignlanguage{american}{-0.126} & \foreignlanguage{american}{0.013} & \foreignlanguage{american}{-0.113} & \foreignlanguage{american}{-0.052} & \foreignlanguage{american}{0.031} & \foreignlanguage{american}{-0.175}\tabularnewline
 & \foreignlanguage{american}{XBAbs} & \foreignlanguage{american}{0.072} & \foreignlanguage{american}{0.113} & \foreignlanguage{american}{-0.041} & \foreignlanguage{american}{0.534} & \foreignlanguage{american}{-0.016} & \foreignlanguage{american}{-0.041} & \foreignlanguage{american}{0.407} & \foreignlanguage{american}{0.232}\tabularnewline
 & \foreignlanguage{american}{XBSqr} & \foreignlanguage{american}{0.315} & \foreignlanguage{american}{0.327} & \foreignlanguage{american}{0.178} & \foreignlanguage{american}{0.426} & \foreignlanguage{american}{0.199} & \foreignlanguage{american}{0.201} & \foreignlanguage{american}{0.537} & \foreignlanguage{american}{0.199}\tabularnewline
\hline 
\foreignlanguage{american}{Me} & \foreignlanguage{american}{RFSqr} & \foreignlanguage{american}{0.024} & \foreignlanguage{american}{0.060} & \foreignlanguage{american}{-0.076} & \foreignlanguage{american}{0.018} & \foreignlanguage{american}{-0.056} & \foreignlanguage{american}{-0.063} & \foreignlanguage{american}{0.011} & \foreignlanguage{american}{-0.097}\tabularnewline
 & \foreignlanguage{american}{RFAbs} & \foreignlanguage{american}{0.026} & \foreignlanguage{american}{0.066} & \foreignlanguage{american}{-0.079} & \foreignlanguage{american}{0.036} & \foreignlanguage{american}{-0.057} & \foreignlanguage{american}{-0.067} & \foreignlanguage{american}{0.049} & \foreignlanguage{american}{-0.038}\tabularnewline
 & \foreignlanguage{american}{Lasso} & \foreignlanguage{american}{0.026} & \foreignlanguage{american}{0.120} & \foreignlanguage{american}{-0.076} & \foreignlanguage{american}{0.109} & \foreignlanguage{american}{-0.003} & \foreignlanguage{american}{0.092} & \foreignlanguage{american}{0.164} & \foreignlanguage{american}{-0.082}\tabularnewline
 & \foreignlanguage{american}{ELTS} & \foreignlanguage{american}{0.033} & \foreignlanguage{american}{0.062} & \foreignlanguage{american}{-0.094} & \foreignlanguage{american}{0.023} & \foreignlanguage{american}{-0.047} & \foreignlanguage{american}{0.008} & \foreignlanguage{american}{0.019} & \foreignlanguage{american}{-0.021}\tabularnewline
 & \foreignlanguage{american}{LS} & \foreignlanguage{american}{0.001} & \foreignlanguage{american}{0.044} & \foreignlanguage{american}{-0.122} & \foreignlanguage{american}{-0.019} & \foreignlanguage{american}{-0.105} & \foreignlanguage{american}{-0.009} & \foreignlanguage{american}{0.003} & \foreignlanguage{american}{-0.197}\tabularnewline
 & \foreignlanguage{american}{XBAbs} & \foreignlanguage{american}{0.076} & \foreignlanguage{american}{0.125} & \foreignlanguage{american}{-0.017} & \foreignlanguage{american}{0.237} & \foreignlanguage{american}{0.006} & \foreignlanguage{american}{-0.033} & \foreignlanguage{american}{0.255} & \foreignlanguage{american}{0.113}\tabularnewline
 & \foreignlanguage{american}{XBSqr} & \foreignlanguage{american}{0.306} & \foreignlanguage{american}{0.328} & \foreignlanguage{american}{0.210} & \foreignlanguage{american}{0.355} & \foreignlanguage{american}{0.233} & \foreignlanguage{american}{0.221} & \foreignlanguage{american}{0.338} & \foreignlanguage{american}{0.158}\tabularnewline
\hline 
\foreignlanguage{american}{Mev} & \foreignlanguage{american}{RFSqr} & \foreignlanguage{american}{0.105} & \foreignlanguage{american}{0.120} & \foreignlanguage{american}{-0.005} & \foreignlanguage{american}{0.105} & \foreignlanguage{american}{0.018} & \foreignlanguage{american}{-0.010} & \foreignlanguage{american}{0.084} & \foreignlanguage{american}{-0.066}\tabularnewline
 & \foreignlanguage{american}{RFAbs} & \foreignlanguage{american}{0.109} & \foreignlanguage{american}{0.139} & \foreignlanguage{american}{-0.012} & \foreignlanguage{american}{0.174} & \foreignlanguage{american}{0.024} & \foreignlanguage{american}{0.006} & \foreignlanguage{american}{0.159} & \foreignlanguage{american}{0.074}\tabularnewline
 & \foreignlanguage{american}{Lasso} & \foreignlanguage{american}{0.089} & \foreignlanguage{american}{0.123} & \foreignlanguage{american}{-0.017} & \foreignlanguage{american}{0.421} & \foreignlanguage{american}{0.014} & \foreignlanguage{american}{0.140} & \foreignlanguage{american}{0.412} & \foreignlanguage{american}{0.008}\tabularnewline
 & \foreignlanguage{american}{ELTS} & \foreignlanguage{american}{0.081} & \foreignlanguage{american}{0.105} & \foreignlanguage{american}{-0.015} & \foreignlanguage{american}{0.087} & \foreignlanguage{american}{0.004} & \foreignlanguage{american}{0.054} & \foreignlanguage{american}{0.048} & \foreignlanguage{american}{0.058}\tabularnewline
 & \foreignlanguage{american}{LS} & \foreignlanguage{american}{0.002} & \foreignlanguage{american}{0.033} & \foreignlanguage{american}{-0.114} & \foreignlanguage{american}{0.069} & \foreignlanguage{american}{-0.073} & \foreignlanguage{american}{0.010} & \foreignlanguage{american}{0.044} & \foreignlanguage{american}{-0.213}\tabularnewline
 & \foreignlanguage{american}{XBAbs} & \foreignlanguage{american}{0.124} & \foreignlanguage{american}{0.143} & \foreignlanguage{american}{0.017} & \foreignlanguage{american}{0.258} & \foreignlanguage{american}{0.031} & \foreignlanguage{american}{-0.012} & \foreignlanguage{american}{0.327} & \foreignlanguage{american}{0.138}\tabularnewline
 & \foreignlanguage{american}{XBSqr} & \foreignlanguage{american}{0.323} & \foreignlanguage{american}{0.334} & \foreignlanguage{american}{0.216} & \foreignlanguage{american}{0.382} & \foreignlanguage{american}{0.234} & \foreignlanguage{american}{0.225} & \foreignlanguage{american}{0.336} & \foreignlanguage{american}{0.130}\tabularnewline
\hline 
\end{tabular}
\end{table}

\begin{table}
\caption{The RMSE of all DML2 estimators of $\theta_{0}$ for $DGP4$ with
sample size $500$.}
\label{Table 9}
\centering{}%
\begin{tabular}{ll|rrrrrrrr}
\hline 
 &  & \multicolumn{8}{c}{$10\%$ Contamination, $l=10$}\tabularnewline
\cline{4-10}
MC & ML & $Clean$ & $X$ & $D$ & $Y$ & $XD$ & $XY$ & $DY$ & $XDY$\tabularnewline
\hline 
\foreignlanguage{american}{Std} & \foreignlanguage{american}{RFSqr} & \foreignlanguage{american}{0.114} & \foreignlanguage{american}{0.119} & \foreignlanguage{american}{0.147} & \foreignlanguage{american}{0.345} & \foreignlanguage{american}{0.129} & \foreignlanguage{american}{0.129} & \foreignlanguage{american}{0.388} & \foreignlanguage{american}{0.484}\tabularnewline
 & \foreignlanguage{american}{RFAbs} & \foreignlanguage{american}{0.114} & \foreignlanguage{american}{0.121} & \foreignlanguage{american}{0.147} & \foreignlanguage{american}{0.309} & \foreignlanguage{american}{0.137} & \foreignlanguage{american}{0.131} & \foreignlanguage{american}{0.343} & \foreignlanguage{american}{0.439}\tabularnewline
 & \foreignlanguage{american}{Lasso} & \foreignlanguage{american}{0.101} & \foreignlanguage{american}{0.149} & \foreignlanguage{american}{0.143} & \foreignlanguage{american}{0.274} & \foreignlanguage{american}{0.108} & \foreignlanguage{american}{0.121} & \foreignlanguage{american}{0.358} & \foreignlanguage{american}{0.467}\tabularnewline
 & \foreignlanguage{american}{ELTS} & \foreignlanguage{american}{0.090} & \foreignlanguage{american}{0.127} & \foreignlanguage{american}{0.141} & \foreignlanguage{american}{0.334} & \foreignlanguage{american}{0.131} & \foreignlanguage{american}{0.148} & \foreignlanguage{american}{0.365} & \foreignlanguage{american}{0.460}\tabularnewline
 & \foreignlanguage{american}{LS} & \foreignlanguage{american}{0.118} & \foreignlanguage{american}{0.121} & \foreignlanguage{american}{0.180} & \foreignlanguage{american}{0.384} & \foreignlanguage{american}{0.176} & \foreignlanguage{american}{0.147} & \foreignlanguage{american}{0.452} & \foreignlanguage{american}{0.520}\tabularnewline
 & \foreignlanguage{american}{XBAbs} & \foreignlanguage{american}{0.132} & \foreignlanguage{american}{0.153} & \foreignlanguage{american}{0.113} & \foreignlanguage{american}{0.297} & \foreignlanguage{american}{0.109} & \foreignlanguage{american}{0.113} & \foreignlanguage{american}{0.364} & \foreignlanguage{american}{0.318}\tabularnewline
 & \foreignlanguage{american}{XBSqr} & \foreignlanguage{american}{0.334} & \foreignlanguage{american}{0.336} & \foreignlanguage{american}{0.204} & \foreignlanguage{american}{0.311} & \foreignlanguage{american}{0.214} & \foreignlanguage{american}{0.211} & \foreignlanguage{american}{0.350} & \foreignlanguage{american}{0.290}\tabularnewline
\hline 
\foreignlanguage{american}{Te} & \foreignlanguage{american}{RFSqr} & \foreignlanguage{american}{0.115} & \foreignlanguage{american}{0.122} & \foreignlanguage{american}{0.145} & \foreignlanguage{american}{0.162} & \foreignlanguage{american}{0.127} & \foreignlanguage{american}{0.136} & \foreignlanguage{american}{0.194} & \foreignlanguage{american}{0.170}\tabularnewline
 & \foreignlanguage{american}{RFAbs} & \foreignlanguage{american}{0.118} & \foreignlanguage{american}{0.130} & \foreignlanguage{american}{0.139} & \foreignlanguage{american}{0.124} & \foreignlanguage{american}{0.134} & \foreignlanguage{american}{0.130} & \foreignlanguage{american}{0.118} & \foreignlanguage{american}{0.113}\tabularnewline
 & \foreignlanguage{american}{Lasso} & \foreignlanguage{american}{0.102} & \foreignlanguage{american}{0.157} & \foreignlanguage{american}{0.142} & \foreignlanguage{american}{0.169} & \foreignlanguage{american}{0.107} & \foreignlanguage{american}{0.147} & \foreignlanguage{american}{0.204} & \foreignlanguage{american}{0.166}\tabularnewline
 & \foreignlanguage{american}{ELTS} & \foreignlanguage{american}{0.106} & \foreignlanguage{american}{0.120} & \foreignlanguage{american}{0.146} & \foreignlanguage{american}{0.100} & \foreignlanguage{american}{0.119} & \foreignlanguage{american}{0.114} & \foreignlanguage{american}{0.103} & \foreignlanguage{american}{0.104}\tabularnewline
 & \foreignlanguage{american}{LS} & \foreignlanguage{american}{0.118} & \foreignlanguage{american}{0.125} & \foreignlanguage{american}{0.167} & \foreignlanguage{american}{0.196} & \foreignlanguage{american}{0.162} & \foreignlanguage{american}{0.121} & \foreignlanguage{american}{0.231} & \foreignlanguage{american}{0.273}\tabularnewline
 & \foreignlanguage{american}{XBAbs} & \foreignlanguage{american}{0.137} & \foreignlanguage{american}{0.153} & \foreignlanguage{american}{0.110} & \foreignlanguage{american}{0.270} & \foreignlanguage{american}{0.106} & \foreignlanguage{american}{0.116} & \foreignlanguage{american}{0.281} & \foreignlanguage{american}{0.173}\tabularnewline
 & \foreignlanguage{american}{XBSqr} & \foreignlanguage{american}{0.320} & \foreignlanguage{american}{0.331} & \foreignlanguage{american}{0.212} & \foreignlanguage{american}{0.353} & \foreignlanguage{american}{0.222} & \foreignlanguage{american}{0.236} & \foreignlanguage{american}{0.357} & \foreignlanguage{american}{0.228}\tabularnewline
\hline 
\foreignlanguage{american}{Tev} & \foreignlanguage{american}{RFSqr} & \foreignlanguage{american}{0.104} & \foreignlanguage{american}{0.127} & \foreignlanguage{american}{0.143} & \foreignlanguage{american}{0.280} & \foreignlanguage{american}{0.131} & \foreignlanguage{american}{0.134} & \foreignlanguage{american}{0.307} & \foreignlanguage{american}{0.276}\tabularnewline
 & \foreignlanguage{american}{RFAbs} & \foreignlanguage{american}{0.115} & \foreignlanguage{american}{0.116} & \foreignlanguage{american}{0.145} & \foreignlanguage{american}{0.187} & \foreignlanguage{american}{0.132} & \foreignlanguage{american}{0.122} & \foreignlanguage{american}{0.178} & \foreignlanguage{american}{0.187}\tabularnewline
 & \foreignlanguage{american}{Lasso} & \foreignlanguage{american}{0.100} & \foreignlanguage{american}{0.152} & \foreignlanguage{american}{0.141} & \foreignlanguage{american}{0.340} & \foreignlanguage{american}{0.111} & \foreignlanguage{american}{0.116} & \foreignlanguage{american}{0.455} & \foreignlanguage{american}{0.328}\tabularnewline
 & \foreignlanguage{american}{ELTS} & \foreignlanguage{american}{0.100} & \foreignlanguage{american}{0.114} & \foreignlanguage{american}{0.142} & \foreignlanguage{american}{0.194} & \foreignlanguage{american}{0.128} & \foreignlanguage{american}{0.116} & \foreignlanguage{american}{0.160} & \foreignlanguage{american}{0.271}\tabularnewline
 & \foreignlanguage{american}{LS} & \foreignlanguage{american}{0.123} & \foreignlanguage{american}{0.129} & \foreignlanguage{american}{0.170} & \foreignlanguage{american}{0.295} & \foreignlanguage{american}{0.164} & \foreignlanguage{american}{0.137} & \foreignlanguage{american}{0.344} & \foreignlanguage{american}{0.324}\tabularnewline
 & \foreignlanguage{american}{XBAbs} & \foreignlanguage{american}{0.128} & \foreignlanguage{american}{0.158} & \foreignlanguage{american}{0.112} & \foreignlanguage{american}{0.594} & \foreignlanguage{american}{0.108} & \foreignlanguage{american}{0.113} & \foreignlanguage{american}{0.473} & \foreignlanguage{american}{0.392}\tabularnewline
 & \foreignlanguage{american}{XBSqr} & \foreignlanguage{american}{0.326} & \foreignlanguage{american}{0.340} & \foreignlanguage{american}{0.201} & \foreignlanguage{american}{0.540} & \foreignlanguage{american}{0.218} & \foreignlanguage{american}{0.226} & \foreignlanguage{american}{0.669} & \foreignlanguage{american}{0.404}\tabularnewline
\hline 
\foreignlanguage{american}{Me} & \foreignlanguage{american}{RFSqr} & \foreignlanguage{american}{0.131} & \foreignlanguage{american}{0.138} & \foreignlanguage{american}{0.152} & \foreignlanguage{american}{0.217} & \foreignlanguage{american}{0.136} & \foreignlanguage{american}{0.145} & \foreignlanguage{american}{0.247} & \foreignlanguage{american}{0.213}\tabularnewline
 & \foreignlanguage{american}{RFAbs} & \foreignlanguage{american}{0.140} & \foreignlanguage{american}{0.144} & \foreignlanguage{american}{0.150} & \foreignlanguage{american}{0.166} & \foreignlanguage{american}{0.143} & \foreignlanguage{american}{0.155} & \foreignlanguage{american}{0.161} & \foreignlanguage{american}{0.150}\tabularnewline
 & \foreignlanguage{american}{Lasso} & \foreignlanguage{american}{0.121} & \foreignlanguage{american}{0.175} & \foreignlanguage{american}{0.149} & \foreignlanguage{american}{0.221} & \foreignlanguage{american}{0.128} & \foreignlanguage{american}{0.161} & \foreignlanguage{american}{0.276} & \foreignlanguage{american}{0.208}\tabularnewline
 & \foreignlanguage{american}{ELTS} & \foreignlanguage{american}{0.131} & \foreignlanguage{american}{0.144} & \foreignlanguage{american}{0.152} & \foreignlanguage{american}{0.135} & \foreignlanguage{american}{0.139} & \foreignlanguage{american}{0.118} & \foreignlanguage{american}{0.154} & \foreignlanguage{american}{0.135}\tabularnewline
 & \foreignlanguage{american}{LS} & \foreignlanguage{american}{0.140} & \foreignlanguage{american}{0.148} & \foreignlanguage{american}{0.184} & \foreignlanguage{american}{0.245} & \foreignlanguage{american}{0.177} & \foreignlanguage{american}{0.142} & \foreignlanguage{american}{0.288} & \foreignlanguage{american}{0.320}\tabularnewline
 & \foreignlanguage{american}{XBAbs} & \foreignlanguage{american}{0.150} & \foreignlanguage{american}{0.176} & \foreignlanguage{american}{0.133} & \foreignlanguage{american}{0.281} & \foreignlanguage{american}{0.135} & \foreignlanguage{american}{0.124} & \foreignlanguage{american}{0.298} & \foreignlanguage{american}{0.197}\tabularnewline
 & \foreignlanguage{american}{XBSqr} & \foreignlanguage{american}{0.328} & \foreignlanguage{american}{0.348} & \foreignlanguage{american}{0.241} & \foreignlanguage{american}{0.399} & \foreignlanguage{american}{0.261} & \foreignlanguage{american}{0.254} & \foreignlanguage{american}{0.387} & \foreignlanguage{american}{0.235}\tabularnewline
\hline 
\foreignlanguage{american}{Mev} & \foreignlanguage{american}{RFSqr} & \foreignlanguage{american}{0.174} & \foreignlanguage{american}{0.177} & \foreignlanguage{american}{0.131} & \foreignlanguage{american}{0.259} & \foreignlanguage{american}{0.139} & \foreignlanguage{american}{0.135} & \foreignlanguage{american}{0.291} & \foreignlanguage{american}{0.204}\tabularnewline
 & \foreignlanguage{american}{RFAbs} & \foreignlanguage{american}{0.165} & \foreignlanguage{american}{0.191} & \foreignlanguage{american}{0.124} & \foreignlanguage{american}{0.224} & \foreignlanguage{american}{0.127} & \foreignlanguage{american}{0.126} & \foreignlanguage{american}{0.218} & \foreignlanguage{american}{0.168}\tabularnewline
 & \foreignlanguage{american}{Lasso} & \foreignlanguage{american}{0.154} & \foreignlanguage{american}{0.181} & \foreignlanguage{american}{0.130} & \foreignlanguage{american}{0.486} & \foreignlanguage{american}{0.127} & \foreignlanguage{american}{0.199} & \foreignlanguage{american}{0.482} & \foreignlanguage{american}{0.212}\tabularnewline
 & \foreignlanguage{american}{ELTS} & \foreignlanguage{american}{0.145} & \foreignlanguage{american}{0.166} & \foreignlanguage{american}{0.125} & \foreignlanguage{american}{0.156} & \foreignlanguage{american}{0.124} & \foreignlanguage{american}{0.150} & \foreignlanguage{american}{0.144} & \foreignlanguage{american}{0.153}\tabularnewline
 & \foreignlanguage{american}{LS} & \foreignlanguage{american}{0.150} & \foreignlanguage{american}{0.146} & \foreignlanguage{american}{0.187} & \foreignlanguage{american}{0.284} & \foreignlanguage{american}{0.161} & \foreignlanguage{american}{0.150} & \foreignlanguage{american}{0.318} & \foreignlanguage{american}{0.338}\tabularnewline
 & \foreignlanguage{american}{XBAbs} & \foreignlanguage{american}{0.196} & \foreignlanguage{american}{0.215} & \foreignlanguage{american}{0.154} & \foreignlanguage{american}{0.381} & \foreignlanguage{american}{0.154} & \foreignlanguage{american}{0.158} & \foreignlanguage{american}{0.428} & \foreignlanguage{american}{0.345}\tabularnewline
 & \foreignlanguage{american}{XBSqr} & \foreignlanguage{american}{0.355} & \foreignlanguage{american}{0.360} & \foreignlanguage{american}{0.255} & \foreignlanguage{american}{1.586} & \foreignlanguage{american}{0.272} & \foreignlanguage{american}{0.272} & \foreignlanguage{american}{1.747} & \foreignlanguage{american}{1.231}\tabularnewline
\hline 
\end{tabular}
\end{table}

\clearpage
\newpage

\section{Applications}\label{sec:Applications}

To showcase the previously developed methods, we will apply them to
an empirical example in this section. The example involves a binary
treatment variable and the corresponding model is thus comparable
to DGP 4 used in Section \ref{sec:Simulation-results}. We therefore
apply the same ML methods and DML moment conditions as in Section
\ref{sec:Simulation-results} for DGP 4.

We study the treatment effect of the eligibility for the 401(k) plan,
which is an employer-sponsored pension saving plan, on the net financial
assets of the respondents. The data set was initially collected by
\citet{POTERBAETAL1995} and later analysed by \citet{benjamin2003does},
\citet{CHERNOZHUKOVETAL2018}, and \citet{Ahrensetal2024}, among
others. The dataset used has $9,915$ observations across all variables,
both continuous and binary, with no missing values. Following the
same arguments as in \citet{CHERNOZHUKOVETAL2018}, we consider the
treatment variable -- the eligibility for 401(k) -- to be exogenous.
The dependent variable corresponds to an individual's net total financial
assets, and to estimate its dependence on the eligibility for the
401(k) program, we use control variables age, income, family size,
number of years of education, and dummy variables for marital status,
two-earner income status, defined benefit pension status, individual
retirement account participation, and home-ownership. This set-up
aligns with that of \citet{CHERNOZHUKOVETAL2018} except of the dependent
variable being measured in thousands of dollars for the ease or reporting.

First, let us verify Assumption \ref{assu:symmetry} regarding the
symmetry of the error distribution of. We employ the symmetry test
by \citet{Miao2006Symmetry}; the test statistics as well as the
$m$-out-of-$n$ bootstrap $p$-values can be found in Table \ref{tab:symmetry}.
The results are computed for the residuals based on the DML2 estimates
using the standard moment condition (\ref{eq:plm-pomc}) ($Std)$,
the sign-function moment condition (\ref{eq:mede}) ($Me$), and the
trimmed moment condition (\ref{eq:trimef}) ($Te$) and the first
learner from Section \ref{sec:Simulation-results} (RFSqr). Based
on the results in \ref{tab:symmetry}, we do not reject the $H_{0}$
in any of the cases for $\alpha=0.05$ significance, supporting the
validity of the aforementioned assumptions. (At 5\% significance level,
the same conclusion holds also with the asymptotic $p$-values.)

\begin{table}
\begin{centering}
\caption{Results of the symmetry test of the regression residuals in the 401(k)
application.}\label{tab:symmetry}
\label{Table 10}
\par\end{centering}
\centering{}%
\begin{tabular}{cccc}
\hline 
 & $Std$ & $Te$ & $Me$\tabularnewline
\hline 
test statistic & $0.358$ & $1.873$ & $1.894$\tabularnewline
$p$-value & $0.887$ & $0.501$ & $0.489$\tabularnewline
\hline 
\end{tabular}
\end{table}

\begin{table}
\begin{centering}
\caption{The estimates, standard deviations, and $t$ statistics for the 401(k)
application.}\label{tab:401(k)-estimates}
\label{Table 11}
\par\end{centering}
\centering{}%
\begin{tabular}{ccccccccccccc}
\hline 
 & \multicolumn{3}{c}{$Std$} & \multicolumn{3}{c}{$StdOut$} & \multicolumn{3}{c}{$Te$} & \multicolumn{3}{c}{$Me$}\tabularnewline
\cline{2-13}
ML & $\hat{\theta}$ & $sd$ & $t$ & $\hat{\theta}$ & $sd$ & $t$ & $\hat{\theta}$ & $sd$ & $t$ & $\hat{\theta}$ & $sd$ & $t$\tabularnewline
\hline 
RFSqr & $8.74$ & $1.34$ & $6.54$ & $3.37$ & $0.23$ & $14.66$ & $3.76$ & $1.34$ & $2.82$ & $3.40$ & $1.33$ & $2.54$\tabularnewline
RFAbs & $8.36$ & $1.31$ & $6.37$ & $3.31$ & $0.23$ & $14.30$ & $3.20$ & $1.31$ & $\text{\ensuremath{2.44}}$ & $2.24$ & $1.31$ & $1.71$\tabularnewline
\foreignlanguage{american}{Lasso} & $9.50$ & $1.35$ & $7.02$ & $3.60$ & $0.24$ & $15.10$ & $4.37$ & $1.32$ & $3.23$ & $4.24$ & $1.35$ & $3.13$\tabularnewline
\foreignlanguage{american}{ELTS} & $1.64$ & $1.46$ & $1.13$ & $2.40$ & $0.36$ & $6.74$ & $2.66$ & $1.31$ & $1.82$ & $1.79$ & $1.46$ & $1.23$\tabularnewline
\foreignlanguage{american}{LS} & $9.89$ & $1.34$ & $7.38$ & $3.65$ & $0.24$ & $15.31$ & $4.66$ & $1.34$ & $3.48$ & $4.63$ & $1.34$ & $3.46$\tabularnewline
\foreignlanguage{american}{XBAbs} & $9.80$ & $1.38$ & $7.17$ & $3.81$ & $0.25$ & $15.36$ & $3.23$ & $1.37$ & $2.36$ & $2.44$ & $1.38$ & $1.78$\tabularnewline
\foreignlanguage{american}{XBSqr} & $9.54$ & $1.38$ & $6.80$ & $3.49$ & $0.24$ & $14.46$ & $3.68$ & $1.38$ & $2.62$ & $4.37$ & $1.37$ & $3.11$\tabularnewline
\hline 
\end{tabular} 
\end{table}

The estimates, standard deviations, and $t$-statistics of the estimates
for the same ML as in Section \ref{sec:Simulation-results} and for
the three moment condition $Std$), $Te$, and $Me$ are reported
in Table \ref{tab:401(k)-estimates}. The moment conditions $Mev$
and $Tev$ are left out due to the lack of Neyman orthogonality and
thus correct standard errors in the case of discrete treatments (\ref{sec:Simulation-results}).
We also report the results for the standard moment condition $Std$
with removed outliers ($StdOut$), which was constructed based on
the same residuals as the symmetry test (i.e., trimmed moment condition
and RFSqr learner): the residuals were then used to find their median
absolute deviation (MAD) and observations with residuals larger than
three times the MAD were removed from the estimation. 

Despite the differing configurations of the learners used compared
to what was used by \citet{Ahrensetal2024} and \citet{CHERNOZHUKOVETAL2018},
the reported estimates for the standard moment condition ($Std$)
are close to their estimates: for each learner, the differences between
the estimates are smaller than one third of the standard deviation.
The only machine learner that is far removed from the other estimates
is ELTS, which consistently has lower estimates for all of the moment
conditions. It could be due to its combination or model selection
and robustness, which might in fitting too simple regression function
to a smaller subset of data. 

All other moment conditions -- \emph{StdOut, Te, Me} -- result in
estimates that are similar in magnitude to each other but substantially
smaller than the initial set of results for moment condition \emph{Std}.
This confirms there are influential observations with large values
of residuals that create the difference between the \emph{Std} and
\emph{StdOut} results. Given the standard errors, the estimates obtained
using the robust moment conditions \emph{Me} and \emph{Te} align with
the estimates for moment conditions for \emph{StdOut} for all ML methods.
It can be argued that the estimates without outliers should be closer
to the true value. Recalling the detailed analysis of this data set
by \citet{benjamin2003does} reveals that the robust estimates \emph{Me}
and \emph{Te} are close to \citet[Table 4]{benjamin2003does}'s estimates
of the mean effect for many individuals and households: those with
the total wealth below \$100000, those with income below \$30000,
or most subgroups split by age. Hence, while there are groups of population
with larger effects of the 401(k) eligibility, the majority effect
aligns with those provided by the robust estimates. This does not
mean that the information on individuals with very high values of
net wealth is necessarily wrong (e.g., 0.001\% and 0.0025\% of individuals
with net financial assets above \$1000000 and \$500000, respectively),
but that it is infrequent to observe so wealthy individuals and depending
on who ends up in the sample and who does not can substantially affect
the estimates and make them unreliable. In other words, observing
the most wealthy individuals having 1 million or 2 million dollars
in net financial assets can substantially affect the two corresponding
estimates and/or increase their standard errors; the proposed methods
limit this influence on the estimates.

\section{Conclusion}

In the context of the double machine learning and partial linear models,
we propose alternative moment conditions that limit the impact of
influential observations on the estimates. This is formally verified
by deriving the breakdown points of the proposed estimators. Moreover,
the moment conditions and the functions defining them are allowed
to depend on auxiliary finite-dimensional or functional estimates.
Our asymptotic analysis confirms that, under some regularity conditions,
the asymptotic distribution of the infeasible estimator and feasible
estimator based on initial consistent estimates are first-order equivalent.
Both the robust and asymptotic results are supported by the simulation
experiments.

\emph{}

\newpage

\appendix

\section{Adaptive choice of trimming}\label{sec:Adaptive-choice-h}

Consider initial estimators $\hat{\theta}_{ini}$ and $\hat{\tau}_{ini}$
along with the corresponding regression residuals $\hat{e}_{i}=e_{i}(\hat{\theta}_{ini},\hat{\tau}_{ini})$
and $\hat{ev}_{i}=ev_{i}(\hat{\theta}_{ini},\hat{\tau}_{ini})$, where
$e_{i}(\theta,\tau)=y_{i}-l_{i}(x)-\theta^{\top}(d_{i}-r(x_{i}))$,
$v_{i}(\tau)=z_{i}-m(x_{i})$, and $ev_{i}(\theta,\tau)=e_{i}(\theta,\tau)v_{i}(\tau)$. 

The most robust choice $\lambda_{ini}$ of trimming is $([(N-1)/2]+[(q+1)/2]+1)/N$
\citep{Cizek:2013} corresponding to $\lambda_{ini}\to1/2$. As trimming
many observations generally leads to less precise estimation, \citet{Gervini2002}
and \citet{Cizek:2013} employ a data-dependent trimming that does
not affect the robust properties such as breakdown point, but substantially
improves the precision of estimates. This is achieved by finding the
largest value of $\lambda$ such that the estimator does not break
down for given data. To find it, we compare two distributions: (i)
the distribution $F^{+}_{0}$ of the absolute value of errors that
results in the efficient estimation by the estimator with no trimming
(e.g., the least-squares estimator in the case of exogenous treatment)
and (ii) the empirical distribution function $\hat{F}^{+}$ of the
standardized absolute residuals $|\hat{e}_{i}|/\hat{\sigma}_{R}$
or $|\hat{ev}_{ik}|/\hat{\sigma}_{Rk}$ for some robust estimator
of standard deviation such as the median absolute deviation $\hat{\sigma}^{2}_{R}=\text{mad}(|\hat{e}_{i}|)$
or $\hat{\sigma}^{2}_{Rk}=\text{mad}(|\hat{ev}_{ik}|)$, $k=1,\ldots,q$.
Based on this comparison, the maximum discrepancy $\mathfrak{\hat{d}}$
between the two distributions $\hat{F}^{+}_{0}$ and $F^{+}$ in their
tails can be then measured by 
\[
\hat{\mathfrak{d}}_{N}=\sup_{v\geq\eta}\left\{ \left[F^{+}_{0}(v)-\hat{F}^{+}(v)\right]\cdot I\left(F^{+}_{0}(v)-\hat{F}^{+}(v)\geq0\right)\right\} ,
\]
where $\eta$ is a large quantile of $F^{+}_{0}$, for example, $\eta=\Phi^{-1}(0.99)$
for Gaussian errors with $F_{0}\equiv\Phi\equiv N(0,1)$ \citep[see][]{Gervini2002}.
It is also possible to define the cut-off point $\hat{v}$ corresponding
to the discrepancy $\hat{\mathfrak{d}}$ as the $(1-\hat{\mathfrak{d}})$th
quantile of the distribution $\hat{F}^{+}$: $\hat{v}=\min\left\{ v\mid F^{+}(v)\geq1-\mathfrak{d}_{0}\right\} $,
and in turn, the data-dependent total fraction of observations included
in estimation for $k=1,\ldots,q$ by
\begin{equation}
\hat{\lambda}_{e}=\frac{1}{N}\sum^{N}_{i=1}I\left(\left|\hat{e}_{i}\right|<\hat{v}\hat{\sigma}_{R}\right)\text{ and }\hat{\lambda}_{ev,k}=\frac{1}{N}\sum^{N}_{i=1}I\left(\left|\hat{ev}_{ik}\right|<\hat{v}\hat{\sigma}_{Rk}\right).\label{eq:adaptive-h-1}
\end{equation}
It can be shown that the estimator relying on this data adaptive trimming
has its robust properties corresponding to $\lambda_{ini}$, while
its asymptotic behaviour depends only on the limit $\hat{\lambda}\stackrel{p}{\to}\lambda$
for $N\to\infty$ \citep{Cizek:2013}.

\section{Additional simulation results}\label{sec:Appendix-simulation}

\begin{table}
\begin{centering}
\caption{The bias of all DML2 estimators of $\theta_{0}$ for $DGP1$ with
sample size $250$.}
\label{Table 2-250}
\par\end{centering}
\centering{}%
\begin{tabular}{ll|rrrrrrrr}
\hline 
 &  & \multicolumn{8}{c}{$10\%$ Contamination, $l=10$}\tabularnewline
\cline{4-10}
MC & ML & $Clean$ & $X$ & $D$ & $Y$ & $XD$ & $XY$ & $DY$ & $XDY$\tabularnewline
\hline 
\foreignlanguage{american}{Std} & \foreignlanguage{american}{RFSqr} & \foreignlanguage{american}{0.016} & \foreignlanguage{american}{0.012} & \foreignlanguage{american}{-0.870} & \foreignlanguage{american}{-0.119} & \foreignlanguage{american}{-0.082} & \foreignlanguage{american}{-0.079} & \foreignlanguage{american}{-1.852} & \foreignlanguage{american}{-0.053}\tabularnewline
 & \foreignlanguage{american}{RFAbs} & \foreignlanguage{american}{0.026} & \foreignlanguage{american}{0.015} & \foreignlanguage{american}{-0.852} & \foreignlanguage{american}{-0.073} & \foreignlanguage{american}{-0.059} & \foreignlanguage{american}{-0.076} & \foreignlanguage{american}{-1.837} & \foreignlanguage{american}{-0.060}\tabularnewline
 & \foreignlanguage{american}{Lasso} & \foreignlanguage{american}{0.012} & \foreignlanguage{american}{0.027} & \foreignlanguage{american}{-0.878} & \foreignlanguage{american}{-0.035} & \foreignlanguage{american}{-0.388} & \foreignlanguage{american}{-0.078} & \foreignlanguage{american}{-1.814} & \foreignlanguage{american}{-0.363}\tabularnewline
 & \foreignlanguage{american}{SLTS} & \foreignlanguage{american}{0.028} & \foreignlanguage{american}{0.019} & \foreignlanguage{american}{-0.810} & \foreignlanguage{american}{-0.095} & \foreignlanguage{american}{-0.860} & \foreignlanguage{american}{-0.140} & \foreignlanguage{american}{-1.783} & \foreignlanguage{american}{-1.783}\tabularnewline
 & \foreignlanguage{american}{LS} & \foreignlanguage{american}{-0.004} & \foreignlanguage{american}{0.028} & \foreignlanguage{american}{-0.905} & \foreignlanguage{american}{-0.118} & \foreignlanguage{american}{-0.315} & \foreignlanguage{american}{-0.066} & \foreignlanguage{american}{-1.926} & \foreignlanguage{american}{-0.300}\tabularnewline
\hline 
\end{tabular}
\end{table}

\begin{table}
\caption{The RMSE of all DML2 estimators of $\theta_{0}$ for $DGP1$ with
sample size $250$.}
\label{Table 3-250}
\begin{centering}
\begin{tabular}{ll|rrrrrrrr}
\hline 
 &  & \multicolumn{8}{c}{$10\%$ Contamination, $l=10$}\tabularnewline
\cline{1-2}\cline{4-10}
MC & ML & $Clean$ & $X$ & $D$ & $Y$ & $XD$ & $XY$ & $DY$ & $XDY$\tabularnewline
\hline 
\foreignlanguage{american}{Std} & \foreignlanguage{american}{RFSqr} & \foreignlanguage{american}{0.070} & \foreignlanguage{american}{0.080} & \foreignlanguage{american}{0.871} & \foreignlanguage{american}{0.191} & \foreignlanguage{american}{0.114} & \foreignlanguage{american}{0.114} & \foreignlanguage{american}{1.853} & \foreignlanguage{american}{0.094}\tabularnewline
 & \foreignlanguage{american}{RFAbs} & \foreignlanguage{american}{0.080} & \foreignlanguage{american}{0.075} & \foreignlanguage{american}{0.853} & \foreignlanguage{american}{0.176} & \foreignlanguage{american}{0.100} & \foreignlanguage{american}{0.119} & \foreignlanguage{american}{1.838} & \foreignlanguage{american}{0.099}\tabularnewline
 & \foreignlanguage{american}{Lasso} & \foreignlanguage{american}{0.073} & \foreignlanguage{american}{0.073} & \foreignlanguage{american}{0.878} & \foreignlanguage{american}{0.184} & \foreignlanguage{american}{0.403} & \foreignlanguage{american}{0.121} & \foreignlanguage{american}{1.815} & \foreignlanguage{american}{0.381}\tabularnewline
 & \foreignlanguage{american}{SLTS} & \foreignlanguage{american}{0.070} & \foreignlanguage{american}{0.068} & \foreignlanguage{american}{0.812} & \foreignlanguage{american}{0.155} & \foreignlanguage{american}{0.861} & \foreignlanguage{american}{0.221} & \foreignlanguage{american}{1.784} & \foreignlanguage{american}{1.784}\tabularnewline
 & \foreignlanguage{american}{LS} & \foreignlanguage{american}{0.122} & \foreignlanguage{american}{0.143} & \foreignlanguage{american}{0.907} & \foreignlanguage{american}{0.366} & \foreignlanguage{american}{0.348} & \foreignlanguage{american}{0.171} & \foreignlanguage{american}{1.928} & \foreignlanguage{american}{0.346}\tabularnewline
\hline 
\end{tabular}
\par\end{centering}
.
\end{table}

\begin{table}
\begin{centering}
\caption{The bias of all DML2 estimators of $\theta_{0}$ for $DGP1$ with
sample size $1000$.}
\label{Table 2-1000}
\par\end{centering}
\centering{}%
\begin{tabular}{ll|rrrrrrrr}
\hline 
 &  & \multicolumn{8}{c}{$10\%$ Contamination, $l=10$}\tabularnewline
\cline{4-10}
MC & ML & $Clean$ & $X$ & $D$ & $Y$ & $XD$ & $XY$ & $DY$ & $XDY$\tabularnewline
\hline 
\foreignlanguage{american}{Std} & \foreignlanguage{american}{RFSqr} & \foreignlanguage{american}{0.027} & \foreignlanguage{american}{0.028} & \foreignlanguage{american}{-0.883} & \foreignlanguage{american}{-0.088} & \foreignlanguage{american}{-0.062} & \foreignlanguage{american}{-0.074} & \foreignlanguage{american}{-1.874} & \foreignlanguage{american}{-0.059}\tabularnewline
 & \foreignlanguage{american}{RFAbs} & \foreignlanguage{american}{0.025} & \foreignlanguage{american}{0.028} & \foreignlanguage{american}{-0.870} & \foreignlanguage{american}{-0.058} & \foreignlanguage{american}{-0.058} & \foreignlanguage{american}{-0.068} & \foreignlanguage{american}{-1.872} & \foreignlanguage{american}{-0.056}\tabularnewline
 & \foreignlanguage{american}{Lasso} & \foreignlanguage{american}{0.005} & \foreignlanguage{american}{0.019} & \foreignlanguage{american}{-0.890} & \foreignlanguage{american}{-0.073} & \foreignlanguage{american}{-0.369} & \foreignlanguage{american}{-0.085} & \foreignlanguage{american}{-1.890} & \foreignlanguage{american}{-0.354}\tabularnewline
 & \foreignlanguage{american}{SLTS} & \foreignlanguage{american}{0.009} & \foreignlanguage{american}{0.007} & \foreignlanguage{american}{-0.784} & \foreignlanguage{american}{-0.074} & \foreignlanguage{american}{-0.839} & \foreignlanguage{american}{-0.106} & \foreignlanguage{american}{-1.722} & \foreignlanguage{american}{-1.722}\tabularnewline
 & \foreignlanguage{american}{LS} & \foreignlanguage{american}{0.003} & \foreignlanguage{american}{0.017} & \foreignlanguage{american}{-0.896} & \foreignlanguage{american}{-0.111} & \foreignlanguage{american}{-0.378} & \foreignlanguage{american}{-0.090} & \foreignlanguage{american}{-1.926} & \foreignlanguage{american}{-0.356}\tabularnewline
\hline 
\end{tabular}
\end{table}

\begin{table}
\caption{The RMSE of all DML2 estimators of $\theta_{0}$ for $DGP1$ with
sample size $1000$.}
\label{Table 3-1000}
\begin{centering}
\begin{tabular}{ll|rrrrrrrr}
\hline 
 &  & \multicolumn{8}{c}{$10\%$ Contamination, $l=10$}\tabularnewline
\cline{1-2}\cline{4-10}
MC & ML & $Clean$ & $X$ & $D$ & $Y$ & $XD$ & $XY$ & $DY$ & $XDY$\tabularnewline
\hline 
\foreignlanguage{american}{Std} & \foreignlanguage{american}{RFSqr} & \foreignlanguage{american}{0.043} & \foreignlanguage{american}{0.046} & \foreignlanguage{american}{0.883} & \foreignlanguage{american}{0.118} & \foreignlanguage{american}{0.073} & \foreignlanguage{american}{0.082} & \foreignlanguage{american}{1.874} & \foreignlanguage{american}{0.070}\tabularnewline
 & \foreignlanguage{american}{RFAbs} & \foreignlanguage{american}{0.043} & \foreignlanguage{american}{0.046} & \foreignlanguage{american}{0.871} & \foreignlanguage{american}{0.100} & \foreignlanguage{american}{0.069} & \foreignlanguage{american}{0.079} & \foreignlanguage{american}{1.872} & \foreignlanguage{american}{0.068}\tabularnewline
 & \foreignlanguage{american}{Lasso} & \foreignlanguage{american}{0.032} & \foreignlanguage{american}{0.037} & \foreignlanguage{american}{0.891} & \foreignlanguage{american}{0.117} & \foreignlanguage{american}{0.372} & \foreignlanguage{american}{0.095} & \foreignlanguage{american}{1.891} & \foreignlanguage{american}{0.357}\tabularnewline
 & \foreignlanguage{american}{SLTS} & \foreignlanguage{american}{0.034} & \foreignlanguage{american}{0.036} & \foreignlanguage{american}{0.784} & \foreignlanguage{american}{0.097} & \foreignlanguage{american}{0.839} & \foreignlanguage{american}{0.133} & \foreignlanguage{american}{1.723} & \foreignlanguage{american}{1.722}\tabularnewline
 & \foreignlanguage{american}{LS} & \foreignlanguage{american}{0.034} & \foreignlanguage{american}{0.039} & \foreignlanguage{american}{0.896} & \foreignlanguage{american}{0.155} & \foreignlanguage{american}{0.382} & \foreignlanguage{american}{0.101} & \foreignlanguage{american}{1.927} & \foreignlanguage{american}{0.361}\tabularnewline
\hline 
\end{tabular}
\par\end{centering}
.
\end{table}

\begin{table}
\begin{centering}
\caption{The bias of all DML1 estimators of $\theta_{0}$ for $DGP1$ with
sample size $500$.}
\label{Table 2-dml1}
\par\end{centering}
\centering{}%
\begin{tabular}{ll|rrrrrrrr}
\hline 
 &  & \multicolumn{8}{c}{$10\%$ Contamination, $l=10$}\tabularnewline
\cline{4-10}
MC & ML & $Clean$ & $X$ & $D$ & $Y$ & $XD$ & $XY$ & $DY$ & $XDY$\tabularnewline
\hline 
\foreignlanguage{american}{Std} & \foreignlanguage{american}{RFSqr} & \foreignlanguage{american}{0.029} & \foreignlanguage{american}{0.026} & \foreignlanguage{american}{-0.871} & \foreignlanguage{american}{-0.104} & \foreignlanguage{american}{-0.064} & \foreignlanguage{american}{-0.071} & \foreignlanguage{american}{-1.852} & \foreignlanguage{american}{-0.056}\tabularnewline
 & \foreignlanguage{american}{RFAbs} & \foreignlanguage{american}{0.023} & \foreignlanguage{american}{0.023} & \foreignlanguage{american}{-0.852} & \foreignlanguage{american}{-0.063} & \foreignlanguage{american}{-0.065} & \foreignlanguage{american}{-0.075} & \foreignlanguage{american}{-1.835} & \foreignlanguage{american}{-0.058}\tabularnewline
 & \foreignlanguage{american}{Lasso} & \foreignlanguage{american}{0.003} & \foreignlanguage{american}{0.019} & \foreignlanguage{american}{-0.881} & \foreignlanguage{american}{-0.061} & \foreignlanguage{american}{-0.368} & \foreignlanguage{american}{-0.083} & \foreignlanguage{american}{-1.851} & \foreignlanguage{american}{-0.346}\tabularnewline
 & \foreignlanguage{american}{SLTS} & \foreignlanguage{american}{0.008} & \foreignlanguage{american}{0.008} & \foreignlanguage{american}{-0.773} & \foreignlanguage{american}{-0.081} & \foreignlanguage{american}{-0.831} & \foreignlanguage{american}{-0.125} & \foreignlanguage{american}{-1.707} & \foreignlanguage{american}{-1.709}\tabularnewline
 & \foreignlanguage{american}{LS} & \foreignlanguage{american}{0.003} & \foreignlanguage{american}{0.010} & \foreignlanguage{american}{-0.897} & \foreignlanguage{american}{-0.100} & \foreignlanguage{american}{-0.365} & \foreignlanguage{american}{-0.093} & \foreignlanguage{american}{-1.926} & \foreignlanguage{american}{-0.363}\tabularnewline
\hline 
\end{tabular}
\end{table}

\begin{table}
\caption{The RMSE of all DML1 estimators of $\theta_{0}$ for $DGP1$ with
sample size $500$.}
\label{Table 3-dml1}
\begin{centering}
\begin{tabular}{ll|rrrrrrrr}
\hline 
 &  & \multicolumn{8}{c}{$10\%$ Contamination, $l=10$}\tabularnewline
\cline{1-2}\cline{4-10}
MC & ML & $Clean$ & $X$ & $D$ & $Y$ & $XD$ & $XY$ & $DY$ & $XDY$\tabularnewline
\hline 
\foreignlanguage{american}{Std} & \foreignlanguage{american}{RFSqr} & \foreignlanguage{american}{0.059} & \foreignlanguage{american}{0.060} & \foreignlanguage{american}{0.871} & \foreignlanguage{american}{0.160} & \foreignlanguage{american}{0.084} & \foreignlanguage{american}{0.090} & \foreignlanguage{american}{1.853} & \foreignlanguage{american}{0.078}\tabularnewline
 & \foreignlanguage{american}{RFAbs} & \foreignlanguage{american}{0.057} & \foreignlanguage{american}{0.056} & \foreignlanguage{american}{0.852} & \foreignlanguage{american}{0.131} & \foreignlanguage{american}{0.083} & \foreignlanguage{american}{0.093} & \foreignlanguage{american}{1.835} & \foreignlanguage{american}{0.080}\tabularnewline
 & \foreignlanguage{american}{Lasso} & \foreignlanguage{american}{0.049} & \foreignlanguage{american}{0.051} & \foreignlanguage{american}{0.882} & \foreignlanguage{american}{0.154} & \foreignlanguage{american}{0.374} & \foreignlanguage{american}{0.105} & \foreignlanguage{american}{1.851} & \foreignlanguage{american}{0.354}\tabularnewline
 & \foreignlanguage{american}{SLTS} & \foreignlanguage{american}{0.048} & \foreignlanguage{american}{0.049} & \foreignlanguage{american}{0.774} & \foreignlanguage{american}{0.121} & \foreignlanguage{american}{0.831} & \foreignlanguage{american}{0.166} & \foreignlanguage{american}{1.707} & \foreignlanguage{american}{1.710}\tabularnewline
 & \foreignlanguage{american}{LS} & \foreignlanguage{american}{0.067} & \foreignlanguage{american}{0.064} & \foreignlanguage{american}{0.897} & \foreignlanguage{american}{0.211} & \foreignlanguage{american}{0.376} & \foreignlanguage{american}{0.119} & \foreignlanguage{american}{1.927} & \foreignlanguage{american}{0.376}\tabularnewline
\hline 
\end{tabular}
\par\end{centering}
.
\end{table}

\begin{table}
\begin{centering}
\caption{The bias of all DML2 estimators of $\theta_{0}$ for $DGP1$ with
sample size $500$.}
\label{Table 2-close3}
\par\end{centering}
\centering{}%
\begin{tabular}{ll|rrrrrrrr}
\hline 
 &  & \multicolumn{8}{c}{$10\%$ Contamination, $l=3$}\tabularnewline
\cline{4-10}
MC & ML & $Clean$ & $X$ & $D$ & $Y$ & $XD$ & $XY$ & $DY$ & $XDY$\tabularnewline
\hline 
\foreignlanguage{american}{Std} & \foreignlanguage{american}{RFSqr} & \foreignlanguage{american}{0.030} & \foreignlanguage{american}{0.030} & \foreignlanguage{american}{-0.343} & \foreignlanguage{american}{-0.110} & \foreignlanguage{american}{-0.291} & \foreignlanguage{american}{-0.070} & \foreignlanguage{american}{-1.463} & \foreignlanguage{american}{-0.343}\tabularnewline
 & \foreignlanguage{american}{RFAbs} & \foreignlanguage{american}{0.021} & \foreignlanguage{american}{0.027} & \foreignlanguage{american}{-0.341} & \foreignlanguage{american}{-0.064} & \foreignlanguage{american}{-0.293} & \foreignlanguage{american}{-0.084} & \foreignlanguage{american}{-1.467} & \foreignlanguage{american}{-0.310}\tabularnewline
 & \foreignlanguage{american}{Lasso} & \foreignlanguage{american}{0.001} & \foreignlanguage{american}{0.018} & \foreignlanguage{american}{-0.419} & \foreignlanguage{american}{-0.055} & \foreignlanguage{american}{-0.410} & \foreignlanguage{american}{-0.077} & \foreignlanguage{american}{-1.633} & \foreignlanguage{american}{-0.569}\tabularnewline
 & \foreignlanguage{american}{SLTS} & \foreignlanguage{american}{0.003} & \foreignlanguage{american}{0.011} & \foreignlanguage{american}{-0.199} & \foreignlanguage{american}{-0.077} & \foreignlanguage{american}{-0.374} & \foreignlanguage{american}{-0.122} & \foreignlanguage{american}{-1.017} & \foreignlanguage{american}{-1.009}\tabularnewline
 & \foreignlanguage{american}{LS} & \foreignlanguage{american}{0.003} & \foreignlanguage{american}{0.007} & \foreignlanguage{american}{-0.431} & \foreignlanguage{american}{-0.108} & \foreignlanguage{american}{-0.412} & \foreignlanguage{american}{-0.096} & \foreignlanguage{american}{-1.748} & \foreignlanguage{american}{-0.568}\tabularnewline
\hline 
\end{tabular}
\end{table}

\begin{table}
\caption{The RMSE of all DML2 estimators of $\theta_{0}$ for $DGP1$ with
sample size $500$.}
\label{Table 3-close3}
\begin{centering}
\begin{tabular}{ll|rrrrrrrr}
\hline 
 &  & \multicolumn{8}{c}{$10\%$ Contamination, $l=3$}\tabularnewline
\cline{1-2}\cline{4-10}
MC & ML & $Clean$ & $X$ & $D$ & $Y$ & $XD$ & $XY$ & $DY$ & $XDY$\tabularnewline
\hline 
\foreignlanguage{american}{Std} & \foreignlanguage{american}{RFSqr} & \foreignlanguage{american}{0.059} & \foreignlanguage{american}{0.059} & \foreignlanguage{american}{0.348} & \foreignlanguage{american}{0.160} & \foreignlanguage{american}{0.299} & \foreignlanguage{american}{0.106} & \foreignlanguage{american}{1.469} & \foreignlanguage{american}{0.357}\tabularnewline
 & \foreignlanguage{american}{RFAbs} & \foreignlanguage{american}{0.054} & \foreignlanguage{american}{0.058} & \foreignlanguage{american}{0.345} & \foreignlanguage{american}{0.126} & \foreignlanguage{american}{0.300} & \foreignlanguage{american}{0.112} & \foreignlanguage{american}{1.472} & \foreignlanguage{american}{0.328}\tabularnewline
 & \foreignlanguage{american}{Lasso} & \foreignlanguage{american}{0.050} & \foreignlanguage{american}{0.051} & \foreignlanguage{american}{0.423} & \foreignlanguage{american}{0.147} & \foreignlanguage{american}{0.413} & \foreignlanguage{american}{0.129} & \foreignlanguage{american}{1.638} & \foreignlanguage{american}{0.578}\tabularnewline
 & \foreignlanguage{american}{SLTS} & \foreignlanguage{american}{0.046} & \foreignlanguage{american}{0.049} & \foreignlanguage{american}{0.205} & \foreignlanguage{american}{0.116} & \foreignlanguage{american}{0.378} & \foreignlanguage{american}{0.164} & \foreignlanguage{american}{1.021} & \foreignlanguage{american}{1.014}\tabularnewline
 & \foreignlanguage{american}{LS} & \foreignlanguage{american}{0.069} & \foreignlanguage{american}{0.065} & \foreignlanguage{american}{0.437} & \foreignlanguage{american}{0.218} & \foreignlanguage{american}{0.419} & \foreignlanguage{american}{0.153} & \foreignlanguage{american}{1.757} & \foreignlanguage{american}{0.587}\tabularnewline
\hline 
\end{tabular}
\par\end{centering}
.
\end{table}

\clearpage

\section{Proofs of breakdown results}\label{sec:Proofs-of-breakdown}

\emph{Proof of Theorem \ref{thm:breakdown-ml}:} Consider a general
case with $\epsilon<1/2$, denote $C(x)=\epsilon^{*}(\mathcal{T}|x_{i}=x)(1-\epsilon)/(\epsilon-\epsilon\epsilon^{*}(\mathcal{T}|x_{i}=x))$,
and set the contamination density $g_{\xi}(x)=g_{x}(x)\cdot C(x)\cdot I(x\in A_{\epsilon})$
for some set $A_{\epsilon}\subset X$ such that $\int_{A_{\epsilon}}g_{\xi}(x)=1$.
Then (\ref{eq:local-break}) holds for all $x\in A_{\epsilon}$ since
it holds at $x\in A_{\epsilon}$ that  
\begin{align*}
\epsilon^{*}(\mathcal{T}|x_{i}=x) & \le\frac{\epsilon g_{x}(x)C(x)}{(1-\epsilon)g_{x}(x)+\epsilon g_{x}(x)C(x)}\\
 & =\frac{\epsilon\epsilon^{*}(\mathcal{T}|x_{i}=x)(1-\epsilon)}{(1-\epsilon)(\epsilon-\epsilon\epsilon^{*}(\mathcal{T}|x_{i}=x))+\epsilon\epsilon^{*}(\mathcal{T}|x_{i}=x)(1-\epsilon)}\\
 & =\frac{\epsilon\epsilon^{*}(\mathcal{T}|x_{i}=x)(1-\epsilon)}{(1-\epsilon)\epsilon}=\epsilon^{*}(\mathcal{T}|x_{i}=x).
\end{align*}
Hence, $\varphi^{*}(\mathcal{T},\epsilon)=P(x\in A_{\epsilon})$.
To find the minimum amount of contamination to achieve the inequality
above and maximize $\varphi^{*}(\mathcal{T},\epsilon)=P(x\in A_{\epsilon})$,
the set $A_{\varepsilon}$ satisfying $\int_{A_{\epsilon}}g_{x}(x)C(x)dx=\min\{1,\int_{X}g_{x}(x)\cdot C(x)\}$
has to be chosen such that $\sup_{x\in A_{\epsilon}}\epsilon^{*}(\mathcal{T}|x_{i}=x)\le\inf_{x\in X\backslash A_{\epsilon}}\epsilon^{*}(\mathcal{T}|x_{i}=x)$
since the estimator ${\cal T}$ can break down under the lowest levels
of contamination at the points with the lowest conditional breakdown
point $\epsilon^{*}(\mathcal{T}|x_{i}=x)$. $\Box$

\emph{Proof of Theorem \ref{thm:breakdown-theorem}:} We will now
focus on verifying the claims (4) and (5) using the fact that the
function $f$ is a bounded function of regression residuals and of
all its arguments, respectively. The claims (2) and (3) can be established
analogously using the same property corresponding to $\lambda=1/2$
while the result (1) is a direct consequence of (4) or (5) with $\lambda=1$.
We focus on the moment conditions (\ref{eq:plm-pomc-f}) since the
moment conditions (\ref{eq:plm-mc-f}) can be handled analogously.

Let us first make the following observation. For an estimator ${\cal T}$,
consider a specific sample split $\mathbb{W}_{k}$ and $\mathbb{W}^{C}_{k}$
with the fraction $\epsilon$ of contaminated observations split to
$\epsilon_{k}$ and $\epsilon^{C}_{k}=\epsilon-\epsilon_{k}$, respectively,
for $k=1,\ldots,K$. Then the fraction of observations contaminated
in $\mathbb{W}_{k}$ equals $\epsilon_{k}$ and the fraction of generated
regressors that are contaminated equals $\varphi^{*}(\mathcal{T},\epsilon^{C}_{k})$.
Hence, the total fraction of contaminated observations used for estimation
in single partition $\mathbb{W}_{k}$ can be bounded by $\epsilon_{k}+\varphi^{*}(\mathcal{T},\epsilon^{C}_{k})\le K\max\{\epsilon,\varphi^{*}(\mathcal{T},\epsilon)\}$
for all $k=1,\ldots,K$. This contamination fraction will be relevant
for the DML1 procedure, whereas $\sum^{K}_{k=1}(\epsilon_{k}+\varphi^{*}(\mathcal{T},\epsilon^{C}_{k}))\le\sum^{K}_{k=1}\epsilon_{k}+\varphi^{*}(\mathcal{T},\sum^{K}_{k=1}\epsilon_{k}))=\max\{\epsilon,\varphi^{*}(\mathcal{T},\epsilon)\}$
will apply to the DML2 procedure given that $\sum^{K}_{k=1}\epsilon_{k}=\epsilon$
and the derivative of $\varphi^{*}(\mathcal{T}_{ML},\epsilon)$ is
larger than 1 for $\varphi^{*}(\mathcal{T}_{ML},\epsilon)<1$. Based
on this, we first analyse estimators in cases (5) and (4) for a given
data set or data partition. Later, we will combine these results to
obtained the results for the DML1 and DML2 sample-splitting estimators. 

\emph{Case (5):} Without loss of generality, let us consider $k=1$
representing an individual equation in (\ref{eq:trimev}). Then individual
contributions to the moment condition $mc_{i}(\theta)=(y_{i}-l_{0}(x_{i})-\theta^{\top}_{0}(d_{i}-r_{0}(x_{i}))(z_{i}-m_{0}(x_{i}))$,
and the objective function minimized to define ${\cal T}$ is 
\begin{equation}
\sum^{N}_{i=1}mc^{2}_{i}(\theta)\cdot I(mc^{2}_{i}(\theta)\le mc^{2}_{[\lambda N]}(\theta)),\label{eq:iv-objfunc}
\end{equation}
where $mc^{2}_{[\lambda n]}(\theta)$ represents the $[\lambda n]$th
order statistics of $\{mc^{2}_{i}(\theta)\}^{N}_{i=1}$. Let $S_{N}(\theta,\lambda)$
and $\tilde{S}_{N}(\theta,\lambda)$ denote the objective functions
(\ref{eq:iv-objfunc}) for the original and contaminated data. Given
the point-mass distribution $G_{\xi}$, the model linearity in $\theta$
implies that the breakdown of an estimator in the sense of definition
(\ref{eq:bp.def}) occurs only for $\|\xi\|\to\infty$ and for any
$\theta$ only if there is an outlier DGP such that $S_{N}(\theta,\lambda)=+\infty$
for $\|\xi\|\to\infty$ if all outliers are not trimmed. 

Now, let us consider a given trimming constant $\lambda\in(1/2,1]$
and the corresponding $\epsilon_{\lambda}$ satisfying $\max\{\epsilon_{\lambda},\varphi^{*}(\mathcal{T},\epsilon_{\lambda})\}=1-\lambda$,
the bound derived above for the individual split as well as the complete
data set. At any given sample size $N$, suppose now there are $\lfloor N\epsilon_{\lambda}-2\rfloor$
observations that contain contaminated values of the dependent, explanatory,
or instrumental variables, where the contamination is characterized
by the distribution function $G_{\xi}$ and $\xi$. Based on this
contamination, we will show that the estimator defined by (\ref{eq:iv-objfunc})
does not break down and thus establish the lower bound for the asymptotic
breakdown point; the upper bound can be derived analogously by taking
instead $\lceil N\epsilon_{\lambda}+1\rceil$ contaminated observations
and showing that the estimator (\ref{eq:iv-objfunc}) does break down. 

As established earlier, the fraction $\epsilon_{\lambda}$ of observations
being contaminated can result in the fraction $\varphi^{*}(\mathcal{T},\epsilon_{\lambda})$
of contaminated or arbitrarily biased generated predictions of $\hat{l}(x_{i}),\hat{r}(x_{i}),\hat{m}(x_{i})$,
and subsequently, the fraction of data $y_{i}-\hat{l}(x_{i}),d_{i}-\hat{r}(x_{i}),z_{i}-\hat{m}(x_{i})$
used in construction of $mc_{i}(\theta)$ and estimation of $\theta$
that is contaminated can reach $\max\{\epsilon_{\lambda},\varphi^{*}(\mathcal{T},\epsilon_{\lambda})\}.$
Hence, the number of contaminated observations is bounded by $\lfloor N\max\{\epsilon_{\lambda},\varphi^{*}(\mathcal{T},\epsilon_{\lambda})\}-1\rfloor=\lfloor N(1-\lambda)-1\rfloor$,
which is the maximum number of observations with the centred dependent,
explanatory, or instrumental variable values diverging to $\infty$
in the absolute value as $\|\xi\|\to\infty$, while the other observations
are not affected by outliers. There are thus at most $\lfloor N(1-\lambda)\rfloor-1<[\lambda N]$
moment contribution functions $mc_{i}(\theta)$ that can have values
diverging to $\infty$ as $\|\xi\|\to\infty$. Consequently, any observations
with diverging values of covariates are trimmed in (\ref{eq:iv-objfunc})
for the chosen value of $\lambda$.

On the other hand, the fractions of generated observations $y_{i}-\hat{l}(x_{i}),d_{i}-\hat{r}(x_{i}),z_{i}-\hat{m}(x_{i})$
that are not eliminated based on the values of their covariates are
asymptotically equal to $\lambda$. Since these observations contain
$\left\lfloor N(1-\lambda)\right\rfloor -1$ contaminated observations,
there are at least $N-\left\lfloor N(1-\lambda)\right\rfloor +1\ge[\lambda N]$
moment contribution functions $mc_{i}(\theta)$ that are unaffected
by the contamination and are thus bounded in probability. Hence, $S_{N}(\theta,\lambda)$
is unaffected by generated observations contaminated or affected by
$\xi$-values, its values and minimum are random, and the estimator
thus does not break down. The breakdown point is thus larger than
$\epsilon_{\lambda}-2/N$ for any sample size, which implies the asymptotic
breakdown point is at least $\epsilon_{\lambda}$. 

\emph{Case (4):} Without loss of generality, let us consider $k=1$
representing an individual equation in (\ref{eq:trimev}). Then individual
contributions to the moment condition $e_{i}(\theta)=y_{i}-l_{0}(x_{i})-\theta^{\top}_{0}(d_{i}-r_{0}(x_{i}))$
and $mc_{i}(\theta)=(y_{i}-l_{0}(x_{i})-\theta^{\top}_{0}(d_{i}-r_{0}(x_{i}))(z_{i}-m_{0}(x_{i}))$,
and the objective function minimized to define ${\cal T}$ is 
\begin{equation}
\sum^{N}_{i=1}mc^{2}_{i}(\theta)\cdot I(e^{2}_{i}(\theta)\le e^{2}_{[\lambda N]}(\theta)),\label{eq:iv-objfunc-1}
\end{equation}
where $e^{2}_{[\lambda n]}(\theta)$ represents the $[\lambda n]$th
order statistics of $\{e^{2}_{i}(\theta)\}^{N}_{i=1}$. Let $S_{N}(\theta,\lambda)$
and $\tilde{S}_{N}(\theta,\lambda)$ denote the objective functions
for the original and contaminated data. Given the point-mass distribution
$G_{\xi}$, the model linearity in $\theta$ implies that the breakdown
of an estimator in the sense of definition (\ref{eq:bp.def}) occurs
only for $\|\xi\|\to\infty$ and for any $\theta$ only if there is
an outlier DGP such that $S_{N}(\theta,\lambda)=+\infty$ for $\|\xi\|\to\infty$
if all outliers are not trimmed. Although the argument of case (5)
directly applies for example for $z_{i}$ being a dummy variable if
the corresponding estimator $\hat{m}(x_{i})$ is a convex combination
of the responses $z_{i}$, the estimator (\ref{eq:iv-objfunc-1})
can in general breakdown according to definition (\ref{eq:bp.def})
in the presence of a finite number of contamination.

Suppose that a contaminating observation is designed such that the
values of $z_{i}$ diverge for $\|\xi\|\to\infty$ and $d_{i}=r_{0}(x_{i})$,
while the values of contaminated observations $y_{i}$ and $x_{i}$
are chosen such that the contaminated residuals $e_{i}(\theta)=y_{i}-l_{0}(x_{i})-\theta^{\top}_{0}(d_{i}-r_{0}(x_{i}))=y_{i}-l_{0}(x_{i})=G^{-1/2}_{e}(1/2)/2$.
For $N\to\infty$, this implies that the value $y_{i}-\hat{l}(x_{i})-\theta^{\top}_{0}(d_{i}-\hat{r}(x_{i}))$
converges to $y_{i}-l_{0}(x_{i})=G^{-1/2}_{e}(1/2)/2$, which is below
the smallest possible value used for trimming in (\ref{eq:iv-objfunc-1}).
The contaminating observation will therefore not be trimmed from the
objective function for any value of $\theta$ while $mc^{2}_{i}(\theta)=e^{2}_{i}(\theta)\cdot(z_{i}-\hat{m}(x_{i}))$
will diverge as $\hat{m}(x_{i})\to m_{0}(x_{i})$. Hence, $S_{N}(\theta,\lambda)=+\infty$
for $\|\xi\|\to\infty$, the estimator breaks down, and the asymptotic
breakdown point equals $\epsilon^{*}=1/N\to0$ as $N\to\infty$.

\emph{Sample-splitting:} Let us now apply the above conclusions to
derive the results for the DML1 and DML2 procedures. As explained
at the start of the proof, the DML2 estimator $\tilde{\theta}_{mc}$
is applied to the moment condition constructed for the full sample
of $N$ observations with the fraction $\max\{\epsilon,\varphi^{*}(\mathcal{T},\epsilon)\}$
of generated observations being contaminated as a result of initial
$\epsilon$-fraction of contamination. Hence, the estimator $\tilde{\theta}_{mc}$
with $\lambda\in(1/2,1]$ does not break down as long as $\epsilon<\epsilon_{\lambda}$.
In the case of DML1 estimator, the estimation procedure is applied
to every split $\mathbb{W}_{k},k=1,\ldots,K$, and the corresponding
estimator $\check{\theta}_{k}$ with $\lambda\in(1/2,1]$ breaks down
only if the fraction of generated observations being contaminated
in split $\mathbb{W}_{k}$ exceeds $1-\lambda\le K\max\{\epsilon,\varphi^{*}(\mathcal{T},\epsilon)\}$.
Given the number $K$ of splits, the estimator $\tilde{\theta}_{\mu}$
averaging $\check{\theta}_{k}$ will break down if even one of $\check{\theta}_{k}$
breaks down and vice versa, resulting in the asymptotic breakdown
point equal to $\epsilon_{\lambda}/K$. On the other hand, the estimator
$\tilde{\theta}_{m}$ defined by the median of $\check{\theta}_{k}$
will break down if at least half of $\check{\theta}_{k}$ estimators
breaks down, resulting in the asymptotic breakdown point equal to
$\lfloor K/2\rfloor\epsilon_{\lambda}/K$. $\Box$

\section{Proofs of asymptotic results}\label{sec:Proofs-of-asymptotic}

\emph{Proof of Theorem \ref{thm:moment-conditions}:} Given that $|f(\varepsilon,\nu,x)|\le C^{2}\|\varepsilon\nu\|$,
the expectations $E\psi_{f}(w_{i};\theta_{0},\tau_{0})=Ef(y_{i}-d^{\top}_{i}\theta_{0}-g_{0}(x_{i}),z_{i}-m_{0}(x_{i}),x_{i})$
and $E\psi_{f}(w_{i};\theta_{0},\tau_{0})=Ef(y_{i}-l_{0}(x_{i})-\theta^{\top}_{0}(d_{i}-r_{0}(x_{i})),z_{i}-m_{0}(x_{i}),x_{i})$
are bounded uniformly on $\mathscr{T}$. The moment conditions also
hold at $\tau=\tau_{0}$, since conditionally on $x$, 
\begin{align*}
E[\psi_{f}(w_{i};\theta_{0},\tau_{0})|x] & =E[f(y_{i}-d^{\top}_{i}\theta_{0}-g_{0}(x_{i}),z_{i}-m_{0}(x_{i}),x_{i})|x_{i}]\\
 & =E[f(\varepsilon_{i},\nu_{i},x_{i})|x_{i}]=0
\end{align*}
due to the symmetry of the error distributions $\varepsilon_{i}$
and $\nu_{i}$ and $f$ being odd. Similarly, 
\begin{align*}
E[\psi_{f}(w_{i};\theta_{0},\tau_{0})|x] & =E[f(y_{i}-l_{0}(x_{i})-\theta^{\top}_{0}(d_{i}-r_{0}(x_{i})),z_{i}-m_{0}(x_{i}),x_{i})|x_{i}]\\
 & =E[f(\varepsilon_{i},\nu_{i},x_{i})|x_{i}]=0.
\end{align*}
Finally, to verify the Neyman orthogonality property, consider $\tau=\tau_{0}+r(\tau-\tau_{0})\in{\cal T}$
and $\partial_{\tau}E[f(y_{i}-l_{0}(x_{i})-\theta^{\top}_{0}(d_{i}-r_{0}(x_{i})),z_{i}-m_{0}(x_{i}),x_{i})][\tau-\tau_{0}]$
(the other moment condition can be analyzed analogously). This equals
to 
\begin{align*}
 & \partial_{t}E[f(y_{i}-l_{0}(x_{i})-t[l(x_{i})-l_{0}(x_{i})]-\theta^{\top}_{0}[d_{i}-r_{0}(x_{i})-t(r(x_{i})-r_{0}(x_{i}))],\\
 & \qquad z_{i}-m_{0}(x_{i})-t[m(x_{i})-m_{0}(x_{i})],x_{i})]|_{t=0}\\
= & E[f^{'}_{\varepsilon}(y_{i}-l_{0}(x_{i})-\theta^{\top}_{0}[d_{i}-r_{0}(x_{i}),z_{i}-m_{0}(x_{i}),x_{i})\cdot(l(x_{i})-l_{0}(x_{i})+r(x_{i})-r_{0}(x_{i}))]\\
+ & E[f^{'}_{\nu}(y_{i}-l_{0}(x_{i})-\theta^{\top}_{0}[d_{i}-r_{0}(x_{i}),z_{i}-m_{0}(x_{i}),x_{i})\cdot(m(x_{i})-m_{0}(x_{i}))]\\
= & E_{x}\{(l(x_{i})-l_{0}(x_{i})+r(x_{i})-r_{0}(x_{i}))\cdot E[f^{'}_{\varepsilon}(y_{i}-l_{0}(x_{i})-\theta^{\top}_{0}(d_{i}-r_{0}(x_{i})),z_{i}-m_{0}(x_{i}),x_{i})|x_{i}]\}\\
+ & E_{x}\{(m(x_{i})-m_{0}(x_{i}))\cdot E[f^{'}_{\nu}(y_{i}-l_{0}(x_{i})-\theta^{\top}_{0}(d_{i}-r_{0}(x_{i})),z_{i}-m_{0}(x_{i}),x_{i})|x_{i}]\}\\
= & E_{x}\{(l(x_{i})-l_{0}(x_{i})+r(x_{i})-r_{0}(x_{i}))\cdot E[f^{'}_{\varepsilon}(\varepsilon_{i},\nu_{i},x_{i})|x_{i}]\}\\
+ & E_{x}\{(m(x_{i})-m_{0}(x_{i}))\cdot E[f^{'}_{\nu}(\varepsilon_{i},\nu_{i},x_{i})|x_{i}]\}.
\end{align*}
Recall that, under Assumption \ref{assu:symmetry}(a), $f(\varepsilon,\nu,x)=-f(-\varepsilon,\nu,x)$
and $f(\varepsilon,-\nu,x)=-f(\varepsilon,\nu,x)$ at any value of
$x$, and therefore, $f^{'}_{\varepsilon}(-\varepsilon,\nu,x)=f^{'}_{\varepsilon}(\varepsilon,\nu,x)$,
$f^{'}_{\varepsilon}(\varepsilon,-\nu,x)=-f^{'}_{\varepsilon}(\varepsilon,\nu,x)$,
$f^{'}_{\nu}(\varepsilon,\nu,x)=-f^{'}_{\nu}(-\varepsilon,\nu,x)$,
and $f^{'}_{\nu}(\varepsilon,-\nu,x)=f^{'}_{\nu}(\varepsilon,\nu,x)$.
Thus, $E[f^{'}_{\varepsilon}(\varepsilon_{i},\nu_{i},x_{i})|\varepsilon_{i},x_{i}]=0$
and $E[f^{'}_{\nu}(\varepsilon_{i},\nu_{i},x_{i})|\nu_{i},x_{i}]=0$,
that 
\begin{align*}
\partial_{t}E[f(y_{i}-l_{0}(x_{i})-t[l(x_{i})-l_{0}(x_{i})]-\theta^{\top}_{0}[d_{i}-r_{0}(x_{i})-t(r(x_{i})-r_{0}(x_{i}))],\\
z_{i}-m_{0}(x_{i})-t[m(x_{i})-m_{0}(x_{i})],x_{i})]|_{t=0} & =0.
\end{align*}
Finally, if Assumption \ref{assu:symmetry}(b) holds and $f(\varepsilon,v,x)$
is linear in $\nu$, then the same argument holds due to the fact
that $E(\nu_{i}|\varepsilon_{i},x_{i})=0$. $\Box$

\emph{Proof of Theorem \ref{thm:infeasible-cdf}:} The asymptotic
result in Theorem \ref{thm:infeasible-cdf} for a known function $f$
defining the moment condition follows by the central limit theorem
from \citet[Theorem 3.3]{CHERNOZHUKOVETAL2018} once we verify its
assumptions. 

First regarding Assumption 3.3 in \citet{CHERNOZHUKOVETAL2018}, the
parameter $\theta_{0}$ lies inside the parameter space by Assumption
\ref{assu:jacobian-variance}, the differentiability of the population
moment condition follows from Assumptions \ref{assu:monotonicity-continuity}
and \ref{assu:jacobian-variance}, and the identification condition
is imposed in Assumptions \ref{assu:jacobian-variance}. Additionally,
the Neyman-orthogonality property of the scores was verified in Theorem
\ref{thm:moment-conditions}. 

Further, Assumption 3.4 in \citet{CHERNOZHUKOVETAL2018} requires
convergence in probability for the machine learning estimates, which
is imposed by Assumption \ref{assu:nuisance-estimator}. The entropy
bound follows from Assumptions \ref{assu:monotonicity-continuity}
and \ref{assu:jacobian-variance} by the following arguments, which
are made separately (i) for the case of Lipschitz continuous functions
$f$ and (ii) for the piecewise monotonic functions $f$. In case
(i), let us note that functions $f(y_{i}-l(x_{i})-\theta^{\top}(d_{i}-r(x_{i})),z_{i}-m(x_{i}),x_{i})$
are Lipschitz in $\theta$ and have a measurable envelope by Assumptions
\ref{assu:odd-function} and \ref{assu:monotonicity-continuity} with
finite $s/2$ moments by Assumption \ref{assu:finite-moments}. Assumption
3.4(b) with condition \citet[equation (3.12)]{CHERNOZHUKOVETAL2018}
then directly follows from \citet[Theorem 2.7.11 and Theorem 2.7.1]{vaart.wellner:96:weak}.
In case (ii), the first argument of $f(y_{i}-l(x_{i})-\theta^{\top}(d_{i}-r(x_{i})),z_{i}-m(x_{i}),x_{i})$
indexed by $\theta$ forms a finite-dimensional vector space and enters
a monotonic transformation $f$. By \citet[Lemma 2.6.15 and Lemma 2.6.18]{vaart.wellner:96:weak},
the corresponding class of functions is a VC class and \citet[equation (3.12)]{CHERNOZHUKOVETAL2018}
holds by \citet[Theorem 2.6.7]{vaart.wellner:96:weak}. 

Finally, Assumption 3.4(c) in \citet{CHERNOZHUKOVETAL2018} imposes
specific rate conditions. Let us define $\delta_{N}=\max\{a_{N},\sqrt{N}a^{2}_{N}\}^{1/3}$
and $\tau_{N}=N^{-1/4}\sqrt{\delta_{N}}$, so that for any sequence
$a_{N}\ge cN^{-1},c>0$, it holds that $a_{N}=O(N^{-1/4-\rho})$ and
$\delta_{N}\tau_{N}=O(N^{-1/4-\rho})$ for $N\to\infty$.  For these
rates, we will now verify the rate conditions.

Under Assumption \ref{assu:monotonicity-continuity}, functions $f$
can be written as 
\begin{align*}
f(\varepsilon,\nu,x) & =f_{c}(\varepsilon,\nu,x)+\sum^{K_{\varepsilon}}_{k=1}f_{\varepsilon k}(\varepsilon,\nu,x)I(\varepsilon\ge\kappa_{\varepsilon j})+\sum^{J_{\varepsilon}}_{j=1}J_{\varepsilon j}(x)I(\varepsilon\ge\kappa_{\varepsilon j})\\
 & \qquad\qquad\qquad+\sum^{K_{\nu}}_{k=1}f_{\nu k}(\varepsilon,\nu,x)I((\varepsilon,\nu^{\top})^{\top}\ge\kappa_{vj})+\sum^{J_{\nu}}_{j=1}J_{\nu j}(x)I((\varepsilon,\nu^{\top})^{\top}\ge\kappa_{vj}),
\end{align*}
where $f_{c}$ is continuous twice differentiable, $f_{\varepsilon k}$
and $f_{\nu k}$ represent the piecewise differentiable parts of the
function, and $J_{\varepsilon j}$ and $J_{\nu j}$ represent the
discontinuities of the function; $\kappa_{\varepsilon j}$ and $\kappa_{\nu j}$
represent finite real constants and vectors.

First, consider the continuous part of the function first. Since it
is Lipschitz, then for $\theta\in\Theta$ and $\tau,E_{x}\|\tau-\tau_{0}\|<a_{N},$
\begin{align*}
 & |Ef_{c}(y_{i}-(l_{0}+(l-l_{0}))(x_{i})-\theta^{\top}(d_{i}-(r_{0}+(r-r_{0}))(x_{i})),z_{i}-(m_{0}+(m-m_{0}))(x_{i}),x_{i})\\
- & Ef_{c}(y_{i}-l_{0}(x_{i})-\theta^{\top}(d_{i}-r_{0}(x_{i})),z_{i}-m_{0}(x_{i}),x_{i})|\\
\le & M(x_{i})\cdot E\|[(l-l_{0})(x_{i})+\theta^{\top}(r-r_{0})(x_{i}),(m-m_{0})(x_{i})]\|=O(\delta_{N}\tau_{N})
\end{align*}
by Assumption \ref{assu:nuisance-estimator} and \ref{assu:jacobian-variance}
as $N\to\infty$, which verifies the first rate condition for $r_{N}$.

Next, consider $\theta,\|\theta-\theta_{0}\|<\tau_{N},$ and $\tau,E_{x}\|\tau-\tau_{0}\|<a_{N}$.
Then the first and second derivatives of the continuous part are the
second derivative of 
\begin{align*}
 & \partial Ef_{c}(y_{i}-(l_{0}+\Delta(l-l_{0}))(x_{i})-(\theta_{0}+\Delta(\theta-\theta_{0}))^{\top}(d_{i}-(r_{0}+\Delta(r-r_{0}))(x_{i})),\\
 & \qquad z_{i}-(m_{0}+\Delta(m-m_{0}))(x_{i}),x_{i})/\partial\Delta\\
 & =E^{10}\{(l-l_{0})(x_{i})+(\theta-\theta_{0})^{\top}d_{i}+(r-r_{0})(x_{i})\}+E^{01}(m-m_{0})(x_{i}),
\end{align*}
\begin{align*}
 & \partial Ef^{2}_{c}(y_{i}-(l_{0}+\Delta(l-l_{0}))(x_{i})-(\theta_{0}+\Delta(\theta-\theta_{0}))^{\top}(d_{i}-(r_{0}+\Delta(r-r_{0}))(x_{i})),\\
 & \qquad z_{i}-(m_{0}+\Delta(m-m_{0}))(x_{i}),x_{i})/\partial\Delta\\
 & =2E^{10}\{(l-l_{0})(x_{i})+(\theta-\theta_{0})^{\top}d_{i}+(r-r_{0})(x_{i})\}+E^{01}(m-m_{0})(x_{i}),
\end{align*}
and 
\begin{align*}
 & \partial^{2}Ef_{c}(y_{i}-(l_{0}+\Delta(l-l_{0}))(x_{i})-(\theta_{0}+\Delta(\theta-\theta_{0}))^{\top}(d_{i}-(r_{0}+\Delta(r-r_{0}))(x_{i})),\\
 & \qquad z_{i}-(m_{0}+\Delta(m-m_{0}))(x_{i}),x_{i})/\partial\Delta^{2}\\
 & =E^{20}\{(l-l_{0})(x_{i})+(\theta-\theta_{0})^{\top}d_{i}+(r-r_{0})(x_{i})\}^{2}+E^{02}\{(m-m_{0})(x_{i})\}^{2}\\
 & +E^{11}\{(l-l_{0})(x_{i})+(\theta-\theta_{0})^{\top}d_{i}+(r-r_{0})(x_{i})\}\{(m-m_{0})(x_{i})\},
\end{align*}
where $E^{jk}$ represents the expected value of the $j$th and $k$th
derivatives with respect to the first and second arguments at $\Delta=0$.
For $f\equiv f_{c}$, the expectations $E^{10},E^{01},E^{11},E^{20},E^{02}$
are bounded by Assumption \ref{assu:monotonicity-continuity}, and
after taking the norms of the above derivatives, the rates imposed
on $r^{'}_{N},\lambda^{'}_{N}$ in Assumption 3.4 of \citet{CHERNOZHUKOVETAL2018}
directly follow from Assumption \ref{assu:nuisance-estimator} since
$a_{N}=O(\delta_{N}\tau_{N})=o(\delta_{N})$, $a_{N}=O(\delta^{3}_{N})=o(\delta_{N})$,
$a_{N}\tau_{N}=O(\delta^{3/2}_{N}N^{-1/4}\delta^{-1/2}_{N}N^{-1/4})=O(\delta_{N}N^{-1/2})$,
$a^{2}_{N}=O(\delta^{3}_{N}N^{-1/2})=o(\delta_{N}N^{-1/2})$ as $N\to\infty$. 

Since the kinks and different discontinuities can be handled analogously,
we further discuss the jump functions only for the case of discontinuities
with respect to both $\varepsilon_{i}$ and $\nu_{i}$. For $e_{i}(\theta,\tau)=y_{i}-l_{0}(x_{i})-\theta^{\top}(d_{i}-r_{0}(x_{i})),v_{i}(\tau)=z_{i}-m_{0}(x_{i})$,
$\theta\in\Theta$, and $\tau,E_{x}\|\tau-\tau_{0}\|<a_{N}$, consider
first the difference 
\begin{align*}
 & |E\{J_{\nu j}(x)I((y_{i}-(l_{0}+(l-l_{0}))(x_{i})-\theta^{\top}(d_{i}-(r_{0}+(r-r_{0}))(x_{i})),\\
 & \qquad z^{\top}_{i}-(m_{0}+(m-m_{0}))^{\top}(x_{i}))^{\top}\ge\kappa_{vj})\}\\
- & E\{J_{\nu j}(x)I((y_{i}-l_{0}(x_{i})-\theta^{\top}(d_{i}-r_{0}(x_{i})),z^{\top}_{i}-m^{\top}_{0}(x_{i}))^{\top}\ge\kappa_{vj})\}|\\
\le & CP(\forall s:|(e_{i}(\theta,\tau),v^{\top}_{i}(\tau))^{\top}-\kappa_{\nu j})_{s}|\le|((l-l_{0})(x_{i})-\theta^{\top}(r-r_{0})(x_{i}),(m-m_{0})^{\top}(x_{i}))_{s}|)\\
\le & CEP(\forall s:|(e_{i}(\theta,\tau),v^{\top}_{i}(\tau))^{\top}-\kappa_{\nu j})_{s}|\le|((l-l_{0})(x_{i})-\theta^{\top}(r-r_{0})(x_{i}),(m-m_{0})^{\top}(x_{i}))_{s}||x_{i})\\
\le & C'E|(l-l_{0})(x_{i})-\theta^{\top}(r-r_{0})(x_{i})|=O(\delta_{N}\tau_{N})
\end{align*}
by Assumptions \ref{assu:nuisance-estimator} and \ref{assu:monotonicity-continuity}
for some $C,C'>0$ as $N\to\infty$, which verifies the first rate
condition for $r_{N}$.

Next for $\theta,\|\theta-\theta_{0}\|<\tau_{N},$ and $\tau,E_{x}\|\tau-\tau_{0}\|<a_{N}$,
the expected values 
\[
E\{J_{\nu j}(x_{i})I((e_{i}(\theta,\tau),v^{\top}_{i}(\tau))^{\top}\ge\kappa_{vj})\}=E\{J_{\nu j}(x)P((e_{i}(\theta,\tau),v^{\top}_{i}(\tau))\ge\kappa_{vj}|x_{i})\}
\]
and the conditional probabilities in them can be again differentiated
to obtain the first and second derivatives: 
\begin{align*}
 & \partial E\{J_{\nu j}(x)I((y_{i}-(l_{0}+\Delta(l-l_{0}))(x_{i})-(\theta_{0}+\Delta(\theta-\theta_{0}))^{\top}(d_{i}-(r_{0}+\Delta(r-r_{0}))(x_{i})),\\
 & \qquad z^{\top}_{i}-(m_{0}+\Delta(m-m_{0}))^{\top}(x_{i}))^{\top}\ge\kappa_{vj})\}/\partial\Delta\\
 & =E^{10}_{p}\{(l-l_{0})(x_{i})+(\theta-\theta_{0})^{\top}d_{i}+(r-r_{0})(x_{i})\}+E^{01}_{p}\{(m-m_{0})(x_{i})\},
\end{align*}
\begin{align*}
 & \partial E\{J^{2}_{j}(x)I((y_{i}-(l_{0}+\Delta(l-l_{0}))(x_{i})-(\theta_{0}+\Delta(\theta-\theta_{0}))^{\top}(d_{i}-(r_{0}+\Delta(r-r_{0}))(x_{i})),\\
 & \qquad z^{\top}_{i}-(m_{0}+\Delta(m-m_{0}))^{\top}(x_{i}))^{\top}\ge\kappa_{vj})\}/\partial\Delta\\
 & =E^{10}_{p2}\{(l-l_{0})(x_{i})+(\theta-\theta_{0})^{\top}d_{i}+(r-r_{0})(x_{i})\}+E^{01}_{p2}\{(m-m_{0})(x_{i})\},
\end{align*}
and 
\begin{align*}
 & \partial^{2}E\{J_{\nu j}(x)I((y_{i}-(l_{0}+\Delta(l-l_{0}))(x_{i})-(\theta_{0}+\Delta(\theta-\theta_{0}))^{\top}(d_{i}-(r_{0}+\Delta(r-r_{0}))(x_{i})),\\
 & \qquad z^{\top}_{i}-(m_{0}+\Delta(m-m_{0}))^{\top}(x_{i}))^{\top}\ge\kappa_{vj})\}/\partial\Delta^{2}\\
 & =E^{20}_{p}\{(l-l_{0})(x_{i})+(\theta-\theta_{0})^{\top}d_{i}+(r-r_{0})(x_{i})\}^{2}+E^{02}_{p}\{(m-m_{0})(x_{i})\}^{2}\\
 & +E^{11}_{p}\{(l-l_{0})(x_{i})+(\theta-\theta_{0})^{\top}d_{i}+(r-r_{0})(x_{i})\}\{(m-m_{0})(x_{i})\},
\end{align*}
where $E^{jk}_{p}$ represents the $j$th and $k$th derivatives of
the expected value with respect to the first and second arguments
of the indicator functions at $\Delta=0$. As the indicator function
can be written as $I((\varepsilon_{i},\nu^{\top}_{i})^{\top}\ge h(x_{i}))$
for some vector function $h$ and its expectation conditional on $x_{i}$
can be thus described by the conditional distribution function of
$(\varepsilon_{i},\nu_{i})$, the expectations $E^{10}_{p},E^{01}_{p},E^{10}_{p2},E^{01}_{p2},E^{11}_{p},E^{20}_{p},E^{02}_{p}$
are bounded by Assumption \ref{assu:monotonicity-continuity}, and
the rates imposed on $r^{'}_{N},\lambda^{'}_{N}$ in Assumption 3.4
of \citet{CHERNOZHUKOVETAL2018} directly follows from Assumption
\ref{assu:nuisance-estimator} since $a_{N}=O(\delta_{N}\tau_{N})=o(\delta_{N})$,
$\sqrt{a_{N}}=O(\delta^{3/2}_{N})=o(\delta_{N})$, $a_{N}\tau_{N}=O(\delta^{3/2}_{N}N^{-1/4}\delta^{-1/2}_{N}N^{-1/4})=O(\delta_{N}N^{-1/2})$,
and $a^{2}_{N}=O(\delta^{3}_{N}N^{-1/2})=o(\delta_{N}N^{-1/2})$.
$\Box$

\emph{Proof of Theorem \ref{thm:feasible-cdf}:} Given that $|f_{\gamma}(\varepsilon,\nu,x)|\le C^{2}\|\varepsilon\nu\|$
for any value of $\gamma\in\mathscr{G}$, the expectations $E\psi(w_{i};\theta_{0},\tau_{0}|f_{\gamma})=Ef_{\gamma}(y_{i}-d^{\top}_{i}\theta_{0}-g_{0}(x_{i}),z_{i}-m_{0}(x_{i}),x_{i})$
and $E\psi(w_{i};\theta_{0},\tau_{0}|f_{\gamma})=Ef_{\gamma}(y_{i}-l_{0}(x_{i})-\theta^{\top}_{0}(d_{i}-r_{0}(x_{i})),z_{i}-m_{0}(x_{i}),x_{i})$
are bounded uniformly on $\mathscr{T}$. By Assumption \ref{assu:gamma-assumptions},
the moment conditions also hold at $\tau=\tau_{0}$. Let us now define
$\tau_{\gamma}=(\tau,\gamma)\in\mathscr{T}\times\mathscr{G}$ and
consider $\tau_{\gamma}=(\tau_{0},\gamma_{0})+r((\tau,\gamma)-(\tau_{0},\gamma_{0}))\in\mathscr{T}\times\mathscr{G}$.
Then by Assumption \ref{assu:gamma-assumptions} and the proof of
Theorem \ref{thm:moment-conditions}, it follows for $\gamma\in\mathscr{G}$
that 
\begin{align*}
 & \partial_{t}E[f_{\gamma_{0}+r(\gamma-\gamma_{0})}(y_{i}-l_{0}(x_{i})-t[l(x_{i})-l_{0}(x_{i})]-\theta^{\top}_{0}[d_{i}-r_{0}(x_{i})-t(r(x_{i})-r_{0}(x_{i}))],\\
 & \qquad z_{i}-m_{0}(x_{i})-t[m(x_{i})-m_{0}(x_{i})],x_{i})]|_{t=0}\\
= & \partial E[f_{\gamma}(\varepsilon_{i},\nu_{i},x_{i})]/\partial\gamma|_{\gamma=\gamma_{0}}(\gamma(x_{i})-\gamma_{0}(x_{i}))\\
+ & E_{x}\{(l(x_{i})-l_{0}(x_{i})+r(x_{i})-r_{0}(x_{i}))\cdot E[f^{'}_{\varepsilon}(\varepsilon_{i},\nu_{i},x_{i})|x_{i}]\}\\
+ & E_{x}\{(m(x_{i})-m_{0}(x_{i}))\cdot E[f^{'}_{\nu}(\varepsilon_{i},\nu_{i},x_{i})|x_{i}]\}\\
= & 0,
\end{align*}
due to $E[f_{\gamma}(\varepsilon_{i},\nu_{i},x_{i})]=0$ on $\mathscr{G}$,
thus confirming the Neyman-orthogonality property with respect to
$\tau_{\gamma}$. Given that the differentiability of the population
moment conditions with respect $\gamma$ as well as the identification
assumption at $\gamma_{0}$ are satisfied by Assumption \ref{assu:gamma-assumptions},
we just need to verify Assumption 3.4 in \citet{CHERNOZHUKOVETAL2018}
for the auxiliary functional parameters $\tau_{\gamma}=(\tau,\gamma)$.
Noting that both the estimates $\hat{\tau}$ and $\hat{\gamma}$ will
be shown to converge to their true values at $N^{-1/4-\rho}$ rate
in the following paragraph and Assumptions \ref{assu:symmetry} and
\ref{assu:odd-function} hold for any value of $\gamma\in\mathscr{G}$,
Assumption 3.4(b) in \citet{CHERNOZHUKOVETAL2018} can be verified
in the same way as in the proof of Theorem \ref{thm:infeasible-cdf}. 

Let us note verify the rate conditions in Assumption 3.4(c) of \citet{CHERNOZHUKOVETAL2018}.
Let us recall that $\delta_{N}=\max\{a_{N},\sqrt{N}a^{2}_{N}\}^{1/3}$
and $\tau_{N}=N^{-1/4}\sqrt{\delta_{N}}$, so that for any sequence
$a_{N}\ge cN^{-1},c>0$, it holds that $\delta_{N}\tau_{N}=O(N^{-1/4-\rho})=O(a_{N})$.
Also note that the uniform boundedness of functions in $\mathscr{G}$
and the Lipschitz property of $\gamma$ imply for some $C_{1},C_{2},C_{3},C_{4}>0$
that 
\begin{align*}
 & E_{x}\|\hat{\gamma}(x_{i};\hat{\theta},\hat{\tau})-\gamma(x_{i};\theta_{0},\tau_{0})\|\\
 & \le E_{x}\|\hat{\gamma}(x_{i};\hat{\theta},\hat{\tau})-\gamma(x_{i};\hat{\theta},\hat{\tau})+\hat{\gamma}(x_{i};\theta_{0},\tau_{0})-\gamma(x_{ii};\theta_{0},\tau_{0})\|\\
 & +E_{x}\|\gamma(x_{i};\theta_{0},\tau_{0})-\hat{\gamma}(x_{i};\theta_{0},\tau_{0})\|+E_{x}\|\gamma(x_{i};\hat{\theta},\hat{\tau})-\hat{\gamma}(x_{i};\theta_{0},\tau_{0})\|\\
 & \le C_{3}I(\|\hat{\theta}-\theta_{0}\|>C_{1}N^{-1/4-\rho},\|\hat{\tau}-\tau_{0}\|>C_{2}N^{-1/4-\rho})\\
 & +\sup_{\|\theta-\theta_{0}\|\le C_{1}a_{N},\|\tau-\tau_{0}\|\le C_{2}a_{N}}E_{x}\|\hat{\gamma}(x_{i};\hat{\theta},\hat{\tau})-\gamma(x_{i};\hat{\theta},\hat{\tau})+\hat{\gamma}(x_{i};\theta_{0},\tau_{0})-\gamma(x_{ii};\theta_{0},\tau_{0})\|\\
 & +E_{x}\|\gamma(x_{i};\theta_{0},\tau_{0})-\hat{\gamma}(x_{i};\theta_{0},\tau_{0})\|\\
 & +[C_{4}E_{x}\|(\hat{\theta},\hat{\tau})-(\theta_{0},\tau_{0})\|]=O_{p}(a_{N})=O_{p}(N^{-1/4-\rho})
\end{align*}
by Assumptions \ref{assu:nuisance-estimator} and \ref{assu:gamma-assumptions}.
Thus if follows that $E_{x}\|\hat{\gamma}(x_{i};\hat{\theta},\hat{\tau})-\gamma(x_{i};\theta_{0},\tau_{0})\|=O_{p}(N^{-1/4-\rho})=O_{p}(\delta_{N}\tau_{N})$
as $N\to\infty$.  In the following steps, we thus consider functions
$\gamma(x)$ from $CN^{-1/4-\rho}$-neighborhood of $\gamma_{0}(x)=\gamma(x;\theta_{0},\tau_{0}).$ 

Under Assumption \ref{assu:monotonicity-continuity}, functions $f$
can be written as 
\begin{align*}
f_{\gamma}(\varepsilon,\nu,x) & =f_{c}(\varepsilon,\nu,x;\gamma)+\sum^{K_{\varepsilon}}_{k=1}f_{\varepsilon k}(\varepsilon,\nu,x;\gamma)I(\varepsilon\ge\kappa^{\top}_{\varepsilon j}\gamma(x))+\sum^{J_{\varepsilon}}_{j=1}J_{\varepsilon j}(x)I(\varepsilon\ge\kappa^{\top}_{\varepsilon j}\gamma(x))\\
 & +\sum^{K_{\nu}}_{k=1}f_{\nu k}(\varepsilon,\nu,x;\gamma)I((\varepsilon,\nu^{\top})^{\top}\ge\kappa^{\top}_{vj}\gamma(x))\\
 & +\sum^{J_{\nu}}_{j=1}J_{\nu j}(x)I((\varepsilon,\nu^{\top})^{\top}\ge\kappa^{\top}_{vj}\gamma(x)),
\end{align*}
where $f_{c}$ is continuous twice differentiable, $f_{\varepsilon k}$
and $f_{\nu k}$ represent the piecewise differentiable parts of the
function, and $J_{\varepsilon j}$ and $J_{\nu j}$ represent the
discontinuities of the function. 

First, consider the continuous part of the function first. Since it
is Lipschitz, it holds for $\theta\in\Theta$ and $\tau_{\gamma},E_{x}\|(\tau,\gamma)-(\tau_{0},\gamma_{0})\|=a_{N}$,
\begin{align*}
 & |Ef_{c}(y_{i}-(l_{0}+(l-l_{0}))(x_{i})-\theta^{\top}(d_{i}-(r_{0}+(r-r_{0}))(x_{i})),\\
 & \qquad z_{i}-(m_{0}+(m-m_{0}))(x_{i}),x_{i};\gamma_{0}+(\gamma-\gamma_{0})(x_{i}))\\
- & Ef_{c}(y_{i}-l_{0}(x_{i})-\theta^{\top}(d_{i}-r_{0}(x_{i})),z_{i}-m_{0}(x_{i}),x_{i};\gamma_{0}(x_{i})|\\
\le & M(x_{i})\cdot E\|[(l-l_{0})(x_{i})+\theta^{\top}(r-r_{0})(x_{i}),(m-m_{0})(x_{i}),(\gamma-\gamma_{0})(x_{i})]\|=O(\delta_{N}\tau_{N})
\end{align*}
by Assumption \ref{assu:nuisance-estimator}, \ref{assu:jacobian-variance},
and \ref{assu:gamma-assumptions} as $N\to\infty$, which verifies
the first rate condition for $r_{N}$.

Next for $\theta,\|\theta-\theta_{0}\|<\tau_{N}$ and $\tau_{\gamma},E_{x}\|(\tau,\gamma)-(\tau_{0},\gamma_{0})\|=a_{N}$,
the first and second derivatives of the continuous part are the second
derivative of 
\begin{align*}
 & \partial Ef_{c}(y_{i}-(l_{0}+\Delta(l-l_{0}))(x_{i})-(\theta_{0}+\Delta(\theta-\theta_{0}))^{\top}(d_{i}-(r_{0}+\Delta(r-r_{0}))(x_{i})),\\
 & \qquad z_{i}-(m_{0}+\Delta(m-m_{0}))(x_{i}),x_{i};\gamma_{0}+\Delta(\gamma-\gamma_{0})(x_{i}))/\partial\Delta\\
 & =E^{100}\{(l-l_{0})(x_{i})+(\theta-\theta_{0})^{\top}d_{i}+(r-r_{0})(x_{i})\}+E^{010}(m-m_{0})(x_{i})+E^{001}(\gamma-\gamma_{0})(x_{i}),
\end{align*}
\begin{align*}
 & \partial Ef^{2}_{c}(y_{i}-(l_{0}+\Delta(l-l_{0}))(x_{i})-(\theta_{0}+\Delta(\theta-\theta_{0}))^{\top}(d_{i}-(r_{0}+\Delta(r-r_{0}))(x_{i})),\\
 & \qquad z_{i}-(m_{0}+\Delta(m-m_{0}))(x_{i}),x_{i};\gamma_{0}+\Delta(\gamma-\gamma_{0})(x_{i}))/\partial\Delta\\
 & =2E^{100}\{(l-l_{0})(x_{i})+(\theta-\theta_{0})^{\top}d_{i}+(r-r_{0})(x_{i})\}+E^{010}(m-m_{0})(x_{i})+E^{001}(\gamma-\gamma_{0})(x_{i}),
\end{align*}
and 
\begin{align*}
 & \partial^{2}Ef_{c}(y_{i}-(l_{0}+\Delta(l-l_{0}))(x_{i})-(\theta_{0}+\Delta(\theta-\theta_{0}))^{\top}(d_{i}-(r_{0}+\Delta(r-r_{0}))(x_{i})),\\
 & \qquad z_{i}-(m_{0}+\Delta(m-m_{0}))(x_{i}),x_{i};\gamma_{0}+\Delta(\gamma-\gamma_{0})(x_{i}))/\partial\Delta^{2}\\
 & =E^{200}\{(l-l_{0})(x_{i})+(\theta-\theta_{0})^{\top}d_{i}+(r-r_{0})(x_{i})\}^{2}+E^{020}\{(m-m_{0})(x_{i})\}^{2}\\
 & +E^{110}\{(l-l_{0})(x_{i})+(\theta-\theta_{0})^{\top}d_{i}+(r-r_{0})(x_{i})\}\{(m-m_{0})(x_{i})\}\\
 & +E^{101}\{(l-l_{0})(x_{i})+(\theta-\theta_{0})^{\top}d_{i}+(r-r_{0})(x_{i})\}\{(\gamma-\gamma_{0})(x_{i})\}\\
 & +E^{011}\{(m-m_{0})(x_{i})\}\{(\gamma-\gamma_{0})(x_{i})\}+E^{002}\{(\gamma-\gamma_{0})(x_{i})\}^{2},
\end{align*}
where $E^{jkl}$ represents the expected value of the $j$th, $k$th,
$l$th derivatives with respect to the first, second, and fourth arguments
at $\Delta=0$. For $f\equiv f_{c}$, the expectations $E^{100},E^{010},E^{001},E^{110},E^{101},E^{011},E^{200},E^{020},E^{002}$
are bounded by Assumption \ref{assu:monotonicity-continuity}, and
after taking the norms of the above derivatives, the rates imposed
on $r^{'}_{N},\lambda^{'}_{N}$ in Assumption 3.4 of \citet{CHERNOZHUKOVETAL2018}
directly follow from Assumption \ref{assu:nuisance-estimator} since
$a_{N}=O(\delta_{N}\tau_{N})=o(\delta_{N})$, $a_{N}=O(\delta^{3}_{N})=o(\delta_{N})$,
$a_{N}\tau_{N}=O(\delta^{3/2}_{N}N^{-1/4}\delta^{-1/2}_{N}N^{-1/4})=O(\delta_{N}N^{-1/2})$,
and $a^{2}_{N}=O(\delta^{3}_{N}N^{-1/2})=o(\delta_{N}N^{-1/2})$. 

Since the kinks and different discontinuities can be handled analogously,
we further discuss the jump functions only for the case of discontinuities
with respect to both $\varepsilon_{i}$ and $\nu_{i}$. For $e_{i}(\theta,\tau)=y_{i}-l_{0}(x_{i})-\theta^{\top}(d_{i}-r_{0}(x_{i})),v_{i}(\tau)=z_{i}-m_{0}(x_{i})$,
$\theta\in\Theta$, and $\tau_{\gamma},E_{x}\|(\tau,\gamma)-(\tau_{0},\gamma_{0})\|=a_{N}$,
consider first the difference 
\begin{align*}
 & |E\{J_{\nu j}(x)I((y_{i}-(l_{0}+(l-l_{0}))(x_{i})-\theta^{\top}(d_{i}-(r_{0}+(r-r_{0}))(x_{i})),\\
 & \qquad z^{\top}_{i}-(m_{0}+(m-m_{0}))^{\top}(x_{i}))^{\top}\ge\kappa^{\top}_{vj}(\gamma_{0}+(\gamma-\gamma_{0}))(x_{i}))\}\\
- & E\{J_{\nu j}(x)I((y_{i}-l_{0}(x_{i})-\theta^{\top}(d_{i}-r_{0}(x_{i})),z^{\top}_{i}-m^{\top}_{0}(x_{i}))^{\top}\ge\kappa^{\top}_{vj}\gamma_{0}(x_{i}))\}|\\
\le & CP(\forall s:|((e_{i}(\theta,\tau),v^{\top}_{i}(\tau))^{\top}-\kappa^{\top}_{vj}\gamma_{0}(x_{i}))_{s}|\\
 & \qquad\le|((l-l_{0})(x_{i})-\theta^{\top}(r-r_{0})(x_{i}),(m-m_{0})^{\top}(x_{i})-(\gamma-\gamma_{0})^{\top}(x_{i}))^{\top}_{s}|)\\
\le & CEP(\forall s:|((e_{i}(\theta,\tau),v^{\top}_{i}(\tau))^{\top}-\kappa^{\top}_{vj}\gamma_{0}(x_{i}))_{s}|\\
 & \qquad\le|((l-l_{0})(x_{i})-\theta^{\top}(r-r_{0})(x_{i}),(m-m_{0})^{\top}(x_{i})-(\gamma-\gamma_{0})^{\top}(x_{i}))^{\top}_{s}|)\\
\le & C'E|(l-l_{0})(x_{i})-\theta^{\top}(r-r_{0})(x_{i})-\kappa^{\top}_{\varepsilon j}(\gamma-\gamma_{0})(x_{i})|=O(\delta_{N}\tau_{N})
\end{align*}
by Assumptions \ref{assu:nuisance-estimator}, \ref{assu:monotonicity-continuity},
and \ref{assu:gamma-assumptions} for some $C,C'>0$ as $N\to\infty$,
which verifies the first rate condition for $r_{N}$.

Next for $\theta,\|\theta-\theta_{0}\|<\tau_{N}$ and $\tau_{\gamma},E_{x}\|(\tau,\gamma)-(\tau_{0},\gamma_{0})\|=a_{N}$,
the expected values
\[
E\{J_{\nu j}(x_{i})I((e_{i}(\theta,\tau),v^{\top}_{i}(\tau))^{\top}\ge\kappa^{\top}_{vj}\gamma(x_{i}))\}=E\{J_{\nu j}(x)P((e_{i}(\theta,\tau),v^{\top}_{i}(\tau))^{\top}\ge\kappa^{\top}_{vj}\gamma(x_{i})|x_{i})\},
\]
and the conditional probabilities in them can be again differentiated
to obtain the first and second derivatives:
\begin{align*}
 & \partial E\{J_{\nu j}(x_{i})I((y_{i}-(l_{0}+\Delta(l-l_{0}))(x_{i})-(\theta_{0}+\Delta(\theta-\theta_{0}))^{\top}(d_{i}-(r_{0}+\Delta(r-r_{0}))(x_{i})),\\
 & \qquad z^{\top}_{i}-(m_{0}+\Delta(m-m_{0}))^{\top}(x_{i}))^{\top}\ge\kappa^{\top}_{vj}(\gamma_{0}+(\gamma-\gamma_{0}))(x_{i}))\}/\partial\Delta\\
 & =E^{100}_{p}\{(l-l_{0})(x_{i})+(\theta-\theta_{0})^{\top}d_{i}+(r-r_{0})(x_{i})\}+E^{010}_{p}\{(m-m_{0})(x_{i})\}+E^{001}_{p}\{(\gamma-\gamma_{0})(x_{i})\},
\end{align*}
\begin{align*}
 & \partial E\{J^{2}_{j}(x)I((y_{i}-(l_{0}+\Delta(l-l_{0}))(x_{i})-(\theta_{0}+\Delta(\theta-\theta_{0}))^{\top}(d_{i}-(r_{0}+\Delta(r-r_{0}))(x_{i})),\\
 & \qquad z^{\top}_{i}-(m_{0}+\Delta(m-m_{0}))^{\top}(x_{i}))^{\top}\ge\kappa^{\top}_{vj}(\gamma_{0}+(\gamma-\gamma_{0}))(x))\}/\partial\Delta\\
 & =E^{100}_{p2}\{(l-l_{0})(x_{i})+(\theta-\theta_{0})^{\top}d_{i}+(r-r_{0})(x_{i})\}+E^{010}_{p2}\{(m-m_{0})(x_{i})\}+E^{001}_{p2}\{(\gamma-\gamma_{0})(x_{i})\},
\end{align*}
and 
\begin{align*}
 & \partial^{2}E\{J_{\nu j}(x)I((y_{i}-(l_{0}+\Delta(l-l_{0}))(x_{i})-(\theta_{0}+\Delta(\theta-\theta_{0}))^{\top}(d_{i}-(r_{0}+\Delta(r-r_{0}))(x_{i})),\\
 & \qquad z^{\top}_{i}-(m_{0}+\Delta(m-m_{0}))^{\top}(x_{i}))^{\top}\ge\kappa^{\top}_{vj}(\gamma_{0}+(\gamma-\gamma_{0}))(x))\}/\partial\Delta^{2}\\
 & =E^{200}_{p}\{(l-l_{0})(x_{i})+(\theta-\theta_{0})^{\top}d_{i}+(r-r_{0})(x_{i})\}^{2}+E^{020}_{p}\{(m-m_{0})(x_{i})\}^{2}\\
 & +E^{110}_{p}\{(l-l_{0})(x_{i})+(\theta-\theta_{0})^{\top}d_{i}+(r-r_{0})(x_{i})\}\{(m-m_{0})(x_{i})\}\\
 & +E^{101}_{p}\{(l-l_{0})(x_{i})+(\theta-\theta_{0})^{\top}d_{i}+(r-r_{0})(x_{i})\}\{(\gamma-\gamma_{0})(x_{i})\}\\
 & +E^{011}_{p}\{(\gamma-\gamma_{0})(x_{i})\}\{(m-m_{0})(x_{i})\}+E^{002}_{p}\{(\gamma-\gamma_{0})(x_{i})\}^{2},
\end{align*}
where $E^{jkl}_{p}$ represents the $j$th, $k$th, and $l$th derivatives
of the expected value with respect to the first, second, and third
arguments of the indicator functions at $\Delta=0$. As the indicator
function has a form $I(\varepsilon_{i}\ge h_{1}(x_{i}),\nu_{i}\ge h_{2}(x_{i}))$
for some functions $h_{1},h_{2}$ and its expectation conditional
on $x_{i}$ is proportional to the conditional distribution function
of $(\varepsilon_{i},\nu_{i})$, the expectations $E^{100}_{p},E^{010}_{p},E^{001}_{p},E^{100}_{p2},E^{010}_{p2},E^{001}_{p2},E^{110}_{p},E^{101}_{p},E^{011}_{p},E^{200}_{p},E^{020}_{p},E^{002}_{p}$
are bounded by Assumption \ref{assu:monotonicity-continuity}, and
the rates imposed on $r^{'}_{N},\lambda^{'}_{N}$ in Assumption 3.4
of \citet{CHERNOZHUKOVETAL2018} directly follows from Assumption
\ref{assu:nuisance-estimator} since $a_{N}=O(\delta_{N}\tau_{N})=o(\delta_{N})$,
$\sqrt{a_{N}}=O(\delta^{3/2}_{N})=o(\delta_{N})$, $a_{N}\tau_{N}=O(\delta^{3/2}_{N}N^{-1/4}\delta^{-1/2}_{N}N^{-1/4})=O(\delta_{N}N^{-1/2})$,
and $a^{2}_{N}=O(\delta^{3}_{N}N^{-1/2})=o(\delta_{N}N^{-1/2})$.
$\Box$

\bibliographystyle{apalike}
\bibliography{References}

\end{document}